\documentclass[aip,pof,reprint,amsmath,amssymb,longbibliography]{revtex4-2}
\usepackage{graphicx}
\usepackage{bm}
\usepackage{booktabs}
\usepackage{xcolor}
\usepackage[colorlinks=true,allcolors=blue!50!black]{hyperref}
\graphicspath{{./}{fig/}}
\newcommand{\Kn}{\mathrm{Kn}}
\newcommand{\Ma}{\mathrm{Ma}}
\newcommand{\bv}{\bm{v}}
\newcommand{\bx}{\bm{x}}
\newcommand{\bq}{\bm{q}}
\newcounter{algo}
\newenvironment{algo}[2]{\par\pagebreak[3]\medskip\noindent\rule{\linewidth}{0.6pt}\par\nobreak\refstepcounter{algo}\label{#2}\nobreak\noindent\parbox[b]{\linewidth}{\strut\textbf{Algorithm \thealgo.} #1\strut}\par\nobreak\vspace{-4pt}\noindent\rule{\linewidth}{0.3pt}\par\nobreak\small}{\par\vspace{-4pt}\noindent\rule{\linewidth}{0.6pt}\par\medskip}
\newcommand{\algio}[2]{\par\noindent\emph{#1:} #2\par}
\newcommand{\tcell}[2]{\parbox[t]{#1\textwidth}{\raggedright\strut#2\strut}}
\newcommand{\widefig}[1]{\makebox[\textwidth][c]{\includegraphics[width=7.06in]{#1}}}
\newcommand{\uprightpage}[1]{\ifnum\value{page}=\getpagerefnumber{#1}\relax\global\pdfpageattr{/Rotate 90}\fi}
\ifdefined\pdfpageattr\AddToHook{shipout/before}{\global\pdfpageattr{}\uprightpage{fig:map}\uprightpage{fig:methods}}\fi
\begin{document}

\title{Deterministic Boltzmann solutions of rarefied gas flows}

\author{Ehsan Roohi}
\email[Author to whom correspondence should be addressed: ]{roohie@umass.edu}
\affiliation{Department of Mechanical and Industrial Engineering, University of Massachusetts Amherst, Amherst, Massachusetts 01003, USA}
\author{Stefan K. Stefanov}
\affiliation{Institute of Mechanics, Bulgarian Academy of Sciences, Acad. G. Bontchev Str., Block 4, 1113 Sofia, Bulgaria}
\affiliation{Centre of Excellence in Informatics and Information and Communication Technologies, 1113 Sofia, Bulgaria}

\date{\today}

\begin{abstract}
The direct simulation Monte Carlo (DSMC) method, which grew from a 1963 note by G. A. Bird in this journal, has dominated rarefied gas dynamics for sixty years. Deterministic solution of the full Boltzmann equation is almost as old. Two- and three-dimensional flows, hypersonic ones included, have been computed, but cost has kept them rare, and most work has used approximations and model equations. We argue that this need no longer be so. Building on decades of work by others, we have extended and accelerated fast spectral and conservative projection methods on graphics processors and introduced an algorithm, RaySpec, that places the discontinuities of the distribution exactly. For normal shock waves up to Mach 50, a cylinder and a sphere up to Mach 10, square and cubic lid-driven cavities, a backward-facing step, a thermal-creep channel and a shock tube, we examine what a noise-free distribution adds: fourth-order moments to about 1\%, the terms that carry the heat flux where Fourier's law fails, and the error of relaxation models. We recall that DSMC realises an $N$-particle stochastic model with the Boltzmann equation as a limit, show how cancelling errors can pass for agreement, report time and memory, and list what is missing: realistic potentials, internal energy, chemistry and reported uncertainty. The methods can be extended to arbitrary three-dimensional geometries and beyond rarefied flow, where the shock tube points to a place beside Navier--Stokes and direct numerical simulation. The aim is not to replace DSMC but to make its results testable.
\end{abstract}

\maketitle

\section{Introduction}\label{sec:intro}

A gas whose mean free path is not small compared with the length over which the flow changes cannot be described by the Navier--Stokes--Fourier equations. The stress and the heat flux are then not set by the local gradients of velocity and temperature; they are moments of the velocity distribution function $f(\bx,\bv,t)$, which gives the density of molecules of velocity $\bv$ at the position $\bx$ and the time $t$ and carries a memory of where they last collided. The equation for $f$ was written by Boltzmann in 1872, and for a monatomic gas it reads\cite{chapman1970,cercignani1988,kogan1969,sone2007}
\begin{equation}
\frac{\partial f}{\partial t}+\bv\cdot\nabla_{\bx}f=\int_{\mathbb{R}^3}\!\!\int_{S^2}B(|\bm g|,\cos\chi)\,\bigl[f(\bv')f(\bv_*')-f(\bv)f(\bv_*)\bigr]\,\mathrm{d}\bm\Omega\,\mathrm{d}\bv_*,
\label{eq:boltz}
\end{equation}
where $\bv$ and $\bv_*$ are the velocities of two colliding molecules, $\bm g=\bv-\bv_*$ is their relative velocity, primes denote velocities after the collision, $\chi$ is the angle through which the collision turns the relative velocity, $\bm\Omega$ is its direction after the collision, a point of the unit sphere $S^2$, and the kernel $B$ contains the intermolecular potential. The right-hand side is a five-fold integral at every point of a six-dimensional phase space. That single fact has shaped the field: hypersonic flight at high altitude, the plumes of thrusters, vacuum and micro-electro-mechanical devices all need solutions of Eq.~(\ref{eq:boltz}), and for six decades almost all of them have come from a method that never evaluates the integral.\cite{shen2005,karniadakis2005}

That method is the direct simulation Monte Carlo (DSMC) method of Bird, which follows a sample of representative molecules through free flight and stochastic binary collisions. It first appeared in \emph{The Physics of Fluids} in 1963, in a two-page note on the approach to translational equilibrium in a rigid-sphere gas,\cite{bird1963} and was developed by its author into the general method of the following decades.\cite{bird1970direct,bird1994} It converges to the Boltzmann equation,\cite{wagner1992} it accommodates internal energy and chemistry through phenomenological models,\cite{borgnakke1975,boyd2017} its discretisation errors are understood,\cite{alexander1998,garcia2000,hadjiconstantinou2003,rader2006,gallis2009} and it now runs on the largest computers.\cite{plimpton2019,gallis2017} Reviews of its development and of its place in hypersonics are available.\cite{oran1998,roohi2016,schwartzentruber2015,candler2019,schouler2020} Any assessment of deterministic methods has to start from the fact that DSMC works, and works for problems, such as the reacting flow past a complete vehicle, that deterministic solution of the full equation has not reached.

Deterministic solution of Eq.~(\ref{eq:boltz}), in which $f$ is stored on a grid in velocity space and the collision integral is evaluated by quadrature, is almost as old as DSMC.\cite{nordsieck1967,cheremisin1970,yen1984,aristov2001} Supersonic flow past a flat plate was computed in this way as early as 1973,\cite{cheremisin1973} in twenty iterations of about one hour each on a BESM-6 computer, and two- and three-dimensional flows, hypersonic ones among them, have been computed since (Sec.~\ref{sec:prior}). Their cost kept them rare. Most of the work concerned one space dimension or linearised problems,\cite{pekeris1957,loyalka1975,loyalka1979,valougeorgis1986,ohwada1989shear,ohwada1989poiseuille,sone1989jump,ohwada1993,takata1993,sharipov1998} and deterministic computation of practical hypersonic flows usually meant solving a relaxation model, in which the collision integral is replaced by a drift towards a prescribed target distribution.\cite{bgk1954,shakhov1968,holway1966,rykov1975} The situation has changed through three developments: fast spectral evaluation of the collision integral,\cite{pareschi2000,mouhot2006,filbet2006,wu2013,gamba2017} conservative projection methods that keep the exact invariants on a discrete velocity grid,\cite{tcheremissine1998,tcheremissine2006} and graphics processing units (GPUs), on which both are efficient.\cite{frezzotti2011a,frezzotti2011b,jaiswal2019dgfs}

\begin{turnpage}
\begin{figure*}
\vspace*{-72pt}
\includegraphics[width=9.4in,height=5.62in,keepaspectratio]{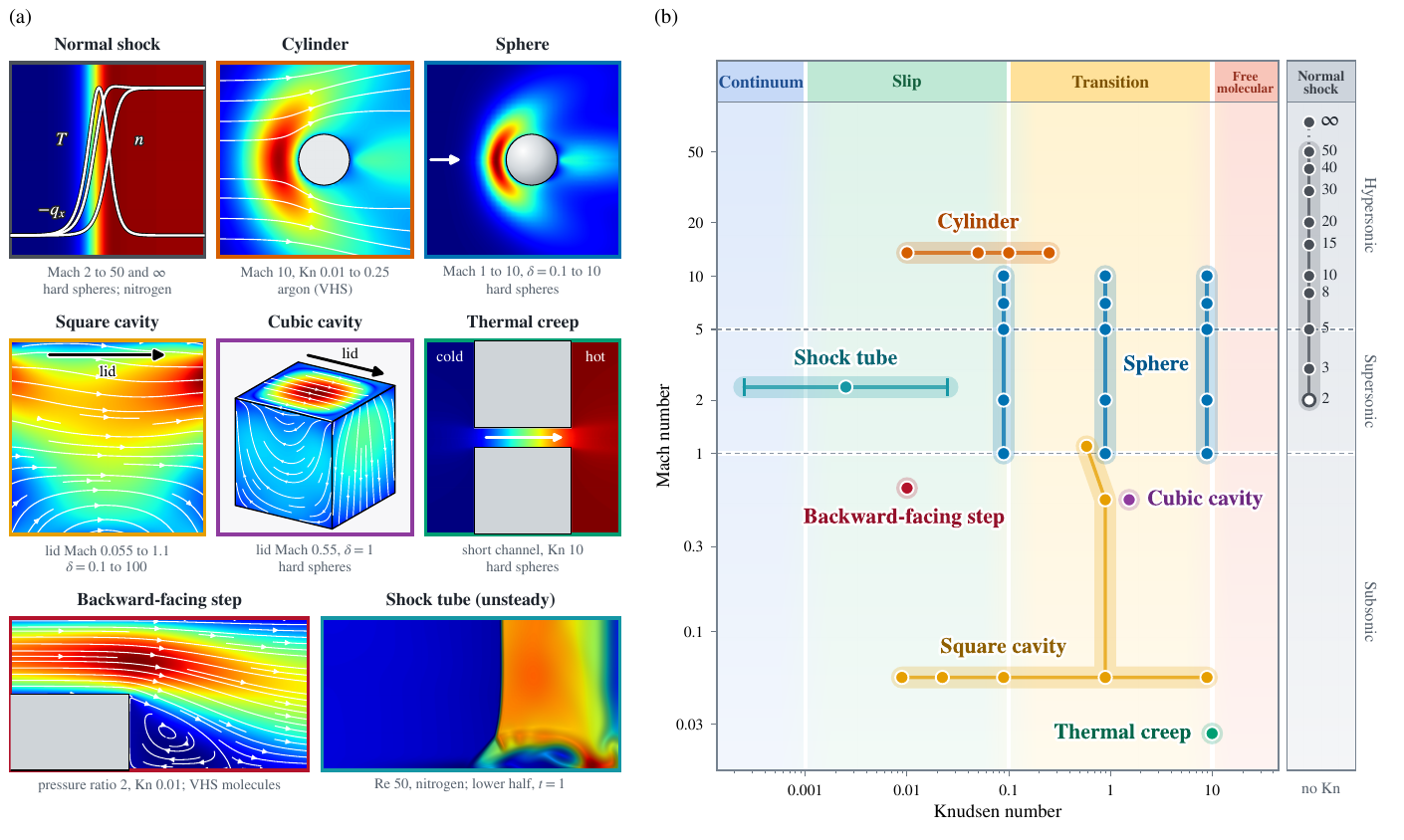}
\caption{\label{fig:map}The flows discussed in this article, all solved deterministically with the full Boltzmann collision integral. (a) One solution of each. Normal shock at Mach 10: temperature in colour and profiles of the density $n$, the temperature $T$ and the heat flux $-q_x$. Cylinder at Mach 10 and $\Kn=0.25$, and sphere at Mach 5 and $\delta=1$: temperature. Square cavity at $\delta=1$: magnitude of the heat flux and its lines. Cubic cavity: speed and streamlines of the gas at the lid and at two of the walls. Thermal creep: temperature. Step: axial velocity and streamlines. Shock tube: density, shaded by a numerical schlieren picture. VHS stands for variable hard spheres, Re for the Reynolds number. (b) The cases in the plane of Mach and Knudsen numbers. Each dot is one case, and the dots of one flow are joined. The normal shocks, for which $\Kn$ is not a parameter, have their own column; the open dot marks a solution by DSMC only. $\Kn$ is based on the side of the cavities, the gap of the creep channel, the diameter of the cylinder, the radius of the sphere ($\Kn\simeq0.89/\delta$), the height of the channel with the step and the length of the shock tube. The step and the creep flow, the latter with diffuse walls, stand at their largest local Mach numbers, 0.64 and 0.027, and the shock tube at the Mach number 2.37 of its incident shock, with a bar from the $\Kn$ of the dense gas to that of the thin gas. To keep the dots apart, the cylinder is drawn above the spheres at Mach 10, and the fastest square cavity and the cube beside $\delta=1$. Coloured bands and dashed lines mark the conventional regimes. Three cases of Sec.~\ref{sec:real} are not shown: the shock in nitrogen at Mach 7 and the two preliminary three-dimensional flows.}
\end{figure*}
\end{turnpage}

This Perspective is about what that change means for the physics of rarefied gas flows, from hypersonic shock layers to slow flow in small cavities and channels, and about where it may lead beyond them. Our thesis is that, sixty years after Bird's note, the deterministic solution of the Boltzmann equation has become a practical alternative to DSMC for monatomic gases in two space dimensions and in axisymmetric flow, that it is becoming one in three dimensions, where solutions at moderate resolution already run on modest hardware (Sec.~\ref{sec:real}), and that the position of DSMC as the only practical method for the full equation is unlikely to last; where DSMC is still well ahead, with internal energy, with chemistry and for complete vehicles, is set out with equal care. The article is written from a particular position. Over the past year we have solved a ladder of problems of increasing difficulty with several independent deterministic solvers of the full collision integral, compared with DSMC runs made for the purpose and, where more than one solver was used, with each other: the normal shock in a hard-sphere gas from Mach 2 to the infinite-Mach limit and, once, in nitrogen with rotational levels (Sec.~\ref{sec:real}); the Mach 10 flow of argon past a cylinder at four values of the Knudsen number $\Kn$, the ratio of the mean free path to the size of the body; the flow past a sphere from Mach 1 to 10 at three values of the rarefaction parameter $\delta$, which is inversely proportional to $\Kn$; as low-speed counterparts in which the stochastic method is at its weakest, a rarefied lid-driven cavity, square and in one case cubic, and a short channel driven by thermal creep; and, closer to the continuum limit, the pressure-driven flow over a backward-facing step at $\Kn=0.01$, on which the relaxation models and the moment equations are tested as well (Sec.~\ref{sec:models}). These cases were chosen as benchmarks, most of them with independent reference data; they do not mark the limits of the methods, which contain nothing specific to a cylinder or a sphere and can be extended to other geometries, at a cost that grows with the Mach number, with a third space dimension and towards the continuum limit (Sec.~\ref{sec:cost}). Apart from two preliminary three-dimensional cases, the corner of two plates and a flat-nosed cylinder (Sec.~\ref{sec:real}), no other body is treated here, however, and sharp edges or long wakes may need finer grids than the cylinder and the sphere. One unsteady case is added at the end, the laminar shock tube in nitrogen (Sec.~\ref{sec:tube}), as a first and still preliminary result; it is also a first step beyond rarefied flow, because the gas in it is close to the continuum. Figure~\ref{fig:map} shows these flows and places the cases in the plane of Mach and Knudsen numbers. The fields, profiles and distribution functions behind every figure of this article are openly available,\cite{boltzmannsi,cavitybench} and all figures here were drawn from those files.

None of this started from nothing. The evaluation of the collision integral rests on the discrete-velocity and projection methods developed since the 1960s\cite{nordsieck1967,broadwell1964,cheremisin1970,yen1984,aristov1980,tcheremissine1998} and on the spectral methods developed since the 1990s;\cite{pareschi1996,pareschi2000,mouhot2006,filbet2006,gamba2009,wu2013} the treatment of discontinuities on the kinetic theory of Sone, Aoki, Takata and their co-workers;\cite{sone1992,aoki2001m3as,takata2013,sone2007} the acceleration of the iteration on synthetic schemes devised for neutron transport and brought to gases by others;\cite{adams2002,valougeorgis2003,su2020gsis} and the standard against which all of it is measured is Bird's.\cite{bird1994} What this article adds to those decades of work is of three kinds. Existing algorithms have been extended: to normal shocks up to Mach 50 and to the flow past a cylinder and a sphere at Mach 10, with the loads and the higher moments compared with DSMC, and to two flows closer to the continuum, over a backward-facing step and, unsteady, in a shock tube. They have been made faster, by evaluating the collision integral for thousands of cells at once on a graphics processor and, for the sphere and the step, by a synthetic iteration that keeps the full integral. And an algorithm has been introduced, RaySpec, which integrates along characteristics and builds its velocity nodes from the directions in which $f$ is discontinuous, in the square cavity (Sec.~\ref{sec:rayspec}) and in the cube (Sec.~\ref{sec:real}). In principle none of the three is tied to the geometries treated here or to rarefied flow. Section~\ref{sec:open} looks ahead in both directions: to arbitrary geometries, the purpose of boltzmannFoam,\cite{boltzmannfoam} an open-source solver that we are developing in the library OpenFOAM (Sec.~\ref{sec:real}), and to gases that are not rarefied, for which the Boltzmann equation could be solved beside the Navier--Stokes equations.

The article is not a review of algorithms; excellent ones exist.\cite{dimarco2014,aristov2001} Nor does it repeat recent assessments of machine learning for rarefied flows,\cite{roohi2026pas,roohi2027vacuum} which concern surrogates trained on kinetic data and the conditions for trusting them. Here the question is narrower and, we think, more basic: when the distribution function itself is available without statistical scatter, in flows with strong shocks and in slow ones, what do we learn that we did not know, how sure can we be of it, and what must happen before the same can be said of a real gas? Section~\ref{sec:dsmc} states what each approach offers and asks which equation DSMC solves. Section~\ref{sec:methods} gives a critical account of the numerical landscape and the equations of each method, and Sec.~\ref{sec:projection} the history and significance of the conservative projection method. Sections~\ref{sec:shock}--\ref{sec:creep} take the benchmark problems in turn, with the emphasis on physics: the normal shock, the cylinder, the sphere, the square cavity and the thermal-creep channel. The algorithm of every method is given step by step in Appendix~\ref{app:alg}. Section~\ref{sec:cost} sets out what the solutions cost. Section~\ref{sec:models} asks how wrong the relaxation models are; it contains the backward-facing step, a flow close to the continuum limit. Section~\ref{sec:real} asks what separates hard spheres from real gases and where three-dimensional solutions stand, the cubic cavity among them. Section~\ref{sec:nn} asks where neural solvers stand, Sec.~\ref{sec:accel} reports first results on accelerating the deterministic solver, and Sec.~\ref{sec:tube} a first unsteady flow, the laminar shock tube. Section~\ref{sec:open} lists the open problems and looks beyond rarefied flow.

\section{What a deterministic solution offers, and what it does not}\label{sec:dsmc}

The case for DSMC is strong, and the first duty of anyone advocating another method is to state it. A particle method needs no velocity grid, so its cost does not grow with the range of molecular speeds: a Mach 25 flow is no harder to represent than a Mach 2 one. Collisions are computed between sampled pairs, so any cross-section, including tabulated quantum-mechanical ones, can be used at the same cost.\cite{koura1991,sharipov2012dsmc,sharipov2012abinitio} Rotational and vibrational energy, dissociation and surface chemistry enter as further stochastic steps.\cite{borgnakke1975,boyd2017,valentini2015,bondar2026} Complex three-dimensional geometry is routine.\cite{scanlon2010,white2018,plimpton2019} The method is robust: it does not diverge, and it has been validated against experiment in detail.\cite{erwin1991,phamvandiep1989,alsmeyer1976}

Its limitations follow from the same construction. The statistical error of a sampled moment falls as the inverse square root of the number of samples,\cite{hadjiconstantinou2003} so each further digit costs a hundred times more. Three consequences matter here. First, the signal-to-noise ratio is proportional to the Mach number $\Ma$: in a cavity driven at a lid Mach number of 0.05 the temperature varies by about 0.5\% of its mean, and resolving its gradient to a few percent by particle averaging is a large computation. Information-preservation and variance-reduced formulations address this near equilibrium\cite{fan2001,sun2002,baker2005,homolle2007,radtke2011} but not in a flow that is both slow in one region and far from equilibrium in another. Second, the scatter grows with the order of the moment. The fourth-order moments that close the transport equation for the heat flux are dominated by the few fastest molecules; their gradients, which are what enter that equation, are noisier still. Third, the distribution function itself, as a function of velocity at a point, is recovered only as a histogram, and its tails, where the populations that carry the heat flux of a strong shock reside, are the least sampled part. A fourth limitation, the restriction of cell size and time step to the collision scales, has prompted particle methods with model collision operators\cite{jenny2010,gorji2011,fei2020,pfeiffer2018,roohi2026jcp} and hybrid particle--continuum schemes;\cite{schwartzentruber2007,burt2009} these trade the Boltzmann collision integral for a model and are outside the present subject.

A deterministic solution has the opposite character. The distribution is known at every velocity node to the accuracy of the discretisation; its moments of any order are quadratures over the stored nodes, without statistical scatter; their spatial derivatives can be taken; and a low-speed flow costs no more than a fast one. The distribution itself is in general only piecewise smooth. Around a convex body such as the cylinder, and at corners, it is discontinuous in velocity across the directions tangent to the wall, the more strongly the larger the Knudsen number,\cite{sone1992,aoki2001m3as} and there the quadratures and the derivatives lose accuracy unless the grid follows the discontinuity (Sec.~\ref{sec:open}). The steady state can be reached by iteration rather than by time averaging. Against this stand costs that grow steeply: the velocity grid must span the hot gas behind the shock while resolving the cold free stream, so the number of nodes per direction rises in proportion to the Mach number; memory, not time, is usually the limit; and every new collision physics requires a new kernel, a new quadrature and a new proof of accuracy. Above all, a deterministic result has discretisation errors in three places (physical space, velocity space and the collision quadrature) that do not announce themselves as scatter does. Table~\ref{tab:compare} summarises the comparison. Its message is that the two approaches are complementary in a precise sense: each is cheapest exactly where the other is most expensive, which is also what makes each the best available check on the other.

\begin{table*}
\caption{\label{tab:compare}Deterministic solution of the full Boltzmann equation and DSMC compared for steady rarefied gas flows. The entries describe the present state of practice, not limits of principle. $\Ma$ is the Mach number, $N_s$ the number of samples and $N$ the number of particles in a DSMC computation.}
\begin{ruledtabular}
\begin{tabular}{lll}
 & DSMC & Deterministic, full collision integral\\
\hline
\tcell{0.19}{Nature of the error} & \tcell{0.38}{Statistical, $\propto N_s^{-1/2}$; visible as scatter; plus cell-size, time-step and particle-number bias} & \tcell{0.38}{Discretisation in space, velocity and collision quadrature; invisible unless measured by refinement}\\
\tcell{0.19}{High Mach number} & \tcell{0.38}{No penalty in velocity space} & \tcell{0.38}{Velocity nodes per direction grow $\propto\Ma$; memory-limited}\\
\tcell{0.19}{Low Mach number} & \tcell{0.38}{Signal-to-noise $\propto\Ma$; very costly below $\Ma\sim0.1$} & \tcell{0.38}{No penalty}\\
\tcell{0.19}{Higher moments and their gradients} & \tcell{0.38}{Noisy; fourth order needs ensemble averaging} & \tcell{0.38}{Direct quadratures of $f$; differentiable}\\
\tcell{0.19}{Distribution function} & \tcell{0.38}{Histogram; tails poorly sampled} & \tcell{0.38}{Available at every node, including tails and discontinuities}\\
\tcell{0.19}{Near-continuum limit} & \tcell{0.38}{Cell size and time step bound by the mean free path} & \tcell{0.38}{Same bound for explicit first-order transport; removable by implicit and synthetic acceleration}\\
\tcell{0.19}{Realistic potentials} & \tcell{0.38}{Routine; any cross-section} & \tcell{0.38}{Demonstrated for Lennard-Jones and \emph{ab initio} kernels in a few codes}\\
\tcell{0.19}{Internal energy, chemistry} & \tcell{0.38}{Mature phenomenological models; trajectory-based models emerging} & \tcell{0.38}{Rotational energy in a few codes; chemistry essentially absent}\\
\tcell{0.19}{Three-dimensional bodies} & \tcell{0.38}{Routine} & \tcell{0.38}{Few solutions so far with the full collision integral, at moderate resolution}\\
\tcell{0.19}{Validation culture} & \tcell{0.38}{Convergence criteria established; noise is reported} & \tcell{0.38}{Separate error estimates seldom reported}\\
\tcell{0.19}{Fluctuations and correlations} & \tcell{0.38}{Contained in the $N$-particle model; physical in magnitude when rescaled (Sec.~\ref{sec:nparticle})} & \tcell{0.38}{None: the mean field only}\\
\end{tabular}
\end{ruledtabular}
\end{table*}

\subsection{Which equation does DSMC solve?}\label{sec:nparticle}

A comparison between a deterministic solution of the Boltzmann equation and DSMC presupposes that the two methods solve the same equation. The usual answer rests on Wagner's proof\cite{wagner1992} that Bird's method converges to the Boltzmann equation as the number of particles tends to infinity and the time step and cells tend to zero. One of us has argued\cite{stefanov2019} that for the finite number of particles of an actual computation this answer is incomplete, and the argument bears directly on how the comparisons of this article should be read.

The Boltzmann equation is a closed equation for the one-particle distribution because it assumes molecular chaos: the velocities of two molecules about to collide are statistically independent, so that their joint distribution is the product $f(\bv)f(\bv_*)$ of Eq.~(\ref{eq:boltz}). The DSMC algorithm imposes no such condition. It selects pairs among the particles actually present in a cell and replaces their velocities; the post-collision velocities of a pair are correlated with each other and with the pre-collision ones, and they become independent again only through later collisions with other partners. The stochastic process that the algorithm realises is therefore described by an equation for the joint distribution $\mathcal F_N(t,\bx_1,\bv_1,\dots,\bx_N,\bv_N)$ of the positions $\bx_i$ and the velocities $\bv_i$ of all $N$ particles. For a spatially homogeneous gas this is the master equation of Kac,\cite{kac1959}
\begin{equation}
\frac{\partial \mathcal F_N}{\partial t}=\sum_{1\le i<j\le N}\omega_{ij}\bigl[\mathcal F_N(\dots,\bv'_i,\dots,\bv'_j,\dots)-\mathcal F_N(\dots,\bv_i,\dots,\bv_j,\dots)\bigr],
\label{eq:kac}
\end{equation}
written here, with the average over the scattering angle understood, for the particles of one cell. The collision rate of a pair is $\omega_{ij}=F_N\sigma_{ij}g_{ij}/V_c$, with $F_N$ the number of molecules per particle, $\sigma_{ij}$ the total cross-section, $g_{ij}$ the relative speed of the pair and $V_c$ the volume of the cell; Eq.~(\ref{eq:dsmcp}) is the corresponding transition probability over a time step. Belotserkovskii and Yanitskii\cite{belotserkovskii1975} built the Bernoulli-trials collision scheme directly on Eq.~(\ref{eq:kac}). For the complete algorithm, in which particles also move between cells so that the number in each cell is itself random, Ref.~\onlinecite{stefanov2019} derived a nonhomogeneous $N$-particle kinetic equation from a randomised model of the particle sets in the cells, and showed that the collision-partner selection schemes in use, the no-time-counter scheme included, are approximations of its transition operator. Two limits are distinguished there. In the Boltzmann--Grad limit, with the number of particles in every cell tending to infinity and molecular chaos assumed, the one-particle marginal obeys the Boltzmann equation; the no-time-counter scheme, which takes the number of candidate pairs from the Boltzmann collision frequency, is derived under this limit and is accurate when the cells hold many particles. In the second limit the cell size and the time step tend to zero while the total number of particles stays bounded, so that the mean number per cell becomes small; this limit leads to the $N$-particle equation, requires no assumption of molecular chaos, and is the one under which the Bernoulli-trials schemes are obtained as approximations of the transition operator. Statistical independence of the particle velocities can still hold with few particles per cell, provided that the total number is large and the number in a cell is Poisson distributed.

Two consequences follow, and our 2022 study with A. Shoja-Sani\cite{stefanov2022} drew the practical one. First, a standard DSMC result obtained with few particles per cell differs from the solution of the Boltzmann equation by a systematic amount that no amount of time averaging removes: a scheme that allows the same pair to collide repeatedly within a step, as the acceptance--rejection schemes do, distorts the collision process when the cell holds only a few particles, whereas the Bernoulli-trials family (simplified, generalised and symmetrised\cite{stefanov2011,roohi2018gbt,taheri2022,roohi2016}) excludes repeated collisions by construction. The hybrid algorithm of Ref.~\onlinecite{stefanov2022} was derived from the $N$-particle equation for this reason: it chooses the scheme in each cell of a transient-adaptive subcell grid according to the number of particles found there. In the terms of the present article, the number of particles per cell is a discretisation parameter of DSMC with its own convergence study, beside the cell size and the time step,\cite{alexander1998,garcia2000,rader2006,gallis2009} and a comparison with a deterministic solution at the level of a few parts in a thousand illustrates it.

Second, DSMC contains something that the Boltzmann equation does not. Because the collision step acts on pairs of actual particles, the method evolves a coarse-grained two-particle distribution, and with it the correlations and the fluctuations of the macroscopic variables. These are not numerical noise to be averaged away. Their equilibrium magnitudes are those of statistical mechanics for the number of particles in the sampling volume,\cite{hadjiconstantinou2003} their non-equilibrium counterparts were studied in a particle simulation by Garcia,\cite{garcia1986} and the macroscopic fluctuations in the hypersonic flow past a cylinder, the configuration of Sec.~\ref{sec:cylinder}, were analysed with DSMC by Stefanov, Boyd and Cai.\cite{stefanov2000} The same property allows DSMC to follow hydrodynamic instabilities and turbulence from the molecular level.\cite{gallis2017} The statistical independence built into the Boltzmann equation excludes all of this from the outset: a deterministic solver returns the mean field and nothing about the fluctuations around it. To reproduce a fluid instability adequately, the Boltzmann solution must be disturbed artificially. One caution is needed. The fluctuations of a DSMC computation are those of a gas of $N$ particles, larger than those of the real gas by the square root of the number of molecules that each particle represents; they are physical in magnitude only when each particle stands for one molecule or when they are rescaled accordingly.

The two approaches are thus complementary in a sense that goes beyond cost. A deterministic solver gives the solution of the Boltzmann equation, with discretisation errors that can be driven down and no information beyond the one-particle distribution. DSMC gives a realisation of an $N$-particle stochastic model that contains the Boltzmann equation as a limit and correlations and fluctuations besides, with a systematic dependence on the number of particles that has to be controlled. Where the two agree, as in most of what follows, the agreement is evidence, though not proof, both that the deterministic discretisation is adequate and that the DSMC computation is in its Boltzmann limit; Sec.~\ref{sec:creep} shows how errors can cancel. Where they differ, both explanations have to be tested. For the sphere this was done, and errors were found and removed on both sides (Sec.~\ref{sec:sphere}). For the cylinder at $\Kn=0.01$ the evidence so far points to the discretisation of the fast spectral solution (Sec.~\ref{sec:cylinder}), and for the backward-facing step the question is open (Sec.~\ref{sec:models}); in the DSMC runs of these two cases we have not yet varied the number of particles per cell.

\section{The numerical landscape: a critical account}\label{sec:methods}

\subsection{Evaluating the collision integral}

Three families of method evaluate the right-hand side of Eq.~(\ref{eq:boltz}) on a velocity grid. They differ in what they keep exact.

\emph{Discrete-ordinate and projection methods} keep $f$ at the nodes of a uniform grid and evaluate the eight-dimensional sum over pairs and impact parameters by quasi-Monte Carlo cubature. The early schemes\cite{nordsieck1967,cheremisin1970,broadwell1964,yen1984,aristov1980} did not conserve energy exactly, because post-collision velocities do not fall on nodes. The conservative projection method of Tcheremissine\cite{tcheremissine1998,tcheremissine2006} splits each post-collision contribution between two neighbouring nodes with weights that preserve mass, momentum and energy to rounding error, and vanishes identically on a Maxwellian. It accepts any scattering law, has been used with Lennard-Jones and \emph{ab initio} potentials,\cite{dodulad2014} has produced shock structures with controlled accuracy,\cite{dodulad2013} and underlies the unified flow solver with adaptive selection of kinetic and continuum regions.\cite{kolobov2007,arslanbekov2013} Its accuracy in velocity space is of second order, and it requires the same grid spacing everywhere, which is its weakness at high Mach number. Related ideas replace the cubature by a stochastic sampling of collisions between velocity nodes\cite{morris2011} or accelerate the discrete-velocity sum by convolutive decomposition.\cite{mouhot2013}

\emph{Fourier spectral methods} expand $f$ in trigonometric polynomials on a periodic box and reduce the collision integral to a weighted convolution.\cite{pareschi1996,pareschi2000,gamba2009,gamba2010} The cost of the direct algorithm, $O(N^6)$ for $N$ nodes per direction, was reduced to $O(MN^3\log N)$, with $M$ the number of quadrature directions on the half-sphere, by the fast algorithm of Mouhot and Pareschi\cite{mouhot2006,filbet2006} and its variants.\cite{bobylev1999,filbet2015} The second count is that of the fast Fourier transforms: their number is proportional to $M$, and each of them, with $N^3$ points, takes of the order of $N^3\log N$ operations (Sec.~\ref{sec:scaling}). The method is spectrally accurate for smooth $f$ and conserves mass exactly, momentum and energy to spectral accuracy or exactly after a correction.\cite{gamba2009} Wu and co-workers extended it to realistic viscosity laws and to gas mixtures and applied it to shocks and microflows,\cite{wu2013,wu2014,wu2015mixture} and Gamba \emph{et al.} and Hu and Ma to general and inelastic collision kernels.\cite{gamba2017,hu2019} Its limitations are those of any Fourier method: the box must be large enough that the periodic images do not interact, and a discontinuous $f$ converges slowly.

\emph{Polynomial and discontinuous Galerkin methods in velocity space}\cite{alekseenko2014,ghiroldi2014,gamba2018,kitzler2015,cai2015} remove the periodic box and allow local refinement, at the price of a collision operator stored as a large precomputed tensor. Combined with a discontinuous Galerkin discretisation in physical space and the fast spectral operator, they give high-order schemes on unstructured meshes\cite{jaiswal2019dgfs,jaiswal2019multi,su2020dg} that are well suited to curved walls.

\subsection{How far earlier solutions went, and why}\label{sec:prior}

A reader of this literature should notice how its test cases are distributed. The spectral methods were developed and verified on spatially homogeneous relaxation, for which exact solutions exist,\cite{krook1977} on normal shocks up to moderate Mach number, and on low-speed microflows, where their advantage over DSMC is greatest.\cite{filbet2003,gamba2010,wu2013,wu2014} The discontinuous Galerkin fast spectral method was demonstrated on normal shocks up to Mach 3 and on wall-driven and thermally driven flows in one and two dimensions.\cite{jaiswal2019dgfs,jaiswal2019multi}

Flows past bodies are fewer, but they go back half a century. With random quadrature on a velocity grid Tcheremissine (Cheremisin in the early literature) computed the plane flow past a plate at Mach 2 in 1973,\cite{cheremisin1973} and by 1985 at Mach numbers from 1.5 to 5, with the drag compared with DSMC and with the spatial step, the velocity grid and the number of collision samples varied one at a time.\cite{cheremisin1985} Tan \emph{et al.} solved the Mach 2 flow past a plate with precomputed collision coefficients.\cite{tan1989} The conservative projection method was taken to hypersonic flow past blunt bodies. Chen \emph{et al.} compared its solutions for two-dimensional bodies with Navier--Stokes, Burnett and DSMC solutions at Knudsen numbers of 0.1 and 0.01,\cite{chen2007} and the same group computed the flow of nitrogen with rotational levels, from the generalised (Wang Chang--Uhlenbeck) equation, past a blunt body at Knudsen numbers from 0.1 to 10\cite{agarwal2008} and past three-dimensional blunt bodies.\cite{wilson2009} The unified flow solver, which uses the full integral only in the kinetic cells of a hybrid computation,\cite{kolobov2007} was applied to a circular cylinder at Mach 10; the pressure agreed with DSMC and the heat flux did not, probably, in the view of its authors, because the velocity grid was coarse.\cite{aristov2007} In three dimensions the same solver was used for the slow flow past a sphere and for a waverider at Mach 5.\cite{zabelok2015} Spectral operators have been used for the three-dimensional flow past a cuboid,\cite{dimarco2018} for a circular cylinder at Mach 2 and Knudsen numbers of 0.1 and 1 based on the radius,\cite{liu2016} for a square cylinder at Mach 5 and $\Kn=0.13$\cite{su2020dg} and, with two velocity components, for a step in a Mach 3 stream\cite{grohs2017} and an airfoil up to Mach 2.\cite{boscheri2021}

That the full collision integral can be carried to flows past bodies, hypersonic ones included, was thus established before the present work. What is harder to find is how accurate such solutions are. As far as we have been able to establish, none of these studies reported differences from DSMC in moments beyond the heat flux, and comparisons with DSMC were usually made by overlaying curves rather than by reported differences. Most of the later work at high Mach number and small Knudsen number used relaxation models\cite{titarev2014,titarev2020,zhu2016,liu2020} rather than the collision integral. The impression that deterministic Boltzmann solvers are ``for microflows'' is therefore a statement about where they have mostly been tried, not about where they fail.

The reasons are not mysterious, and none of them is a limit of principle. (i) \emph{The velocity grid.} A uniform grid must contain the hot gas behind the shock and resolve the cold free stream, so the number of nodes per direction grows in proportion to the Mach number and the storage per spatial cell as its cube; at Mach 10 this is $10^5$ to $10^6$ values per cell, and a two-dimensional mesh of $10^4$ cells needs tens of gigabytes for one copy of $f$. (ii) \emph{The periodic box.} The fast spectral operator periodises $f$, and the half-width of the box must be at least 2.2 times the support radius for the images not to interact (Algorithm~\ref{alg:fsm}); in a hypersonic flow the support is set by the hot gas, so most of the box is empty where the gas is cold. (iii) \emph{The cost of the operator.} The fast algorithm needs, per cell and per iteration, $2M+2$ Fourier transforms of $N^3$ points, where $N$ is the number of velocity nodes per direction and $M$ the number of directions on the half-sphere over which the collision integral is summed: two inverse transforms for each direction, one transform of $f$ and one for the collision frequency (Algorithm~\ref{alg:fsm}). With $M=32$ and the $10^5$ to $10^6$ nodes of point (i), a body flow of $10^4$ cells needs about $5\times10^{12}$ to $7\times10^{13}$ operations per iteration, which was hours to days on the processors on which the methods were developed. (iv) \emph{Time marching.} Explicit schemes are limited by the fastest velocity node and by the collision frequency in the dense gas at the stagnation point, and the number of steps grows as the Knudsen number falls. (v) \emph{The small Knudsen number.} First-order transport needs cells smaller than the local mean free path, which behind a strong bow shock at $\Kn=0.01$ is a thousandth of the body size.

What allowed the solutions of this article to go further is a combination of ordinary measures rather than a new operator. The collision step is evaluated for batches of thousands of cells at once on a graphics processor, where it is dense, regular arithmetic. In most of the solvers the steady equation is solved directly by source iteration, Eq.~(\ref{eq:dvm}), with an exact sweep of the transport for each velocity node, so that there is no time step; the number of iterations is of the order of ten to a hundred in two dimensions and up to about a thousand in the normal shock. The projection solver, and for the cylinder the discontinuous Galerkin solver, march in time. The velocity grid is sized case by case from the post-shock temperature, with a separate local grid or an analytical treatment for the cold beam where the free stream would otherwise dictate the spacing (Sec.~\ref{sec:shock}). The spatial grid is body-fitted and polar, with stations concentrated in the shock and the wall layer, which keeps their number small. And every steady case, apart from two that test only the speed of the iteration (Sec.~\ref{sec:accel}), was computed by at least two methods. For the shock and the cylinder the projection method, which has no periodic box and conserves exactly, checks the spectral operator, a discontinuous Galerkin solver checks the transport (for the cylinder at the two larger Knudsen numbers only), and DSMC checks all of them; for the sphere the checks are DSMC and an integration of the converged collision terms along characteristics, for the channel, the step and the two preliminary three-dimensional flows DSMC alone, and for the cavity a second transport scheme with the same operator and, for the two faster lids and for the cube, DSMC. The shock tube, the one unsteady case, has so far been compared only with a model equation and with published gas-kinetic solutions (Sec.~\ref{sec:tube}). These measures carried the full collision integral to Mach 50 for the normal shock, to Mach 10 at $\Kn=0.01$ for the cylinder and to Mach 10 for the sphere. They did not remove limit (v): with first-order transport our solutions lost accuracy for the sphere at $\Kn\simeq0.09$ and for the cylinder at $\Kn=0.01$ (Secs.~\ref{sec:sphere} and \ref{sec:cylinder}). For the sphere, second-order transport with a synthetic iteration has since moved the limit beyond that Knudsen number, and the subsonic flow over the backward-facing step was solved in the same way at $\Kn=0.01$ (Sec.~\ref{sec:models}). For the cylinder at $\Kn=0.01$ there is so far one preliminary solution with second-order transport and the full operator, by the projection method (Sec.~\ref{sec:cylinder}).

\subsection{Discrete-velocity solutions of the Boltzmann equation}\label{sec:dvmdisc}

Most of the results below were obtained with a discrete-velocity method (DVM) in the plain sense: a fixed Cartesian set of velocity nodes, the same at every point of space, with the collision integral evaluated on that set by the fast spectral or the projection operator and the transport by finite volumes [Fig.~\ref{fig:methods}(c)]. The approach has a long history with relaxation models\cite{mieussens2000jcp,titarev2012} and was used with the full operator for the cavity by Wu \emph{et al.}\cite{wu2014} Its merits are simplicity and robustness: the transport of each node is a linear upwind problem solved exactly by one sweep, the wall condition is a sum over nodes, mass is conserved by the fluxes, and the operator is applied to data that are already on its grid. Its weaknesses are equally definite, and each of them appears in the results of this article. The half-range wall fluxes are integrated up to the plane $\bv\cdot\bm n=0$, with $\bm n$ the normal of the wall, across which $f$ is discontinuous, so the quadrature is of second order at best and the wall fluxes converge slowly: this is the $-2.1\%$ error of the thermal-creep mass flow at $56^3$ nodes (Sec.~\ref{sec:creep}). A jump of $f$ that starts at a corner or at the edge of a body is smeared over one or two velocity cells and the error falls only linearly with the spacing (Sec.~\ref{sec:internal}). At large Knudsen number a fixed set of directions produces ray effects downstream of small openings. First-order upwind transport is diffusive when the cell is not small compared with the mean free path, and the two discrete definitions of a flux can differ by several percent on a mesh that looks adequate (Sec.~\ref{sec:creep}). And the storage is the product of the number of cells and the number of velocity nodes, the latter fixed by the worst point of the flow. A DVM solution of the Boltzmann equation is therefore reliable only with a refinement study in each of its three discretisations, which is the practice we argue for in Sec.~\ref{sec:open}; and the method that removes the second and third weaknesses, integration along characteristics, is described in Sec.~\ref{sec:internal}.

\subsection{Transport, steady state and the hypersonic difficulty}

The left-hand side of Eq.~(\ref{eq:boltz}) is a linear advection equation for each velocity node, and all the machinery of computational fluid dynamics applies: finite volumes on body-fitted grids, discontinuous Galerkin elements, implicit time stepping.\cite{mieussens2000jcp,titarev2012,titarev2014,zhu2016} Two points deserve emphasis because they bear on accuracy rather than on efficiency.

The first is that explicit first-order transport, still common with the full collision integral because the operator dominates the cost, converges slowly in physical space and becomes diffusive when the cell is not small compared with the mean free path. Our first solutions for the sphere showed the consequence (Sec.~\ref{sec:sphere}). For relaxation models this is a solved problem: unified gas-kinetic schemes couple transport and collision within a cell,\cite{xu2010,huang2012,guo2013,liu2020,zhu2019} asymptotic-preserving time integrators remove the stiffness of the collision term,\cite{jin1999,filbet2010,dimarco2013} and the general synthetic iterative scheme reaches the steady state in tens of iterations at any Knudsen number.\cite{valougeorgis2003,wu2017fast,su2020gsis,su2021} With the full collision integral a unified scheme has been demonstrated at moderate speeds,\cite{liu2016} and an asymptotic-preserving one with two velocity components.\cite{boscheri2021} Newton-type iterations that keep the full quadratic operator in the residual and use the linearised one for the correction reach the steady state in a few outer steps;\cite{yin2026} with a macroscopic synthetic equation to accelerate the inner iteration they have been carried to $\Kn=0.001$ in one space dimension and to cavities at $\Kn=0.01$, for wall-driven and thermally driven flows at low speed.\cite{zhang2026} Carrying these ideas over to the full collision integral in hypersonic flow is, in our view, the most valuable algorithmic step now available, and it is largely untaken; the solutions for the sphere in Sec.~\ref{sec:sphere} take it for one body, up to Mach 10 at $\Kn\simeq0.09$.

The second is a property of the transport operator that no finite-volume scheme respects: in a steady flow, $f$ is discontinuous in velocity space along the directions that graze a convex body or emanate from a corner.\cite{sone1992,aoki2001,aoki2001m3as,kim2011,takata2013,takata2017,sone2007} A grid in velocity space smears such a jump over a cell, and the error falls only linearly with the spacing. Methods that integrate the equation along its characteristics, writing $f$ at a point as the wall distribution attenuated along the backward ray plus the gain collected on the way, place the jump exactly. This integral form is classical\cite{sone2007} but has been little used with the full collision integral; Sec.~\ref{sec:internal} shows what it gives.

The hypersonic difficulty itself is easily stated. Behind a Mach 20 shock the thermal speed is eleven times that of the free stream, while ahead of it the distribution is a beam whose width is one twentieth of the flow speed. A uniform velocity grid that resolves the beam and contains the hot gas needs several hundred nodes per direction; with 512 nodes per direction one copy of $f$, at 8 bytes for each number in double precision, occupies 1.1 gigabytes (GB) at a single spatial station, and the complex work arrays of the fast spectral operator several times more. The solutions discussed below were obtained by brute force within the memory of one graphics processor, by local grids for the cold beam, and by restricting the number of spatial stations. Adaptive and locally refined velocity grids,\cite{baranger2014,chen2012,arslanbekov2013,kolobov2007} and low-rank tensor representations of $f$,\cite{boelens2020,chikitkin2021} have been demonstrated mainly for relaxation models. For the full integral in hypersonic flow past a body they remain an opportunity.

\subsection{The methods in equations}\label{sec:eqs}

\begin{turnpage}
\begin{figure*}
\vspace*{-72pt}
\includegraphics[width=9.4in,height=4.6in,keepaspectratio]{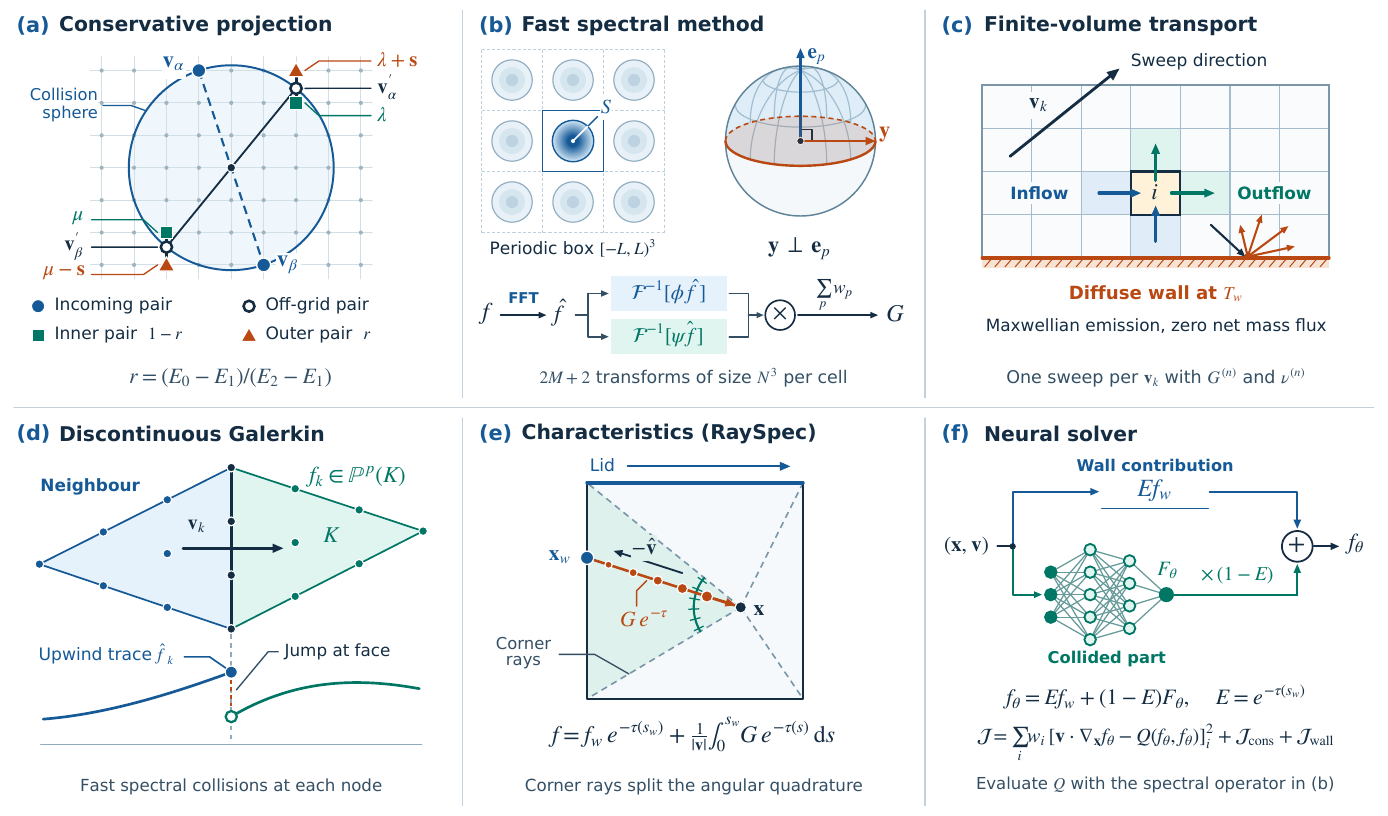}
\caption{\label{fig:methods}The deterministic methods of this article in schematic form. (a) Conservative projection: two grid nodes $\bv_\alpha$, $\bv_\beta$ collide; the post-collision velocities lie on the collision sphere but not on the grid, and each is shared between a node pair $\lambda$, $\mu$ inside the sphere and a pair $\lambda+s$, $\mu-s$ outside it with weights $1-r$ and $r$ that conserve mass, momentum and energy [Eqs.~(\ref{eq:projdelta}) and (\ref{eq:projr})]. (b) Fast spectral method: $f$ is periodised on a box that contains its support of radius $S$; FFT denotes the fast Fourier transform, $\mathcal F^{-1}$ its inverse and $\hat f$ the Fourier coefficients of $f$; for each of $M$ directions $\bm e_p$ on the half-sphere, with weights $w_p$, the kernel separates into a factor $\phi$ along $\bm e_p$ and a factor $\psi$ in the plane of the vectors $\bm y\perp\bm e_p$, and the gain $G$ becomes a sum of products of inverse transforms, on $N$ velocity nodes per direction [Eq.~(\ref{eq:fsmfast})]. (c) Finite-volume transport on the discrete velocity grid: for each node $\bv_k$ the cells are swept in the direction of $\bv_k$ with upwind fluxes and the collision terms $G^{(n)}$ and $\nu^{(n)}$ of the previous iterate [Eq.~(\ref{eq:dvm})]; a diffuse wall of temperature $T_w$ re-emits a Maxwellian of zero net mass flux [Eq.~(\ref{eq:wall})]. (d) Discontinuous Galerkin fast spectral method: a polynomial $f_k$ of degree $p$ in each element $K$, an upwind trace on the faces, and a fast spectral operator at every node [Eq.~(\ref{eq:dg})]. (e) Integration along characteristics (the solver that we call RaySpec, for rays with a spectral collision operator): the wall distribution $f_w$ at the foot $\bm x_w$ of the backward ray is attenuated by $e^{-\tau}$, with $\tau$ the optical depth, and the gain is collected along the ray [Eq.~(\ref{eq:ray})]; the angular quadrature is split along the directions of the corners, across which $f$ jumps. (f) Neural solver: a network $F_{\bm\theta}$ with the parameters $\bm\theta$ supplies the collided part of $f$ and is trained on the residual of the equation, with the collision term from panel (b) [Eq.~(\ref{eq:pinn})].}
\end{figure*}
\end{turnpage}

The algorithms of the methods used below are stated step by step in Appendix~\ref{app:alg} (Algorithms~\ref{alg:fsm}--\ref{alg:pinn}). Here we give the equations each of them solves, in one notation, so that the reader can see what is approximated and what is kept exact. We write the collision term as gain minus loss,
\begin{equation}
Q(f,f)=G[f]-\nu[f]\,f,\qquad \nu[f](\bv)=\int\!\!\int B\,f(\bv_*)\,\mathrm{d}\bm\Omega\,\mathrm{d}\bv_*,
\label{eq:gainloss}
\end{equation}
with $G$ the gain, the part of the integral that contains $f(\bv')f(\bv_*')$, and $\nu$ the collision frequency, and denote by $\bv_k$ and $w_k$ ($k=1,\dots,N_v$) the $N_v$ nodes and weights of a velocity grid with $N$ nodes per direction. Figure~\ref{fig:methods} shows the idea of each method in one picture.

\emph{Conservative projection.} The symmetrised collision integral at a node $\bv_\gamma$ is an eight-fold integral over the pre-collision velocities $\bv_\alpha$ and $\bv_\beta$, the impact parameter $b$, up to its largest value $b_m$, and the azimuth $\varepsilon$ of the plane of the collision,
\begin{eqnarray}
Q(\bv_\gamma)&=&\frac14\int\!\!\int\!\!\int_0^{b_m}\!\!\int_0^{2\pi}\bigl[\delta(\bv_\alpha-\bv_\gamma)+\delta(\bv_\beta-\bv_\gamma)-\delta(\bv'_\alpha-\bv_\gamma)-\delta(\bv'_\beta-\bv_\gamma)\bigr]\nonumber\\
&&\times\bigl(f'_\alpha f'_\beta-f_\alpha f_\beta\bigr)\,g\,b\,\mathrm{d}b\,\mathrm{d}\varepsilon\,\mathrm{d}\bv_\alpha\,\mathrm{d}\bv_\beta ,
\label{eq:proj8}
\end{eqnarray}
where $f_\alpha=f(\bv_\alpha)$, primes denote values after the collision, $g=|\bv_\alpha-\bv_\beta|$ is the relative speed and $\delta$, with a velocity as its argument, the Dirac function and not the rarefaction parameter. The integral is evaluated on a Korobov lattice\cite{korobov1992} of $N_\nu$ points $(\bv_{\alpha_\nu},\bv_{\beta_\nu},b_\nu,\varepsilon_\nu)$, which are numbered by the subscript $\nu$. The post-collision velocities do not fall on nodes. Each is replaced by two nodes. If the Greek letters stand for the integer index vectors of the nodes, $\lambda$ is the node nearest to $\bv'_\alpha$, $\mu=\alpha+\beta-\lambda$ its partner, and $\lambda+s$, $\mu-s$ a second pair, displaced by $s$ to a neighbouring vertex of the grid. With $\delta_{\lambda\gamma}$ the Kronecker symbol,
\begin{eqnarray}
\delta(\bv'_\alpha-\bv_\gamma)&\to&(1-r_\nu)\,\delta_{\lambda\gamma}+r_\nu\,\delta_{\lambda+s,\gamma},\nonumber\\
\delta(\bv'_\beta-\bv_\gamma)&\to&(1-r_\nu)\,\delta_{\mu\gamma}+r_\nu\,\delta_{\mu-s,\gamma},
\label{eq:projdelta}
\end{eqnarray}
\begin{equation}
r_\nu=\frac{E_0-E_1}{E_2-E_1},\quad E_0=v_\alpha^2+v_\beta^2,\quad E_1=v_\lambda^2+v_\mu^2,\quad E_2=v_{\lambda+s}^2+v_{\mu-s}^2 .
\label{eq:projr}
\end{equation}
The choice of partners conserves momentum and the weight $r_\nu$ conserves energy, for every cubature point separately. The product of the distribution at the post-collision velocities is interpolated as
\begin{equation}
f'_\alpha f'_\beta\;\to\;\bigl(f_\lambda f_\mu\bigr)^{1-r_\nu}\bigl(f_{\lambda+s}f_{\mu-s}\bigr)^{r_\nu},
\label{eq:projinterp}
\end{equation}
which equals $f_\alpha f_\beta$ when $f$ is a Maxwellian on the grid, so that equilibrium is an exact zero of the discrete operator.\cite{tcheremissine1998,tcheremissine2006} Section~\ref{sec:projection} returns to the origin and significance of this construction.

\emph{Fast spectral method.} On a periodic box $[-L,L)^3$ in velocity space the distribution is a trigonometric polynomial, $f(\bv)=\sum_{\bm l}\hat f_{\bm l}\exp(i\pi\,\bm l\cdot\bv/L)$, with integer wave vectors $\bm l$ and Fourier coefficients $\hat f_{\bm l}$, and the Galerkin projection of the collision integral, truncated at a radius $R$ fixed by the support radius $S$ of $f$ (Algorithm~\ref{alg:fsm}), is a weighted convolution,
\begin{equation}
\hat Q_{\bm k}=\sum_{\bm l+\bm m=\bm k}\bigl[\beta(\bm l,\bm m)-\beta(\bm m,\bm m)\bigr]\hat f_{\bm l}\hat f_{\bm m},
\label{eq:fsmconv}
\end{equation}
where $\bm k$ and $\bm m$ are wave vectors as well and the kernel modes $\beta(\bm l,\bm m)$ contain the collision kernel; its cost is $O(N^6)$.\cite{pareschi2000} In the Carleman representation the kernel modes separate, for each of $M$ directions $\bm e_p$ on the half-sphere with quadrature weights $w_p$, into a factor $\phi_R$ along $\bm e_p$ and a factor $\psi_R$ in the plane perpendicular to it,\cite{mouhot2006,wu2013}
\begin{equation}
\beta(\bm l,\bm m)\simeq\sum_{p=1}^{M}w_p\,\phi_R(\bm l\cdot\bm e_p)\,\psi_R(|\bm m\times\bm e_p|),
\label{eq:fsmsep}
\end{equation}
with
\begin{equation}
\phi_R(s)=\int_{-R}^{R}|\rho|\,e^{i\pi\rho s/L}\,\mathrm{d}\rho,\qquad
\psi_R(s)=\int_{|\bm y|<R}e^{i\pi y_1s/L}\,\mathrm{d}y_1\,\mathrm{d}y_2=\frac{2RL}{s}\,J_1\!\left(\frac{\pi Rs}{L}\right)
\label{eq:fsmphi}
\end{equation}
for hard spheres (with a modified radial weight in $\phi_R$ for other viscosity laws), where $s$ stands for the arguments in Eq.~(\ref{eq:fsmsep}), $\rho$ is a length along $\bm e_p$, $\bm y=(y_1,y_2)$ a vector of the perpendicular plane and $J_1$ the Bessel function of the first kind of order one. With Eq.~(\ref{eq:fsmsep}) the convolution of Eq.~(\ref{eq:fsmconv}) becomes a sum of pointwise products of inverse transforms,
\begin{equation}
G=\sum_{p=1}^{M}w_p\,\mathcal F^{-1}\bigl[\phi_R(\bm l\cdot\bm e_p)\hat f_{\bm l}\bigr]\;\mathcal F^{-1}\bigl[\psi_R(|\bm l\times\bm e_p|)\hat f_{\bm l}\bigr],\qquad \nu=\mathcal F^{-1}\bigl[\beta(\bm l,\bm l)\hat f_{\bm l}\bigr],
\label{eq:fsmfast}
\end{equation}
where $\mathcal F^{-1}$ is the inverse fast Fourier transform. The cost is $2M+2$ transforms, two for each direction, one for $\nu$ and one for the coefficients $\hat f_{\bm l}$, with $M=32$ directions in the square cavity and 13 to 288 over all the solutions shown here. The discrete operator conserves mass, but momentum and energy only to the accuracy of the discretisation. They are restored by the smallest correction in the least-squares sense, $\bm Q\leftarrow\bm Q-\mathsf C^{T}(\mathsf C\mathsf C^{T})^{-1}\mathsf C\bm Q$, where $\bm Q$ is the vector of the values of $Q$ at the nodes, the superscript $T$ denotes the transpose and the five rows of $\mathsf C$ are $w_k(1,\bv_k,v_k^2)$,\cite{gamba2009} or by a correction of the gain with the same purpose. That a Maxwellian be an exact zero of the operator is a different property. It is obtained by evaluating $Q(f,f)-Q(\mathcal M[f],\mathcal M[f])$, with $\mathcal M[f]$ the local Maxwellian on the grid,\cite{filbet2015} and does not by itself conserve momentum and energy when $f$ is not a Maxwellian. Algorithm~\ref{alg:fsm} states which solver has which property.

\emph{Relaxation models.} The models with which Sec.~\ref{sec:models} compares replace Eq.~(\ref{eq:gainloss}) by
\begin{equation}
Q_{\rm model}=\nu\,\bigl(f^{+}-f\bigr),\quad f^{+}_{\rm BGK}=\mathcal M,\quad f^{+}_{\rm S}=\mathcal M\Bigl[1+\frac{(1-\Pr)\,\bm c\cdot\bq}{5pRT}\Bigl(\frac{c^2}{RT}-5\Bigr)\Bigr],
\label{eq:models}
\end{equation}
where $f^{+}$ is the target distribution, $\mathcal M$ the local Maxwellian, $\bm c=\bv-\bm u$ the velocity relative to the mean velocity $\bm u$ and $\nu=p/\mu$, and $p$, $\mu$, $T$, $\bq$ and $R$ are here the pressure, the viscosity, the temperature, the heat flux and the gas constant. The Shakhov form\cite{shakhov1968} restores the Prandtl number $\Pr=2/3$ that the Bhatnagar--Gross--Krook (BGK) model\cite{bgk1954} misses; the subscripts BGK and S in Eq.~(\ref{eq:models}) denote these two models.

\emph{Discrete-velocity finite-volume scheme.} With Eq.~(\ref{eq:gainloss}) evaluated from the previous iterate $f^{(n)}$, $n$ counting the iterations, the steady equation for each node $\bv_k$ is linear, and a first-order upwind balance over a cell $i$ of volume $V_i$ with faces $j$ of area $A_j$ and outward normal $\bm n_j$ reads
\begin{equation}
\Bigl(\nu^{(n)}_{k,i}V_i+\!\!\sum_{j:\,\bv_k\cdot\bm n_j>0}\!\!A_j\,\bv_k\!\cdot\!\bm n_j\Bigr)f^{(n+1)}_{k,i}=V_iG^{(n)}_{k,i}-\!\!\sum_{j:\,\bv_k\cdot\bm n_j<0}\!\!A_j\,\bv_k\!\cdot\!\bm n_j\,f^{(n+1)}_{k,\mathrm{nb}(j)} ,
\label{eq:dvm}
\end{equation}
where $\mathrm{nb}(j)$ is the neighbour of the cell across the face $j$. It is solved by one sweep in the direction of $\bv_k$. At a diffuse wall of temperature $T_w$ and velocity $\bm U_w$ the re-emitted molecules are Maxwellian, with a density $\rho_w$ fixed by zero net mass flux:
\begin{equation}
f(\bv)=\rho_w\,M_w(\bv)\ \ (\bv\cdot\bm n>0),\qquad \rho_w=-\frac{\int_{\bv\cdot\bm n<0}\bv\cdot\bm n\,f\,\mathrm{d}\bv}{\int_{\bv\cdot\bm n>0}\bv\cdot\bm n\,M_w\,\mathrm{d}\bv},
\label{eq:wall}
\end{equation}
$\bm n$ being the normal into the gas and $M_w$ the wall Maxwellian of unit density.

\emph{Discontinuous Galerkin fast spectral method.} In each element $K$ and for each node $\bv_k$, $f_k$ is a polynomial of degree $p$ that satisfies, for every test polynomial $\varphi$,
\begin{equation}
\int_K\varphi\,\frac{\partial f_k}{\partial t}\,\mathrm{d}\bx-\int_K f_k\,\bv_k\cdot\nabla\varphi\,\mathrm{d}\bx+\oint_{\partial K}\varphi\,\widehat{f_k}\;\bv_k\cdot\bm n\,\mathrm{d}s=\int_K\varphi\,Q_k(f,f)\,\mathrm{d}\bx ,
\label{eq:dg}
\end{equation}
where $\partial K$ is the boundary of the element, $\mathrm{d}s$ an element of it and $\bm n$ here its outward normal, $\widehat{f_k}$ is the upwind trace (the interior value where $\bv_k\cdot\bm n>0$, the neighbour's or the wall's otherwise), and $Q_k$, the collision integral at the node $\bv_k$, is evaluated at every solution node by a fast spectral operator.\cite{jaiswal2019dgfs} For the normal shock this operator is that of Eq.~(\ref{eq:fsmfast}), and the steady equation is solved without time steps, by sweeps over the elements, as in the implicit method of Su \emph{et al.}\cite{su2020dg} For the cylinder we used the published solver of Jaiswal \emph{et al.},\cite{jaiswal2019dgfs} which marches in time and is built on the fast spectral method of Gamba \emph{et al.}\cite{gamba2017} That method factorises the same integral in another way, with a quadrature over the relative speed as well as over directions. We added to the solver a correction of the gain that restores the conservation of mass, momentum and energy (Algorithm~\ref{alg:dgfs}).

\emph{Integration along characteristics.} For a steady flow, Eqs.~(\ref{eq:boltz}) and (\ref{eq:gainloss}) integrate exactly along the straight line through $\bx$ in the direction $-\hat{\bv}=-\bv/|\bv|$ back to its foot $\bx_w$ on a wall, at distance $s_w$:
\begin{eqnarray}
f(\bx,\bv)&=&f_w(\bx_w,\bv)\,e^{-\tau(s_w)}+\frac{1}{|\bv|}\int_0^{s_w}G(\bx-s\hat{\bv},\bv)\,e^{-\tau(s)}\,\mathrm{d}s,\nonumber\\
\tau(s)&=&\frac{1}{|\bv|}\int_0^{s}\nu(\bx-s'\hat{\bv},\bv)\,\mathrm{d}s' .
\label{eq:ray}
\end{eqnarray}
Here $s$ is the distance from $\bx$ along this line and $\tau(s)$ the optical depth, the mean number of collisions over that distance. The first term is the distribution $f_w$ emitted by the wall, Eq.~(\ref{eq:wall}), attenuated by collisions, and the second is the gain collected on the way.\cite{sone2007} The right-hand side defines a map $f\mapsto\mathcal K[f]$ whose fixed point is the solution; the velocity quadrature at each point is split along the directions towards the corners, across which $f_w$ jumps.

\emph{Direct simulation Monte Carlo.} DSMC represents $f$ by $N$ particles, each standing for $F_N$ molecules, and splits a time step $\Delta t$ into free flight and collisions among the particles of a cell of volume $V_c$, a splitting whose error is of first order in $\Delta t$.\cite{bobylev2001} A pair $(i,j)$ in a cell collides during the step with probability
\begin{equation}
P_{ij}=\frac{F_N\,\sigma_{ij}\,g_{ij}\,\Delta t}{V_c},
\label{eq:dsmcp}
\end{equation}
$\sigma_{ij}$ being the total cross-section and $g_{ij}$ the relative speed. The schemes differ in how they sample this probability: the no-time-counter scheme\cite{bird1994} examines $\tfrac12N_c(N_c-1)F_N(\sigma g)_{\max}\Delta t/V_c$ pairs of the $N_c$ particles in the cell and accepts each with probability $\sigma g/(\sigma g)_{\max}$, where $(\sigma g)_{\max}$ is the largest product of cross-section and relative speed in the cell, while the Bernoulli-trials schemes test each selected pair once.\cite{belotserkovskii1975,stefanov2011,roohi2016} In the language of this section, DSMC is a method in which the free flight is coupled to the collision step on an adaptive velocity grid: the nodes are the particle velocities, which adjust themselves at random to the distribution, while their weights stay fixed. A deterministic solver does the reverse; it keeps the nodes and changes the values of $f$ on them. This is why DSMC pays nothing for a high Mach number, and why its sampling is thinnest in the tails. Section~\ref{sec:nparticle} asks which equation this procedure solves.

\emph{Neural solver.} We give the network solver of Sec.~\ref{sec:nn} in the form in which it was used for the cavity.\cite{roohi_corner} It writes the solution in the form of Eq.~(\ref{eq:ray}), $f_{\bm\theta}=f_wE+(1-E)F_{\bm\theta}$, where $\bm\theta$ stands for the parameters of the network, $E=e^{-\tau(s_w)}$ is the probability of flying from the wall to $\bx$ without a collision, evaluated with the optical depth of the gas at rest, and $F_{\bm\theta}$, a small network, stands for the rest, mainly molecules that have collided. The parameters are determined, as in Ref.~\onlinecite{roohi_corner}, by minimising the residual of Eq.~(\ref{eq:boltz}),
\begin{equation}
J(\bm\theta)=\sum_{i}w_i\bigl[\bv_i\cdot\nabla_{\bx}f_{\bm\theta}-Q(f_{\bm\theta},f_{\bm\theta})\bigr]^2_{(\bx_i,\bv_i)}+J_{\rm cons}+J_{\rm wall},
\label{eq:pinn}
\end{equation}
over random collocation points $(\bx_i,\bv_i)$ with weights $w_i$, the collision term being evaluated by Eq.~(\ref{eq:fsmfast}) and the last two terms penalising the residuals of the conservation laws and of the wall mass balance.

\subsection{Why several solvers}

No single code, however carefully verified, can show that a number is right. For the normal shock and the cylinder the fast spectral method, the conservative projection method and a discontinuous Galerkin fast spectral method were applied to the same problems; the first and the last both evaluate the collision integral by a fast Fourier spectral method, the same one for the shock and two that are factorised differently for the cylinder, with unrelated treatments of transport, while the projection method shares neither the representation of the collision integral nor its quadrature with them; there are thus two independent evaluations of the collision term and three of the transport. The projection solutions were computed with our own implementation of the method, following Dodulad and Tcheremissine.\cite{dodulad2013} DSMC, which shares nothing with any of them, was run for the shock with the ensemble sizes needed for the fourth-order moments. The sphere, the square and the cubic cavity, the channel, the step and the shock tube rest on the fast spectral operator alone, and their checks are correspondingly weaker. Agreement among methods with unrelated errors is the nearest thing to proof that the subject allows, and its absence, as in one case below, is informative.

\section{The conservative projection method: origin, development and significance}\label{sec:projection}

Of the two evaluations of the collision integral on which this article rests, the conservative projection method has the longer history and is the less known outside the Russian-language literature. Its history explains several features of the present results.

\emph{Origin.} Direct numerical solution of the Boltzmann equation began in the late 1960s with Monte Carlo evaluation of the collision integral on a velocity grid, by Nordsieck, Hicks and Yen\cite{nordsieck1967,yen1984} in the United States and by Cheremisin (Tcheremissine in the later literature) in Moscow. The first iterates for the shock wave appeared in 1969,\cite{cheremisin1969} and converged solutions for the shock wave, heat conduction between plates and Couette flow of a hard-sphere gas in 1970,\cite{cheremisin1970} with as few as 32 random collisions for each value of the collision integral. A plane flow, that past a plate at Mach 2, followed in 1973.\cite{cheremisin1973} Regular quadratures were developed in Moscow as well.\cite{aristov2001} All these schemes met the same obstacle. A quadrature of the five-fold integral does not conserve mass, momentum and energy, and the errors accumulate along a relaxation until the solution drifts away from the conservation laws that define the flow. In 1976 and 1980 Aristov and Tcheremissine\cite{aristov1976,aristov1980} introduced the splitting of the kinetic operator into free transport and spatially homogeneous relaxation, which is now universal, and restored the invariants after each relaxation step by a correction of $f$. The correction removed the drift but acted on the result of the quadrature, not on its cause.

\emph{The projection.} The step that defines the method was taken in 1997--1998.\cite{tcheremissine1997,tcheremissine1998} If the integral is written in the symmetrised form of Eq.~(\ref{eq:proj8}), each cubature point is one collision, with two pre-collision velocities on the grid and two post-collision velocities off it. Replacing each off-grid velocity by two nodes with the weights of Eqs.~(\ref{eq:projdelta}) and (\ref{eq:projr}) makes every single collision conserve mass, momentum and energy, so that the sum conserves them to rounding error whatever the number of cubature points and however coarse the grid. The interpolation of Eq.~(\ref{eq:projinterp}) adds the second property, that the discrete Maxwellian is an exact zero of the operator, without which a conservative scheme still relaxes to the wrong equilibrium. The two properties together are what a finite-volume scheme provides for the Euler equations, discrete conservation and a preserved steady state, and they were obtained for the Boltzmann collision integral before the corresponding corrections were devised for spectral methods.\cite{gamba2009,filbet2015}

\emph{Development.} Because the molecular model enters Eq.~(\ref{eq:proj8}) only through the map from $(\bv_\alpha,\bv_\beta,b,\varepsilon)$ to the post-collision velocities, the method accepts any central potential at no change of cost; it was applied to Lennard-Jones and other potentials from 1999,\cite{popov1999} and later to potentials from quantum-mechanical calculations.\cite{dodulad2014} The treatment of high-speed flows, in which the cubature must follow a distribution that is narrow ahead of a shock and broad behind it, followed in 2006,\cite{tcheremissine2006} unsteady shock flows in narrow channels and an implementation on graphics processors in 2010,\cite{kloss2010unsteady,kloss2010gpu} at about the same time as the kinetic solvers of Frezzotti \emph{et al.}\cite{frezzotti2011a} on such processors. A multipoint projection extended the method to mixtures of very different molecular masses,\cite{dodulad2012,dodulad2016} and the same construction applied to the Wang Chang--Uhlenbeck equation, with a distribution for each internal level and conservation of the total energy in every collision, gave a method for polyatomic gases.\cite{tcheremissine2012} The shock structure in a monatomic gas was computed with a stated accuracy in 2013,\cite{dodulad2013} and a recent variant accelerates the cubature by discarding contributions below a threshold.\cite{tcheremissine2023} The method also underlies the Unified Flow Solver, which couples kinetic and continuum regions on adaptive meshes.\cite{kolobov2007,arslanbekov2013}

\emph{Significance for the present results.} Three of the results of this article depend on the method in a way that goes beyond providing one more curve. First, the projection and the fast spectral operator share nothing: the representation of $f$ (node values in a sphere against Fourier modes in a periodic box), the quadrature (a number-theoretic lattice in eight dimensions against a product rule on the sphere), the treatment of conservation (exact in each collision against a correction) and the error (second order in the grid spacing plus a quasi-random cubature error against spectral accuracy plus aliasing) are all different. Their agreement to about one percent on the fourth-order moments of the shock (Sec.~\ref{sec:shock}) is therefore a statement about the Boltzmann equation and not about a code. Second, the projection has no periodic box and no truncation of the relative speed, the two approximations of the spectral method that are hardest to control at high Mach number, so that agreement at Mach 20 to 50 tests exactly what is most in doubt. Third, the nitrogen shock of Sec.~\ref{sec:real}, the only solution here in which the internal states are resolved, exists because the projection carries over to discrete rotational levels with no new approximation.

\emph{Limits.} The method has the limitations of its construction. The grid is uniform, so the spacing needed by the cold free stream is imposed on the hot gas, and the number of nodes grows as the cube of the Mach number. The accuracy in velocity space is of second order. The cubature error falls as the inverse of the number of lattice points for smooth integrands but more slowly when $f$ is discontinuous,\cite{alekseenko2014} which is the situation near a wall. The explicit collision step must keep $f$ non-negative, which limits the time step. And the method has been published in a form that is harder to reproduce than the spectral one: a large part of the literature is in translation, and no reference implementation has been openly available. We regard the last point as the one most worth correcting.

\section{The normal shock: from benchmark to physics}\label{sec:shock}

\subsection{How well the structure is known}

The plane shock wave is the oldest test of kinetic theory.\cite{mottsmith1951,liepmann1962,robben1966,schmidt1969,bird1970shock,hicks1972,alsmeyer1976,holtz1983} For hard spheres, solutions on a velocity grid with random sampling of the collision integral had been obtained by 1970;\cite{cheremisin1970} those without random sampling date from Ohwada,\cite{ohwada1993} and high-accuracy projection and discrete-ordinate solutions have been reported.\cite{dodulad2013,malkov2015} The limit of infinite Mach number was analysed by Cercignani \emph{et al.}\cite{cercignani1999} and Takata \emph{et al.};\cite{takata2000} shocks in binary mixtures have also been solved deterministically.\cite{kosuge2001,raines2002,josyula2011}

\begin{figure*}
\includegraphics[width=\textwidth]{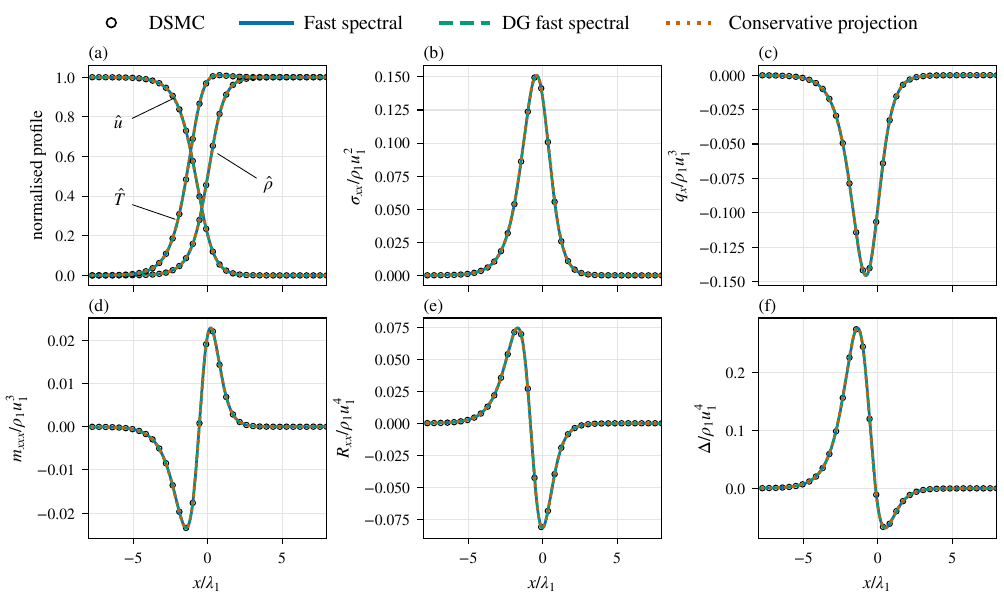}
\caption{\label{fig:shockprof}Structure of a Mach 10 shock in a hard-sphere gas from three deterministic solutions of the Boltzmann equation and from DSMC (every ninth sample shown); DG stands for discontinuous Galerkin. (a) Density $\hat\rho$, temperature $\hat T$ and velocity $\hat u$, each scaled to run between its upstream and downstream values. (b) Normal stress $\sigma_{xx}$. (c) Heat flux $q_x$. (d) Third moment $m_{xxx}$. (e), (f) Fourth-order moments $R_{xx}$ and $\Delta$. Distances are in upstream mean free paths $\lambda_1$, with the origin at the density midpoint; moments are scaled with the upstream density $\rho_1$ and speed $u_1$.}
\end{figure*}

\begin{figure*}
\includegraphics[width=\textwidth]{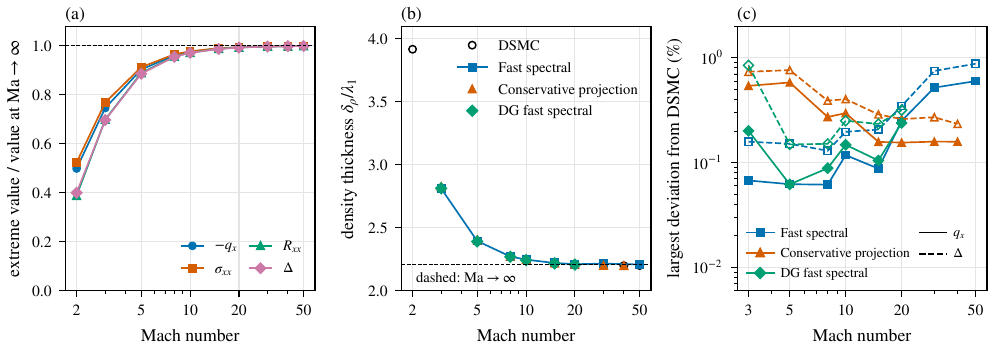}
\caption{\label{fig:shocktrend}Hard-sphere shock from Mach 2 to 50. (a) Extreme values of the heat flux, normal stress and fourth-order moments, scaled with $\rho_1u_1^n$, where $\rho_1$ and $u_1$ are the upstream density and speed and $n$ is the order of the moment (2 for the stress, 3 for the heat flux, 4 for $R_{xx}$ and $\Delta$), and divided by their values in the infinite-Mach solution (DSMC). (b) Maximum-slope density thickness $\delta_\rho$. (c) Largest deviation of each deterministic solution from DSMC over $|x|\le8\lambda_1$, with $x$ the distance from the density midpoint, as a percentage of the peak of the profile, for the heat flux (full lines, filled symbols) and $\Delta$ (dashed lines, open symbols); the values include the statistical scatter of DSMC. DG stands for discontinuous Galerkin.}
\end{figure*}

Figure~\ref{fig:shockprof} shows the Mach 10 hard-sphere shock from the three deterministic solvers and from DSMC. Besides density, velocity and temperature it shows the normal stress $\sigma_{xx}$, the heat flux $q_x$, the traceless third moment $m_{xxx}=\int(c_x^3-\tfrac35c_xc^2)f\,\mathrm{d}\bv$ and the fourth-order moments\cite{struchtrup2005} $R_{xx}=\int(c^2-7RT)(c_x^2-\tfrac13c^2)f\,\mathrm{d}\bv$ and $\Delta=\int c^4f\,\mathrm{d}\bv-15\rho(RT)^2$, where $\bm c=\bv-\bm u$ is the velocity relative to the mean velocity $\bm u$ and $c_x$ its component along the flow, $\rho$ is the density and $R$ here the gas constant, and $f$ is normalised to the mass density. The two fourth-order moments vanish for a Maxwellian and for Grad's 13-moment distribution, so they measure what a 13-moment description leaves out. The curves cannot be told apart. Figure~\ref{fig:shocktrend}(c) quantifies this from Mach 3 to 50, against the DSMC profiles as sampled, without smoothing: the largest deviation of a deterministic heat-flux profile from DSMC, relative to the peak, lies between 0.06\% and 0.60\%, and that of $\Delta$ between 0.13\% and 0.88\%. For $m_{xxx}$ and $R_{xx}$ it is below 0.9\% except at Mach 3 and 5, where it reaches 1.0--1.3\% for the projection and discontinuous Galerkin solutions, and in the infinite-Mach limit, where it reaches 1.6\% for $m_{xxx}$. These figures measure the mutual consistency of the methods and include the residual scatter of DSMC. They are not bounds on the error of any one of them, because errors of the same sign in two methods do not appear in their difference. Nor is the coverage uniform: all three deterministic solvers were run from Mach 3 to 20, two at Mach 30 and in the infinite-Mach limit, the projection method alone at Mach 40 and the fast spectral method alone at Mach 50, and the Mach 2 solution is from DSMC only. The maximum-slope density thickness $\delta_\rho$, which is the rise of the density divided by its largest gradient [Fig.~\ref{fig:shocktrend}(b)], is $2.241\lambda_1$ from DSMC at Mach 10 and 2.246, 2.245 and 2.242 from the three deterministic solvers, with $\lambda_1$ the upstream mean free path.

We draw two conclusions. Where at least two deterministic solvers and DSMC are available, the hard-sphere shock structure is consistent among them to better than one percent in the stress, the heat flux and $\Delta$ and to between one and two percent in $m_{xxx}$ and $R_{xx}$, which makes it a reference against which closures, model equations and new solvers can be tested at that level; the profiles are public.\cite{boltzmannsi} And the stochastic and deterministic methods confirm each other at a level that neither could certify alone, because DSMC cannot easily bound its own bias at this level and a deterministic solver cannot see its own quadrature error.

\subsection{Hypersonic freezing}

With the profiles scaled by the upstream density and speed, the extreme values of the heat flux, the normal stress and the fourth-order moments approach those of the infinite-Mach solution [Fig.~\ref{fig:shocktrend}(a)]. At Mach 5 the scaled peaks of $q_x$, $\sigma_{xx}$, $R_{xx}$ and $\Delta$ have reached 89--91\% of their limits, and at Mach 10, 97--98\%; the thickness is within 2\% of its limiting value of about $2.2\lambda_1$ by Mach 10. In these four peak values and in its thickness, therefore, the hard-sphere shock at Mach 10 is within 3\% of the infinitely strong shock. We do not extend the statement to the other moments, to the shape of the profiles or to the distribution function. It is a kinetic counterpart of the Mach-number independence principle of inviscid hypersonics, and its practical corollary is limited in the same way: for hard spheres, a solver validated at Mach 10 has already reproduced peaks and a thickness within about 3\% of those at Mach 50. It has not been tested on the resolution of the cold beam and the truncation of the velocity domain, which are matters of the velocity grid and must still be checked at each Mach number. For a gas whose viscosity varies as a power of temperature other than one half the thickness in upstream mean free paths continues to change with Mach number,\cite{alsmeyer1976,bird1994} and even this statement must be re-examined; we return to this in Sec.~\ref{sec:real}.

\subsection{Which terms carry the heat flux}

\begin{figure*}
\includegraphics[width=\textwidth]{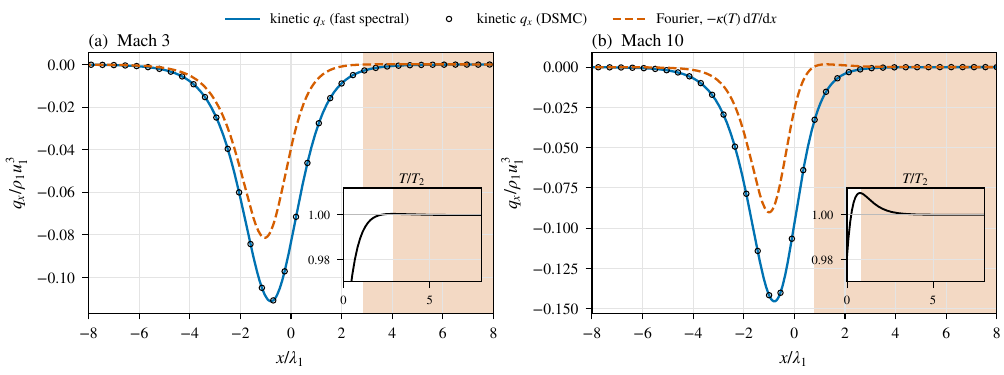}
\caption{\label{fig:shockfourier}Heat flux in a hard-sphere shock at (a) Mach 3 and (b) Mach 10: kinetic value from the fast spectral solution and from DSMC, and the value given by Fourier's law with the first-approximation hard-sphere conductivity $\kappa$ evaluated on the fast spectral temperature profile. In the shaded region downstream of the temperature maximum (insets, with $T_2$ the downstream temperature) the temperature falls with $x$ while the heat flux remains directed upstream, so that heat flows from colder to hotter gas.}
\end{figure*}

The temperature in a strong shock overshoots its downstream value, as Yen showed in 1966.\cite{yen1966} In the hard-sphere solutions the maximum exceeds the downstream temperature by 0.04\% at Mach 3 and by 1.0\% at Mach 10, where it lies $0.7\lambda_1$ behind the density midpoint. Downstream of the maximum the temperature falls, yet the heat flux keeps its sign: heat continues to flow upstream, towards the hotter gas at the maximum [Fig.~\ref{fig:shockfourier}]. At the temperature maximum, where Fourier's law gives zero, the heat flux at Mach 10 is still a quarter of its peak value. Ahead of the maximum the heat flux has the Fourier sign but not the Fourier magnitude: with the first-approximation hard-sphere conductivity,\cite{chapman1970,loyalka2007} Fourier's law gives 62\% of the peak at Mach 10 and 73\% at Mach 3, and places it further downstream.

That gradient transport fails in a shock is not new: the Burnett equations,\cite{burnett1935,salomons1992} Grad's moment equations and their regularisations,\cite{grad1949,struchtrup2003,torrilhon2004,gu2009,cai2014,timokhin2017} and modified constitutive relations\cite{myong1999,greenshields2007} were all developed in response.\cite{hadjiconstantinou2006} What deterministic solutions add is the ability to say which terms carry the heat instead. The transport equation for the heat flux contains, besides the Fourier term, a term in the divergence of the stress and terms in the gradients of the fourth-order moments.\cite{struchtrup2005,torrilhon2016} With all of these available from $f$ to between a fraction of a percent and about one percent, the balance can be closed term by term. The result, reported in detail elsewhere,\cite{roohi_fourth} is that behind the temperature maximum the stress term opposes the reversed heat flux and the fourth-order moments sustain it, and that the regularised 13- and 26-moment equations, which close these moments by gradients, contain the mechanism but overestimate the heat flux at the temperature maximum by factors of 1.6--2.2 and 1.35--1.7. The cause is in the distribution itself: far upstream, where the density has completed a thousandth of its rise, fewer than one molecule in a thousand travels against the flow, yet those molecules carry most of the stress and heat flux and nearly all of the fourth moment.\cite{roohi_r13} No closure built on local gradients can represent a population that has come from the other side of the shock. This is a statement about the tail of $f$, which is where a histogram is emptiest; a deterministic solution has a larger relative error there too, but one that refinement of the grid can measure and reduce.

\section{Hypersonic flow past a cylinder}\label{sec:cylinder}

\subsection{Agreement at the level of the loads and of the field}

\begin{figure*}
\includegraphics[width=\textwidth]{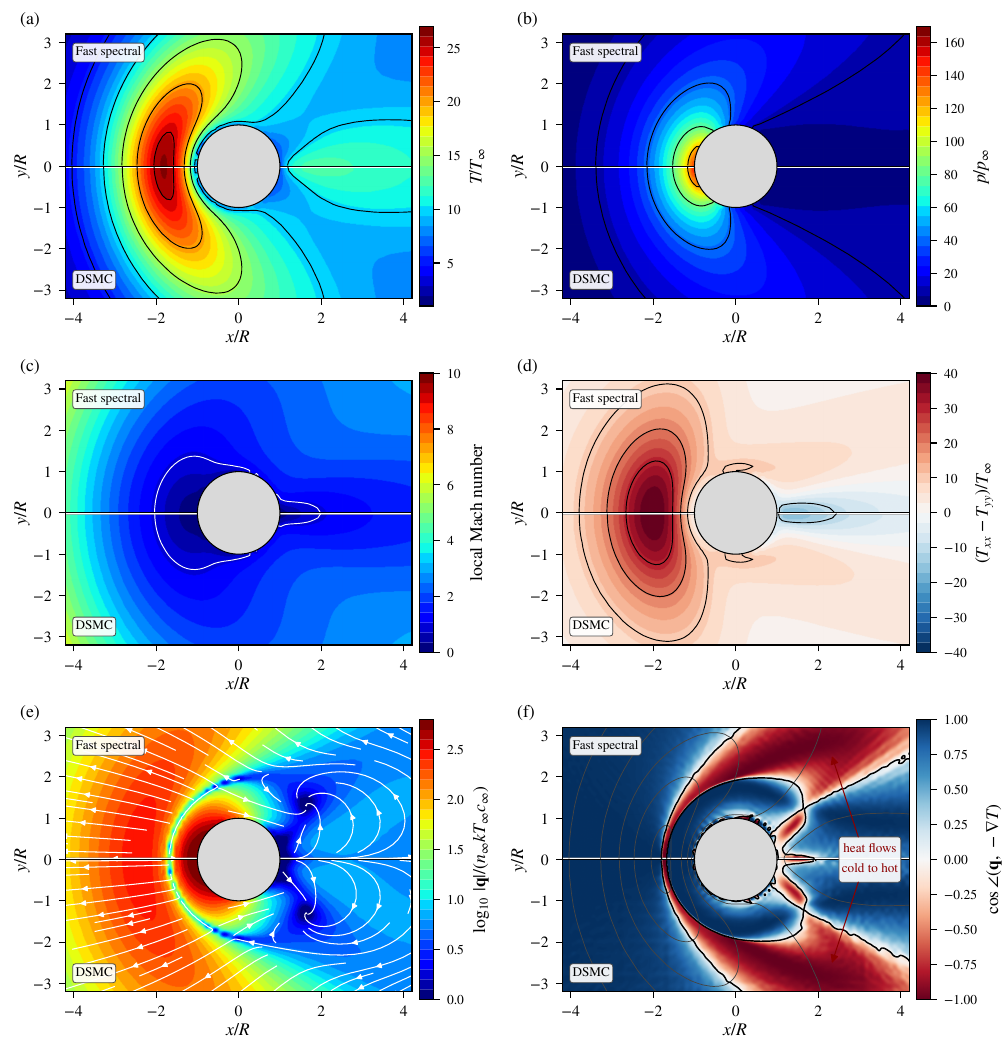}
\caption{\label{fig:cyl}Mach 10 flow of argon past a cylinder at $\Kn=0.25$ (variable hard spheres, wall at $2.5\,T_\infty$); $R$ is the radius of the cylinder, and the subscript $\infty$ denotes the free stream. In every panel the upper half is the fast spectral solution of the Boltzmann equation and the lower half is DSMC. (a) Temperature, with isotherms at 5, 10, 15, 20 and 25 $T_\infty$. (b) Pressure, with isobars at 10, 40, 80 and 120 $p_\infty$. (c) Local Mach number; the white line is the sonic line. (d) Difference of the kinetic temperatures $T_{xx}$ along and $T_{yy}$ across the free stream, with contours at $-10$, 10, 20 and 30 $T_\infty$. (e) Magnitude of the heat flux $\bq$ (logarithmic scale), with $c_\infty=\sqrt{kT_\infty/m}$, and heat-flux lines. (f) Cosine of the angle between the heat-flux vector and $-\nabla T$: red marks heat flowing from colder to hotter gas, the thick black line is where the two vectors are perpendicular, and the thin lines are the isotherms of panel (a); the colour fades to white where the heat flux or the temperature gradient is negligible. Both solutions are shown as computed, without smoothing.}
\end{figure*}

The Mach 10 flow of argon past a cylinder (Fig.~\ref{fig:cyl}) is the standard two-dimensional test of rarefied hypersonics.\cite{lofthouse2007,lofthouse2008,moss2005,volkov2017cyl} We solved it with the variable-hard-sphere kernel (viscosity index 0.81) and a diffuse wall at 2.5 times the free-stream temperature $T_\infty$, at Knudsen numbers of 0.25, 0.1, 0.05 and 0.01 based on the diameter, using the fast spectral method on polar grids, the conservative projection method and, at the two larger Knudsen numbers, the discontinuous Galerkin fast spectral method; DSMC solutions were computed with the open-source code SPARTA (Stochastic PArallel Rarefied-gas Time-accurate Analyzer).\cite{plimpton2019} In this and the next section the subscript $\infty$ denotes the free stream, $n$ is the number density, $m$ the molecular mass, $k$ the Boltzmann constant and $p=nkT$ the pressure.

\begin{figure*}
\includegraphics[width=\textwidth]{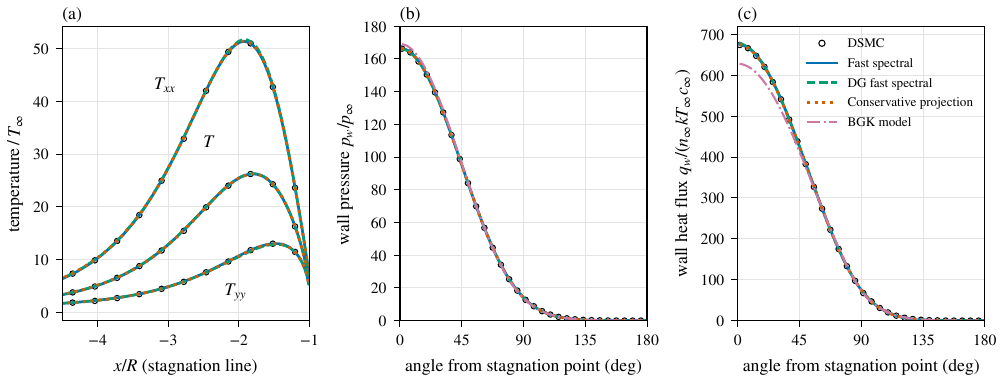}
\caption{\label{fig:cyllines}The cylinder flow of Fig.~\ref{fig:cyl} on lines. (a) Temperature and the kinetic temperatures $T_{xx}$ and $T_{yy}$ on the stagnation line. (b) Wall pressure $p_w$ and (c) wall heat flux $q_w$ against the angle from the stagnation point, from three deterministic solutions of the Boltzmann equation, from DSMC (symbols) and from the BGK model solved with the same scheme as the fast spectral solution. DG stands for discontinuous Galerkin.}
\end{figure*}

At $\Kn=0.25$ the drag coefficient is 1.8087 from the fast spectral solution and 1.8081 from DSMC; the stagnation-point pressure and heat flux agree to 0.05\% and 0.16\%, and the total heat transfer to 0.17\%. Along the wall [Fig.~\ref{fig:cyllines}(c)] the heat flux from the fast spectral, projection and discontinuous Galerkin solutions differs from DSMC by at most 0.3\%, 0.2\% and 0.7\% of its stagnation value. On the stagnation line [Fig.~\ref{fig:cyllines}(a)] the peak temperature is $26.25\,T_\infty$ against 26.23 from DSMC, and the kinetic temperatures along and across the flow, which differ by a factor of four at the peak, agree to the same accuracy. The BGK model solved with the same transport scheme is included in Figs.~\ref{fig:cyllines}(b) and \ref{fig:cyllines}(c) for scale: its stagnation pressure is 1.6\% high and its stagnation heat flux 6.8\% low.

Figure~\ref{fig:cyl} compares the fields, with the fast spectral solution in the upper half of each panel and DSMC in the lower half. The bow shock at this Knudsen number is a thick layer: the temperature [Fig.~\ref{fig:cyl}(a)] has risen to $5\,T_\infty$ about $3R$ ahead of the wall, $R$ being the radius of the cylinder, and the pressure [Fig.~\ref{fig:cyl}(b)] and the Mach number [Fig.~\ref{fig:cyl}(c)] change over a distance comparable with the stand-off of the sonic line. The difference $T_{xx}-T_{yy}$ of the kinetic temperatures along and across the free stream [Fig.~\ref{fig:cyl}(d)] is a direct measure of the departure of the distribution from a Maxwellian; it reaches $40\,T_\infty$, more than the temperature itself, in the upstream part of the shock, is negative in the near wake, and the two methods give the same peak to 0.03\%. The heat-flux magnitude [Fig.~\ref{fig:cyl}(e)], in units of $n_\infty kT_\infty c_\infty$ with $c_\infty=\sqrt{kT_\infty/m}$, spans nearly three decades between the shock and the wake, and its lines show the heat converging on the forward face of the body and, along the downstream edge of the shock layer and in the wake, narrow regions where it nearly vanishes as its direction turns. Moments of fourth order, which Sec.~\ref{sec:shock} resolved for the normal shock, were not stored for the cylinder solutions; the balance of the heat-flux equation discussed below was evaluated from the distribution function at the time of the computation.

\begin{figure*}
\includegraphics[width=\textwidth]{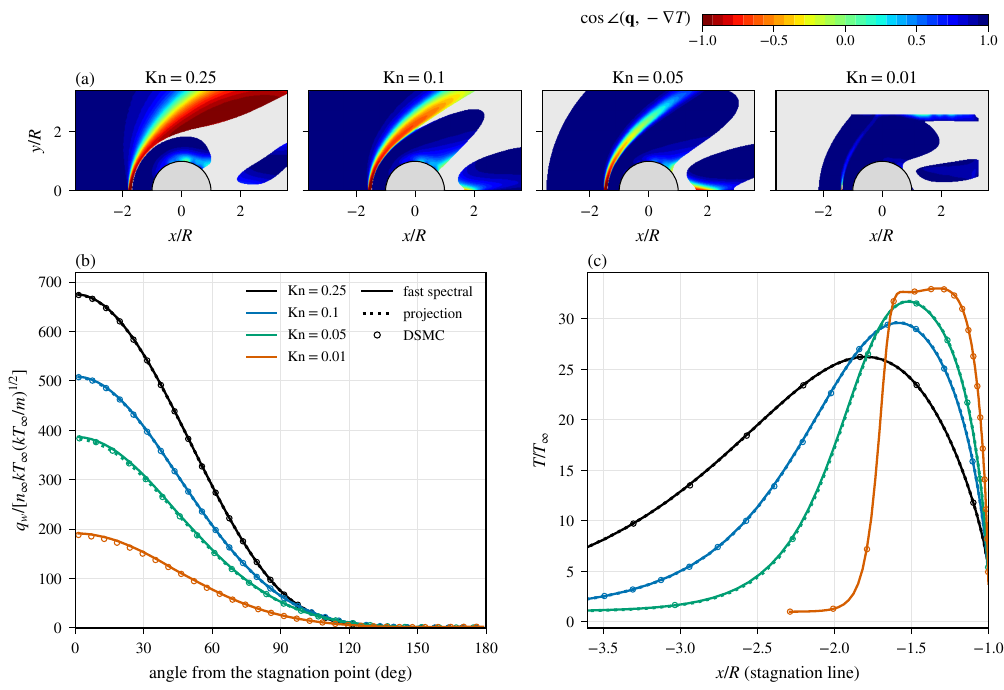}
\caption{\label{fig:cylkn}The cylinder flow of Fig.~\ref{fig:cyl} against Knudsen number. (a) Direction of the heat flux relative to $-\nabla T$ from the fast spectral solutions; the band of cold-to-hot heat flow along the bow shock (red) shrinks as the Knudsen number falls and is absent at $\Kn=0.01$. (b) Wall heat flux $q_w$. (c) Temperature on the stagnation line. Lines: fast spectral (full) and conservative projection (dotted); symbols: DSMC.}
\end{figure*}

Figure~\ref{fig:cylkn} follows the solution to smaller Knudsen numbers. The heat flux near the stagnation point (averaged over the first ten degrees) from the fast spectral method exceeds that of DSMC by 0.1\%, 0.2\%, 0.7\% and 1.9\% at $\Kn=0.25$, 0.1, 0.05 and 0.01, while the projection method stays within 0.4\% at the first three. The projection solver uses second-order transport and a different velocity grid, which points to the discretisation of the fast spectral solution, rather than to the equation or to DSMC, as the source of the excess. At $\Kn=0.01$, where the excess is largest, the projection method has so far been run on one grid only, of $64\times48$ cells and with half the time step of the other runs. Its drag, total heat transfer and stagnation-point heat flux lie within 0.2\% of DSMC, which points the same way, but until the grid and the time step have been refined further we regard this result as preliminary. Nor do such small differences measure the accuracy of the projection solutions at the larger Knudsen numbers. In short continuations of these runs (at $\Kn=0.1$ of one on a coarser grid), half the time step, with twelve instead of four explicit substeps for the collisions, raises the total heat transfer by 0.2--0.3\% and the drag by about 0.1\%, and at $\Kn=0.05$ a quarter of the time step raises the heat transfer by 0.5\%, to 0.2\% above DSMC. At $\Kn=0.01$ the evidence on the DSMC side is a comparison of two particle codes: with the gas model and free stream of Lofthouse (viscosity index 0.734 rather than 0.81), Bird's DS2V program and SPARTA agree to within 0.5\% in the stagnation-point pressure (173 Pa) and heat flux (37.5 and 37.6 kW\,m$^{-2}$), although both heat fluxes lie about 4\% below the value Lofthouse obtained with the DSMC code MONACO.\cite{boltzmannsi} This supports the SPARTA solution at $\Kn=0.01$ but, the gas model being different, is not a direct check of the 1.9\%. The likely causes are the first-order transport, on polar cells that grow away from the wall and under-resolve the thinning shock although their number was raised at $\Kn=0.01$, and the velocity grid, whose spacing was the same at the three larger Knudsen numbers and a fifth coarser at $\Kn=0.01$; we have not separated the two by refinement. One point is open behind the body. At $\Kn=0.1$, beyond $150^\circ$ from the stagnation point, where the loads are smallest and the DSMC cells hold only 2 to 7 particles, the wall pressure and heat flux of the projection solution are 2--9\% above DSMC and were still falling slowly;\cite{boltzmannsi} those of the fast spectral solution are above DSMC there by a similar amount, so that the difference may also come from the DSMC run. We show the $\Kn=0.01$ result deliberately. It is the case in which a discretisation of the kind that is adequate in the transition regime is no longer adequate, and nothing in the solution itself warns of it; only refinement or an independent comparison does.

At $\Kn=0.1$ the flow was also solved by the discontinuous Galerkin fast spectral method, on 352 curved elements of degree 2, that is 3168 nodes, with $80^3$ velocity nodes; this solution is not drawn in Fig.~\ref{fig:cylkn}. The drag coefficient is 1.6512, against 1.6517 from DSMC, 1.6525 from the fast spectral and 1.6517 from the projection solution. The total heat transfer is 0.12\% above that of DSMC, the stagnation-point heat flux 0.02\% and the stagnation-point pressure 0.30\% below. Along the wall the root-mean-square difference from DSMC is 0.11\% of the largest value for the pressure, 0.42\% for the shear stress and 0.14\% for the heat flux, and the largest difference 0.29\%, 1.0\% and 0.38\%. The peak temperature on the stagnation line is $29.73\,T_\infty$, against 29.62. Between $120^\circ$ and $180^\circ$ from the stagnation point the mean loads are within 0.5\% of those of DSMC; the arc beyond $150^\circ$, on which the open point above bears, has not been compared separately. The solution was marched in time from that of the BGK model and stopped when the free stream had travelled about 22 radii, with the drag coefficient steady to 0.02\% over the last quarter of that time. The mesh, the velocity grid and the quadrature of the collision operator were not refined at this Knudsen number, so these figures are differences between solutions and not estimates of an error.

\subsection{The heat-flux balance in the shock layer}

The one-dimensional result of Sec.~\ref{sec:shock} has a two-dimensional counterpart that is not confined to a thin layer. Figure~\ref{fig:cyl}(f) maps the angle between the heat-flux vector and the direction of steepest temperature descent. Ahead of the body the two are aligned. Along the downstream side of the bow shock, from a point on the stagnation line about $0.8R$ ahead of the wall and round the shoulder into the far field, the angle exceeds $90^\circ$ and approaches $180^\circ$: heat flows up the temperature gradient throughout a band whose area, in the upper half-plane, is $4.5R^2$ at $\Kn=0.25$. The deterministic and DSMC maps agree on its location and on its area to within $0.03R^2$. (The areas are measured where the heat flux and the temperature gradient both exceed a small threshold; the map also shows a pocket of the same sign in the near wake, where both are weak.)

Two things can be done with a deterministic field that are hard to do with a sampled one. The first is to follow the band with Knudsen number [Fig.~\ref{fig:cylkn}(a)]: its area falls to $1.8R^2$ at $\Kn=0.1$ and $0.5R^2$ at 0.05, and at 0.01 none is found; since the grid under-resolves the shock at that Knudsen number (see above), its absence there needs confirmation on a finer grid. The phenomenon is thus tied to the ratio of the heat-flux relaxation length, which is the flow speed times the relaxation time of the heat flux and is about $2R$ at $\Kn=0.25$, to the thickness of the shock layer. The second is to close the heat-flux balance inside the band. Averaged over it, as components along $-\nabla T$ in the normalisation of the open data (positive: from hot to cold), the Fourier term contributes $+1.0$, the stress term $+0.5$, the fourth-order moments $-0.6$ and the advection of heat flux by the mean flow $-1.3$ to $-1.4$. The sum is $-0.41$ to $-0.42$ against a kinetic heat flux of $-0.43$ to $-0.44$, so the balance closes to about 5\% of the flux, and the fast spectral solution, DSMC and a neural solution of the same equation (Sec.~\ref{sec:nn}) give the same numbers to within 0.04.\cite{boltzmannsi} The largest term is the advection one. The heat flux in the band is not generated there: it is carried from the hotter part of the shock by a hypersonic flow that crosses the layer in less than a relaxation time. Advection alone does not reverse the flux, however. Without the fourth-order moments the other three terms sum to about $+0.2$, which has the Fourier sign; the advected heat flux nearly cancels the Fourier and stress terms, and the fourth-order moments supply the rest. Both are needed. In the normal shock the fourth-order moments alone outweighed the Fourier and stress terms; here they are the smaller of two contributions that act together. Grad's 13-moment closure loses the band, and the linearised regularised 13-moment relation overestimates the reversed flux several-fold; the 26-moment equations have not been tested. The inflation of the bow-shock layer with rarefaction, and the breakdown of the binary-scaling similarity that goes with it, are analysed separately.\cite{roohi_bowshock}

For the designer, the point is that the wall heat flux, which is what matters and for which correlations across the transition regime exist,\cite{singh2016,singh2017} is not affected by any of this at these conditions: the band lies in the outer shock layer. For the modeller, it is that an extended-hydrodynamic closure can reproduce the wall quantities and still be wrong about the mechanism of heat transport in the layer above the wall, and a test confined to the wall will not reveal it. The continuum-breakdown parameters used to switch hybrid solvers\cite{boyd1995,wang2003,lofthouse2007} are based on gradient lengths and likewise do not register a heat flux that is advected rather than conducted.

\section{Flow past a sphere}\label{sec:sphere}

\begin{figure*}
\includegraphics[width=\textwidth]{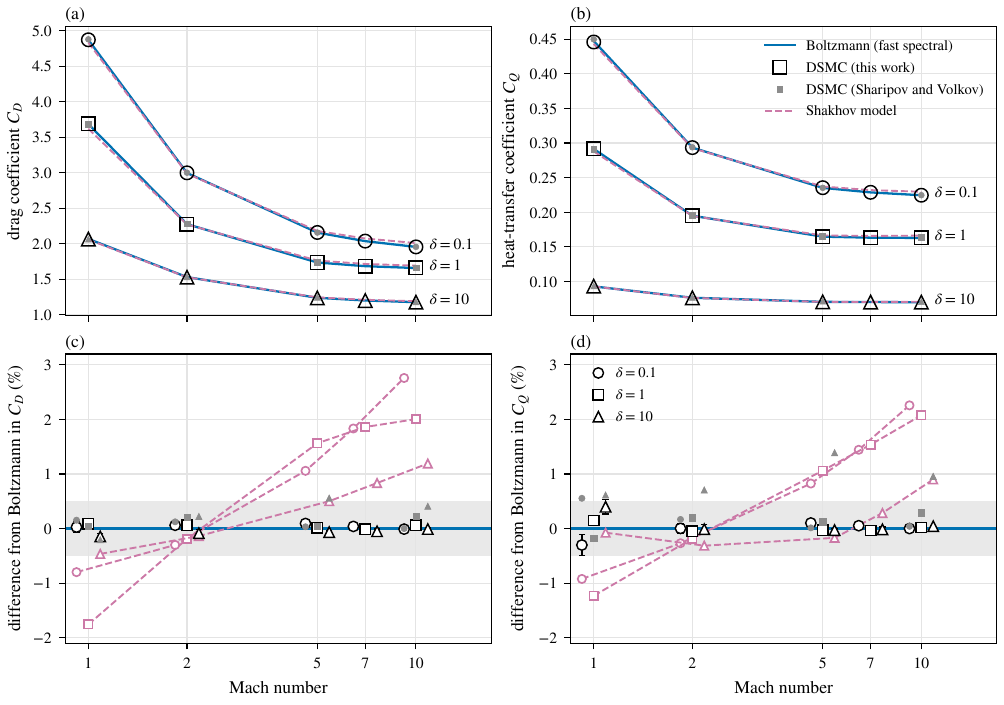}
\caption{\label{fig:sphere}Flow of a hard-sphere gas past a sphere with a diffuse wall at the free-stream temperature. (a) Drag coefficient $C_D=F/(\tfrac12\rho_\infty U_\infty^2\pi R^2)$ and (b) heat-transfer coefficient $C_Q=\dot Q/(2\pi R^2\rho_\infty U_\infty^3)$, with $R$ the radius of the sphere, $F$ the drag, $\dot Q$ the heat flow into the sphere and $\rho_\infty$ and $U_\infty$ the density and speed of the free stream, against Mach number at three rarefaction parameters $\delta$ ($\Kn\simeq0.89/\delta$, based on the radius), from the fast spectral solution of the Boltzmann equation, from the Shakhov model solved by the same scheme, from DSMC computed for this comparison and from the DSMC of Sharipov and Volkov.\cite{sharipov2022} (c), (d) Differences of the other three from the Boltzmann solution, with the meaning of colour and line as in (a) and (b); the symbols for $\delta=0.1$ and 10 are displaced slightly in Mach number for clarity. Error bars show one standard error of our DSMC where it exceeds the size of the symbol. The grey band is the uncertainty stated for the data of Ref.~\onlinecite{sharipov2022}, $\pm0.5\%$. The lines only join the computed points.}
\end{figure*}

The sphere adds the axisymmetric geometry and a set of independent reference data: measured and correlated drag coefficients cover the whole range of Mach and Reynolds numbers,\cite{bailey1972,henderson1976,loth2008} DSMC solutions for entry conditions are long established,\cite{dogra1992} and Sharipov and Volkov computed drag and heat-transfer coefficients by DSMC with hard-sphere and \emph{ab initio} potentials over a wide range of Mach number and rarefaction.\cite{sharipov2022} We solved the hard-sphere problem at Mach 1, 2, 5, 7 and 10 and $\delta=0.1$, 1 and 10, with a diffuse wall at the free-stream temperature. The rarefaction parameter is $\delta=Rp_\infty/(\mu_\infty v_\infty)$, with $R$ now the radius of the sphere, $p_\infty$ and $\mu_\infty$ the pressure and the viscosity of the free stream and $v_\infty=\sqrt{2kT_\infty/m}$. The solver is a finite-volume scheme of second order on polar grids with 48, 64 and 96 cells between the two stagnation points. Transport is computed on cylindrical velocity grids of $48\times24\times24$ (Mach 1) to $140\times40\times24$ nodes (Mach 10), and collisions by the fast spectral operator with 180 directions on a cube of $64^3$, $96^3$ or $144^3$ nodes, whose width is fitted to each cell because the temperature within one flow ranges from $T_\infty$ to as much as $32\,T_\infty$. After every kinetic step the macroscopic equations are solved with the stress and the heat flux of that step, as in the general synthetic iterative scheme,\cite{su2020gsis,zhu2021gsis} and 19--49 iterations from a uniform gas are enough. Extrapolation from the two finest grids to zero cell size changes the coefficients by at most 0.05\%. As a check that does not use the spatial scheme, the distribution function at the wall was computed again by integrating the converged collision terms along straight lines through the flow; in the four cases tested the drag and heat-transfer coefficients agree to 0.07\% and 0.13\%. Figure~\ref{fig:sphere} compares the coefficients with our own DSMC, with those of Ref.~\onlinecite{sharipov2022}, and with solutions of the Shakhov model by the same scheme.

In all fifteen cases the Boltzmann solution and DSMC differ by at most 0.15\% in the drag coefficient and 0.4\% in the heat-transfer coefficient, with standard errors of DSMC of up to 0.1\% and 0.2\%. The largest differences are at Mach 1; from Mach 2 to 10 both coefficients agree to about 0.1\%, at $\Kn\simeq0.09$ as well as at $\Kn\simeq9$. The values of Sharipov and Volkov, whose stated uncertainty is 0.5\%, lie within 0.2\% (drag) and 0.6\% (heat transfer) of the Boltzmann solution at $\delta=0.1$ and 1, and up to 0.6\% and 1.4\% above it at $\delta=10$, where our own DSMC supports the Boltzmann solution.

This agreement was not there at first, and the way to it is the most instructive part of the data set. Our first solver had first-order transport, as is still common with the full collision integral, and passed the distribution function between the polar velocity grid of the transport step and the Cartesian cube of the collision step by an interpolation that had been calibrated on the viscosity alone. A relaxation test in a single cell showed that this interpolation distorts the relaxation rate of the heat flux, and with it the thermal conductivity of the computed gas: by 3--6\% at Mach 1, and at Mach 10, in the coldest gas, to as little as a fifth of the correct rate. At $\delta=10$, after extrapolation from three grids, the heat-transfer coefficient was 3--9\% too high while the drag was right to 0.7\%. The drag gave no warning, and neither did refinement of the velocity grid and the cube at $\delta=1$, which changed the coefficients by less than 0.1\% and 0.5\%; a test of the operator on the quantity of interest did.

The improved solution then exposed errors in our first DSMC runs, of up to 1.0\% in the drag and 1.7\% in the heat transfer. There were three. Particles entering through the upstream boundary were placed uniformly in radius within each cell instead of uniformly in area, a fault of the version of SPARTA that we used, corrected in the public code in July 2026; it put 7\% too much gas near the axis eight radii ahead of the sphere. At $\delta=10$ and Mach 5 to 10 the cells at the wall were two to four local mean free paths long. And at Mach 1 and $\delta=10$ the free stream was imposed too close to the body. At Mach 10 and $\delta=0.1$ the first results of the two methods agreed with each other, to 0.4\% in the drag and 0.1\% in the heat transfer, and both were too high, by 0.3--0.7\%. Agreement between two methods is no substitute for the refinement of each.

A solution known to about 0.1\% also makes the errors of a particle simulation measurable. At Mach 1 and $\delta=10$ the loads depend on the flow up to about twenty radii away. Cells of seven mean free paths beyond six radii lowered the drag by 1.2\% and raised the heat transfer by about 1\%, although the cells near the sphere were small, because collisions between partners at different places in a cell raise the viscosity.\cite{alexander1998} A time step of 0.4 local mean collision times at the front, which raises the transport coefficients in the same way,\cite{garcia2000} increased the heat transfer by 0.8\%. The 0.4\% by which the final DSMC value at this condition still exceeds the Boltzmann solution is about what its remaining cell size and time step account for.

The field is less accurate than the loads in two places. At $\delta=0.1$ the finite-volume scheme smears the edge of the nearly empty region behind the sphere, and on the finest grid the density within $5^\circ$ of the rear axis is up to 16\% above DSMC at Mach 10. At $\delta=10$ the bow shock is resolved ahead of the body, but two to four radii downstream of its centre, where the radial cells are two to four mean free paths long, the peak density is up to about 10\% below DSMC. Both errors fall as the grid is refined, and neither is felt by the loads. They show where the present generation of full-Boltzmann solvers runs out: not at high Mach number, but where the cells can no longer be kept small compared with the mean free path.

\section{Where noise dominates: low-speed internal flows}\label{sec:internal}

Hypersonic vehicles contain low-speed rarefied flows: in cavities and gaps, in the wake, in the inlets of instruments. They are where DSMC is weakest. A lid-driven cavity shows what a deterministic solution is for; a thermally driven channel flow is the subject of Sec.~\ref{sec:creep}. Two more internal flows follow later: a pressure-driven one over a backward-facing step (Sec.~\ref{sec:models}) and the cavity in three dimensions (Sec.~\ref{sec:real}).

\subsection{The lid-driven cavity}\label{sec:cavity}

In a square cavity of side $L$ whose lid moves at a small fraction of the thermal speed, with all walls at one temperature $T_0$, the gas develops small temperature differences and a heat flux. DSMC studies established more than a decade ago that over much of the cavity the heat flows from the cold side to the hot side,\cite{john2010,john2011,mohammadzadeh2012,rana2013,roohi2018ijts,akhlaghi2018,venugopal2019,roohi2023pof} and deterministic solutions of the Boltzmann equation confirmed it.\cite{wu2014} The second law is not violated; the heat flux is simply not a gradient flux.

\begin{figure*}
\includegraphics[width=\textwidth]{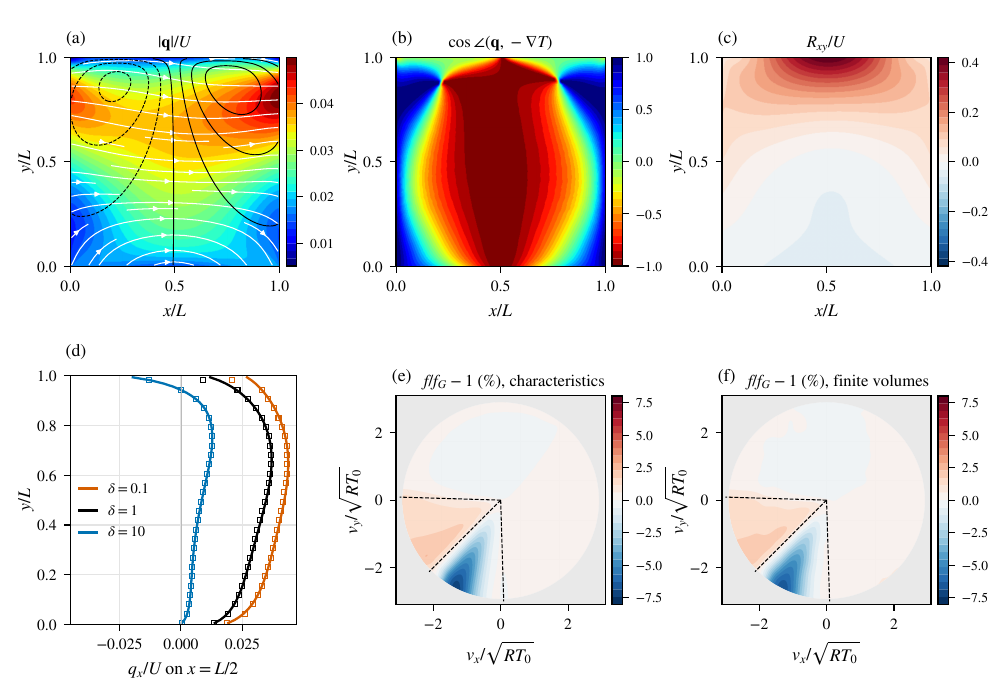}
\caption{\label{fig:cavity}Rarefied lid-driven cavity, hard spheres, lid Mach number 0.055. (a) Magnitude of the heat flux (colour), heat-flux lines (white) and isotherms of $(T-T_0)/(T_0U)$ in steps of 0.01 (black; dashed where negative) at $\delta=1$ (characteristics solver). (b) Cosine of the angle between the heat flux and $-\nabla T$: red marks cold-to-hot heat flow. (c) Fourth-order moment $R_{xy}$. (d) Heat flux $q_x$ on the vertical centreline for three rarefaction parameters: characteristics solver (lines) and finite-volume solver (symbols). (e), (f) Distribution function in the plane $(v_x,v_y)$ at the point $(0.03,0.03)L$ next to the lower-left corner at $\delta=0.1$, relative to a Gaussian in speed, $f_G$, fitted to it, from the two solvers; dashed lines are the velocity directions of molecules arriving from the other three corners, across which $f$ jumps.}
\end{figure*}

We solved the hard-sphere problem at $\delta=0.1$, 1 and 10 and lid Mach numbers from 0.055 to 1.1, with the lid speed $U\sin^2(\pi x/L)$, $x$ being the distance along the lid and $U$ the largest speed, which falls to zero with zero slope at the two upper corners, and with two deterministic solvers that share only the collision operator: a finite-volume solver with the fast spectral operator, and a solver, RaySpec, that integrates along characteristics with velocity nodes aligned with the corner directions.\cite{cavitybench,roohi_corner} Here $\delta=p_0L/(\mu_0\sqrt{2RT_0})$, with $p_0$ and $\mu_0$ the pressure and the viscosity of the gas at rest and $R$ the gas constant, so that again $\Kn\simeq0.89/\delta$. At $\delta=1$ (Fig.~\ref{fig:cavity}) the two agree to $0.003\,U$ or better in root mean square for every moment up to fourth order, where the moments are dimensionless and $U$ is measured in units of $\sqrt{RT_0}$, and heat flows against the temperature gradient over 91\% of the central region in both. The fourth-order moment $R_{xy}$, defined as $R_{xx}$ in Sec.~\ref{sec:shock} but with $c_xc_y$ in place of $c_x^2-\tfrac13c^2$, $c_y$ being the component normal to the lid, reaches $0.42\,U$ in the units of the open data set, as large as the shear stress itself ($0.41\,U$) and of first order in the lid speed, which excludes any description by a Gaussian or 13-moment distribution.

\subsection{RaySpec: integration along characteristics with corner-aligned nodes}\label{sec:rayspec}

\begin{figure*}
\includegraphics[width=\textwidth]{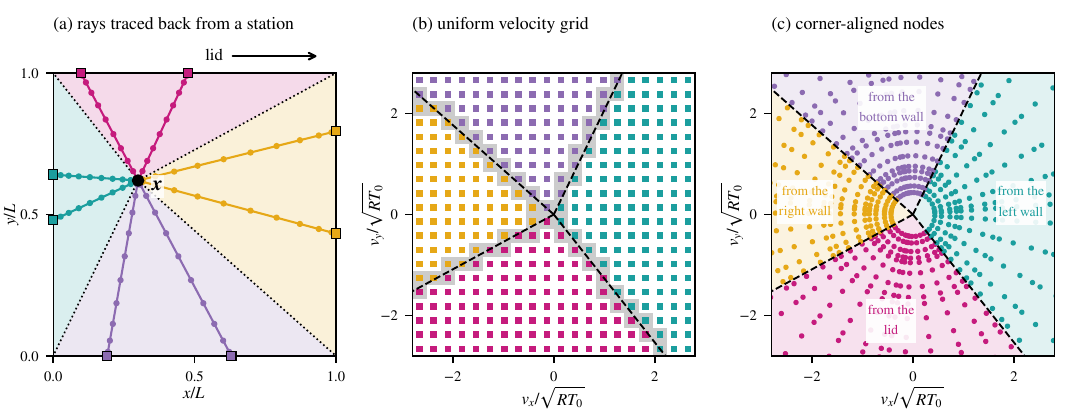}
\caption{\label{fig:rayspec}Why RaySpec, the characteristics solver used for the cavity, builds its velocity nodes from the corner directions. (a) Backward rays from one station $\bm x$ to their feet on the walls (squares), with the samples at which the gain is collected (circles; fewer than used). The dotted lines join $\bm x$ to the corners and separate the rays by wall of origin. (b) The velocities at $\bm x$ on a uniform grid, coloured by the wall from which the molecules come. Across the dashed corner directions $f$ is discontinuous, and the shaded cells are cut by a jump. (c) Corner-aligned nodes: each sector between two corner directions has Gauss nodes of its own, so that no jump falls inside a quadrature panel (fewer nodes than used, and none drawn near the origin).}
\end{figure*}

The second of these solvers deserves a description, because it is the one method of this article that is built around the singular structure of the solution rather than in spite of it. In a steady flow the distribution at a point $\bm x$ and velocity $\bv$ is determined along the straight line traced backwards from $\bm x$ in the direction $-\bv$: it is the distribution emitted by the wall at the foot $\bm x_w$ of that line, attenuated by collisions, plus the gain collected on the way, Eq.~(\ref{eq:ray}). The wall distribution is discontinuous at the corners, where two walls of different emitted density or velocity meet, so that at every interior point $f$ jumps across the four velocity directions that point back to the corners. A velocity grid fixed in space cuts these directions at arbitrary places [Fig.~\ref{fig:rayspec}(b)]. RaySpec instead builds the velocity nodes at each station from the corner directions [Fig.~\ref{fig:rayspec}(c)]: the angular range is divided into four sectors bounded by them, each with its own Gauss rule, so that no quadrature panel contains a jump and the nodes of one sector all receive molecules from the same wall. The wall term is kept in its analytical form, with the computed attenuation, and only the collided part is represented numerically. The collision term is evaluated by the fast spectral operator on a Fourier cube and interpolated to the polar nodes, the wall densities follow from the condition of zero net mass flux, which is a small linear system, and the whole is iterated, with Anderson mixing at the larger rarefaction parameters (Algorithm~\ref{alg:ray}).

\begin{figure*}
\includegraphics[width=\textwidth]{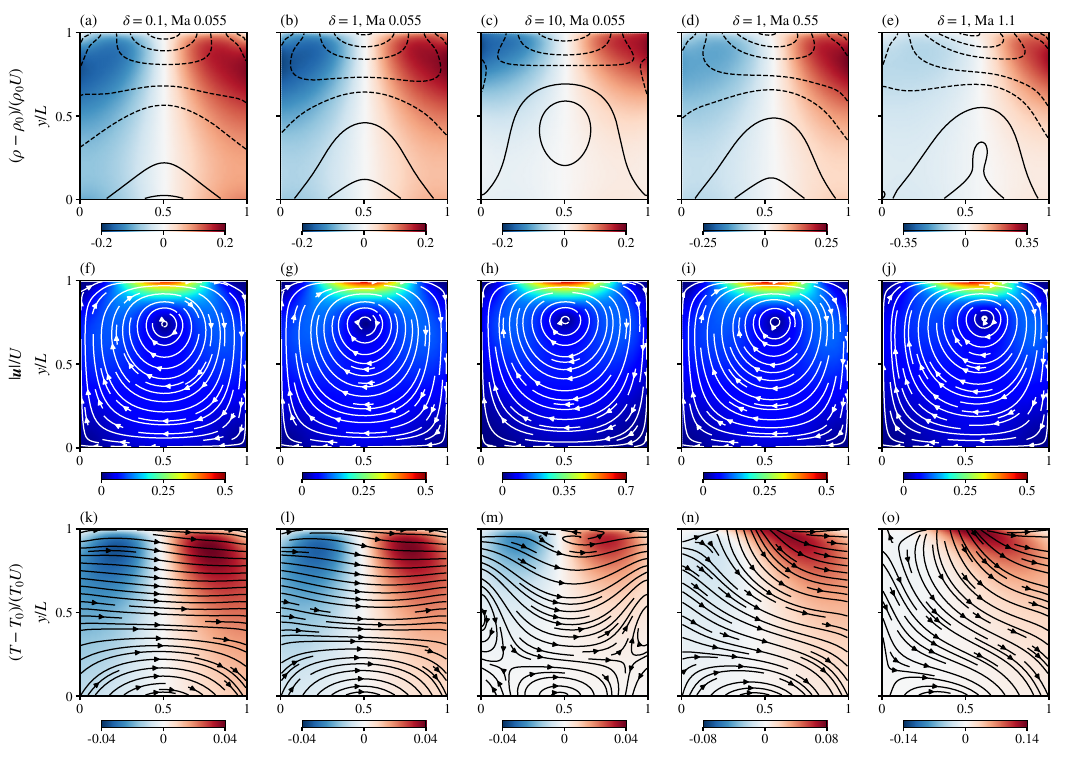}
\caption{\label{fig:rayfields}Hard-sphere cavity solutions by RaySpec ($65^2$ stations, $48^3$ Fourier cube), drawn from the open data of Ref.~\onlinecite{cavitybench}. Columns: the slow lid (Mach 0.055) at $\delta=0.1$, 1 and 10, and the fast lids at Mach 0.55 and 1.1 at $\delta=1$; Ma in the panel titles is the lid Mach number. (a)--(e) Density, with lines of constant shear stress $\sigma_{xy}/U$ at $-0.4$, $-0.3$, $-0.2$, $-0.1$, $-0.05$, 0, 0.02 and 0.04 (dashed where negative). (f)--(j) Speed, with streamlines. (k)--(o) Temperature, with heat-flux lines. Deviations from the density $\rho_0$ and the temperature $T_0$ of the gas at rest are in units of the lid speed $U$ made dimensionless with $\sqrt{RT_0}$, and the colour scales differ between panels. The heat-flux lines run from the cold to the hot side over most of the cavity.}
\end{figure*}

Three properties follow. The jumps of $f$ are placed exactly, at any resolution, and their amplitude is that of the computed wall term; the moments converge at the rate of a smooth integrand, where the discrete-velocity solution converges linearly. The unknowns are few: $65^2$ stations suffice for the fields of Fig.~\ref{fig:rayfields}, including the walls themselves, on which a finite-volume solution has no values. And the cost is small: the solutions for $\delta\le1$ take 2 to 6 minutes on one graphics processor and that for $\delta=10$ takes 46 minutes, against 4 to 90 minutes, and 382 minutes for the finest $\delta=10$ mesh, for the discrete-velocity solutions of the same cases.\cite{roohi_corner} The method has its own limits. The rays must be traced through the geometry, which is trivial in a convex cavity and is not in the flow past a body, where the grazing directions of the surface play the part of the corners;\cite{sone1992,takata2013} the attenuation becomes stiff as the Knudsen number falls and the plain iteration then stalls; and a ray that crosses a shock needs samples placed where the solution varies, which are not known in advance. Extending the construction to external hypersonic flow is, in our view, one of the more promising directions for the methods of this article.

The separate error estimates that this article asks of others are given for RaySpec in Table~\ref{tab:rayerr}. The stations, the collision cube, the angular rule, the ray segments and the table directions were refined one at a time.\cite{boltzmannsi} For $\delta\le1$ the resulting uncertainty is a few times smaller than the difference from the finite-volume solution. At $\delta=10$ we assign none: a finite-volume field extrapolated to zero cell size and a neural solution differ from RaySpec by nearly the same density field, of $6\times10^{-4}\,U$, which is therefore probably an error of RaySpec itself. The balances of mass, momentum and energy are a separate test, because the collision operator of this solver vanishes exactly at equilibrium but does not impose conservation (Algorithm~\ref{alg:fsm}). In the solutions the net outflow from closed squares inside the cavity is at most 0.06\% of the flux through their sides for mass and energy; for momentum it is at most 0.07\% of the force on the lid at $\delta\le1$ and 1\% at $\delta=10$.

\begin{table}
\caption{\label{tab:rayerr}Uncertainty of the RaySpec cavity solutions, in units of $10^{-3}\,U$, from separate refinement of each component of the discretisation.\cite{boltzmannsi} The lid layer is $y>0.85L$, with $y$ the height above the bottom wall; $\bm q$ is the heat flux and $q_x$ its component along the lid.}
\begin{ruledtabular}
\begin{tabular}{lcccc}
 & \multicolumn{2}{c}{Moments up to $\bm q$} & \multicolumn{2}{c}{$q_x$}\\
Case & cavity & lid layer & cavity & lid layer\\
\hline
$\delta=0.1$ and 1, Mach 0.055 & 0.5 & 1.0 & 0.7 & 1.2\\
$\delta=1$, Mach 0.55 & 0.3 & 0.7 & 0.3 & 0.7\\
$\delta=1$, Mach 1.1 & 0.5 & 1.1 & 1.0 & 2.5\\
$\delta=10$, Mach 0.055 & \multicolumn{4}{c}{not assigned (see text)}\\
\end{tabular}
\end{ruledtabular}
\end{table}

The deterministic solutions allow two statements that particle simulation at this Mach number could not support. The first concerns the near-continuum limit. At $\delta=10$ the non-Fourier part of the heat flux is reproduced, with a correlation of 0.995, by the Burnett term proportional to the pressure gradient,\cite{kogan1976,sone2000} and at the centre this term is twice the Fourier term and opposite to it; in solutions for a slower lid at $\delta=10$, 20 and 40 the ratio of the Fourier to the Burnett flux stays at 0.55--0.58 while the non-Newtonian part of the stress falls threefold, and the fraction of the core with cold-to-hot heat flow stays at 0.91--0.92.\cite{boltzmannsi} Fourier's law is therefore not recovered merely because the stress has become Newtonian. The reason appears to be that the temperature perturbation in this flow is of the same order in the Knudsen number as the pressure perturbation, being set by a jump at the lid; this interpretation is tentative. The corresponding term-by-term balance in the transition regime, in which the stress term drives the reversed flux and the fourth-order moments remove a part of it that the 26-moment equations capture and the 13-moment equations do not, is given in Ref.~\onlinecite{roohi_cavity}.

The second concerns the distribution function. Figures~\ref{fig:cavity}(e) and \ref{fig:cavity}(f) show $f$ at a point next to a lower corner at $\delta=0.1$. It is discontinuous across the velocity directions of molecules arriving from the other three corners, because the two walls that meet at a corner emit different densities. The size of the jump is the product of that contrast and the probability of crossing the cavity without a collision; the contrast itself falls fifteen-fold between $\delta=0.1$ and 10 at the lower corners. The characteristics solver places the jumps exactly; the finite-volume solver, on an $80^3$ velocity grid, smears them over a cell or two and converges only linearly. This is the origin of the slow velocity-space convergence that every discrete-ordinate computation of this problem has encountered,\cite{naris2005,varoutis2008,frezzotti2011a} and it is the reason no Fourier method reaches spectral accuracy in a cavity. A recent analysis of the same structure is due to Hattori.\cite{hattori2026}

One limitation must be recorded. Both solvers use the same fast spectral collision operator, so a bias common to that operator would not appear in their difference. We therefore repeated the cases with the two faster lids by DSMC (Algorithm~\ref{alg:dsmc}), on $80^2$ cells with 384\,000 particles and time steps of 0.05 mean collision times. In averages over $20^2$ bins, density, velocity, temperature, stress and heat flux differ from the RaySpec solution by at most $3.5\times10^{-4}\,U$ in root mean square at lid Mach number 0.55 and by at most $5.1\times10^{-4}\,U$ at 1.1, where the statistical error of DSMC is up to $1.7\times10^{-4}\,U$ and $0.9\times10^{-4}\,U$; the forces on the lid differ by 0.02\% and 0.05\%. With the slow lid the same accuracy relative to $U$ would take a hundred times as many samples as at Mach 0.55. There the situation is the reverse of that in the shock, and it is a fair description of the state of the subject at low speed: the deterministic solutions are ahead of the method that would check them.

\section{Thermal creep through a short channel}\label{sec:creep}

\subsection{The problem and the flow}

\begin{figure*}
\includegraphics[width=\textwidth]{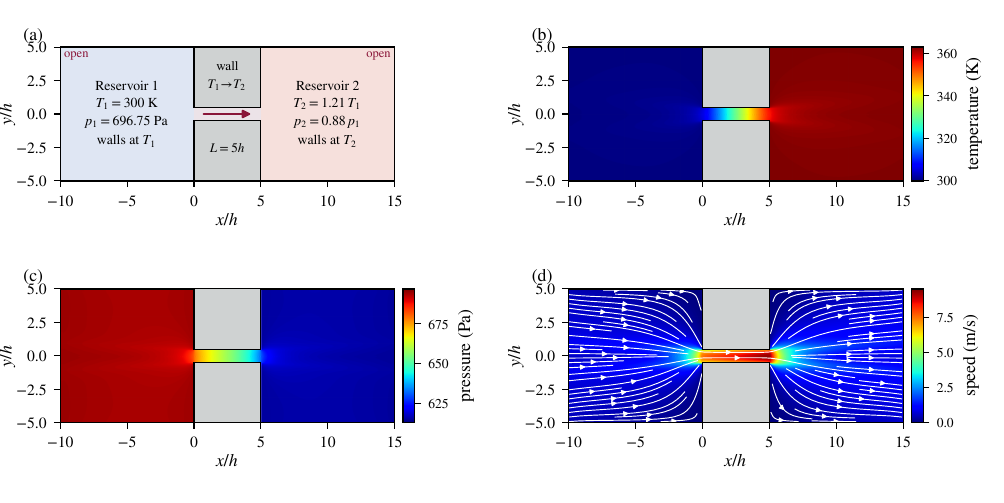}
\caption{\label{fig:tcfield}Thermal creep of a hard-sphere gas through a short channel at $\Kn=10$. (a) Geometry and conditions, to scale, with $h$ the gap and $L$ the length of the channel; the channel walls are diffuse with a temperature rising linearly from $T_1$ to $T_2$, or specular; dashed lines are the open ends. (b) Temperature, (c) pressure and (d) speed with streamlines from the deterministic Boltzmann solution for diffuse channel walls ($r=6$, $56^3$ velocity nodes). The solution is computed in the upper half and mirrored.}
\end{figure*}

A wall temperature gradient drives a rarefied gas towards the hot end; the effect was identified by Reynolds and Maxwell in 1879\cite{reynolds1879,maxwell1879} and is the principle of the Knudsen pump.\cite{knudsen1909,sone2000,dodulad2014,rojas2013} It is a flow with no continuum counterpart, slow, and driven entirely by the boundary: the worst case for a particle method and a natural test of a deterministic one. We solved the configuration of Fig.~\ref{fig:tcfield}(a): a plane channel of gap $h=1\ \mu$m and length $5h$ joining two square reservoirs of side $10h$. Reservoir 1 is at $T_1=300$ K and $p_1=696.75$ Pa, which gives a Knudsen number $\lambda_1/h=10$ for hard spheres, $\lambda_1$ being the mean free path there; reservoir 2 is hotter and at lower pressure, $T_2=1.21\,T_1$ and $p_2=0.88\,p_1$. The flow through the diffuse channel is thus driven by the pressure difference as well as by thermal creep, both acting from reservoir 1 to reservoir 2; in a deterministic solution with equal pressures, $p_2=p_1$, on the same meshes, the mass flow through the diffuse channel is 0.42--0.43 of that of the case studied here, so creep and pressure difference contribute in comparable amounts. The reservoir walls reflect diffusely at the temperature of their reservoir and only the two outer ends are open. Two channels were studied: one with diffuse walls whose temperature rises linearly from $T_1$ to $T_2$, the thermal-creep case, and one with specular walls, which exert no tangential force and exchange no heat, so that the flow is set by the reservoirs alone.

The deterministic solution uses the discrete-velocity finite-volume scheme of Eq.~(\ref{eq:dvm}) with the fast spectral operator and Anderson mixing of depth 3,\cite{walker2011} on meshes of $65r^2$ cells in the upper half of the domain, with a refinement factor $r$ of 2 to 8, and velocity grids of $24^3$ to $72^3$ nodes; DSMC used $500\times200$ cells, of which $100\times20$ lie in the channel, and averages over $6.8\times10^5$ time steps for the diffuse channel and $1.8\times10^5$ for the specular one.\cite{boltzmannsi}

\begin{figure*}
\includegraphics[width=\textwidth]{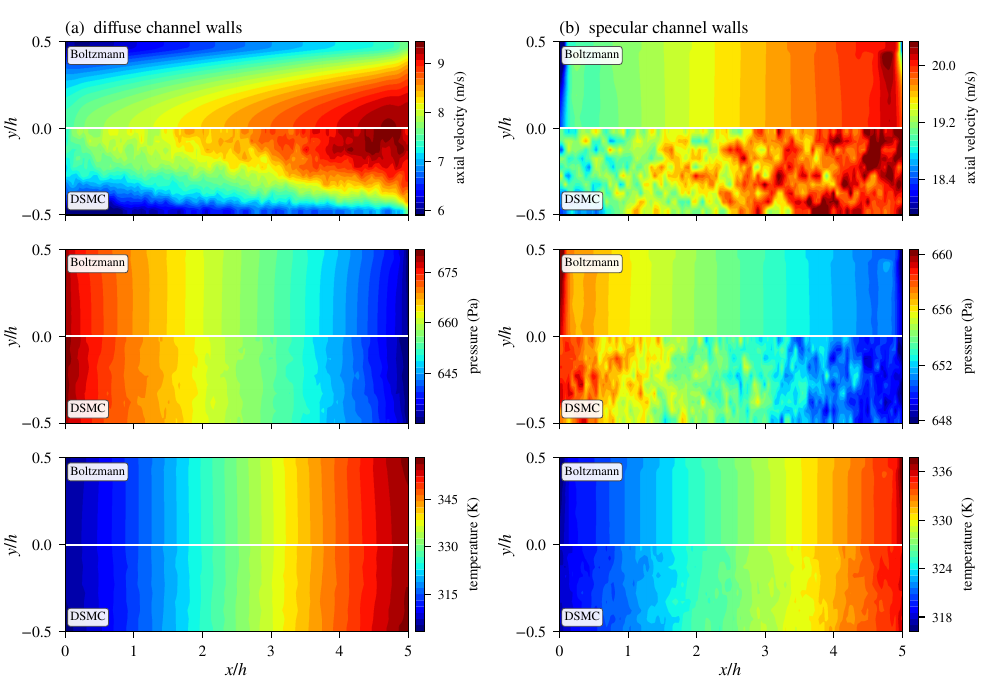}
\caption{\label{fig:tcchan}Inside the channel of Fig.~\ref{fig:tcfield}: axial velocity, pressure and temperature for (a) diffuse and (b) specular channel walls. Upper half of each panel: deterministic Boltzmann solution. Lower half: DSMC on its $100\times20$ channel cells, as sampled, without smoothing; the deterministic cell values are interpolated to the plotting grid. The colour range of each panel is that of the deterministic field.}
\end{figure*}

\begin{figure*}
\includegraphics[width=\textwidth]{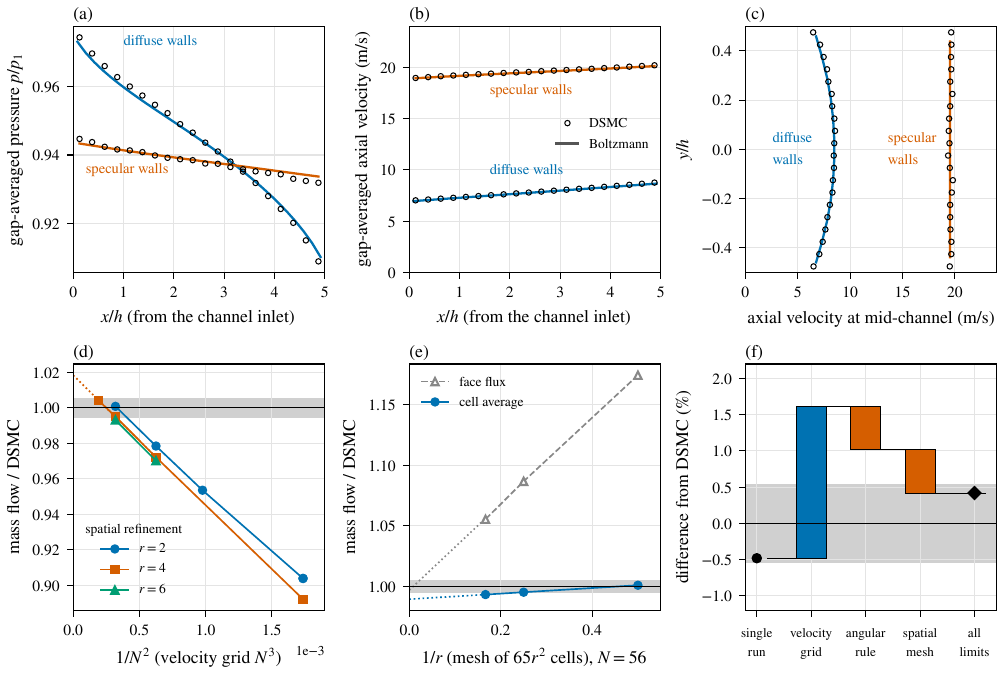}
\caption{\label{fig:creep}Thermal creep at $\Kn=10$: profiles and numerical accuracy. (a) Pressure and (b) axial velocity averaged across the gap, along the channel, and (c) axial velocity across the gap at mid-channel, for diffuse and specular channel walls; lines: deterministic Boltzmann solution, symbols: DSMC. (d) Deterministic mass flow for diffuse walls, relative to DSMC, against the inverse square of the number of velocity nodes per direction for three spatial refinements $r$ (coarsest angular rule); the band is two standard errors of DSMC. (e) The same against the spatial refinement at $56^3$ nodes: average of the mass flux over the cells and flux through the cell faces, which tend to the same limit. (f) Contributions to the error of one run ($r=4$, $56^3$ nodes): the corrections for the velocity grid, the angular rule and the spatial mesh, each measured by refinement, applied in turn.}
\end{figure*}

Figure~\ref{fig:tcfield} shows the deterministic field for the diffuse channel. At this Knudsen number the molecules cross the channel almost without colliding, so nearly all of the change in temperature and pressure takes place inside the channel and within about one gap of its ends; the reservoirs are uniform to the eye. The gas flows from the cold, high-pressure reservoir to the hot, low-pressure one at 7 to 9 m/s, about 2\% of the thermal speed, and leaves the channel as a jet that spreads over a few gaps. Inside the channel (Fig.~\ref{fig:tcchan}) the two walls give different flows. With diffuse walls the velocity falls towards the wall and rises along the channel as the gas expands; with specular walls the gas keeps its axial momentum at every wall collision, the velocity is uniform across the gap at about 20 m/s, and the mass flow is 2.5 times larger. The specular channel does not heat the gas, so its temperature changes from $T_1$ to $T_2$ only by the mixing of the two molecular streams. The deterministic and DSMC fields agree in every panel: the mean absolute difference from the DSMC cell values is 0.13 m/s, 0.8 Pa and 0.17 K for the diffuse channel and 0.28 m/s, 0.8 Pa and 0.37 K for the specular one, which is comparable with the cell-to-cell scatter of the DSMC fields. The gap-averaged pressure and velocity and the velocity profile across the gap [Figs.~\ref{fig:creep}(a)--\ref{fig:creep}(c)] show the same agreement, with one exception: in the second half of the specular channel the DSMC pressure falls about 1 Pa (0.2\%) below the deterministic one. That DSMC run is the shorter of the two, and its mass flow was still drifting when it ended.

\subsection{Mass flow, and agreement for the wrong reason}

The quantity of interest is the mass flow per unit depth, made dimensionless with $\rho_1h\sqrt{2RT_1}$, where $\rho_1$ is the density in reservoir 1 and $R$ the gas constant. DSMC gives 0.019036 for the diffuse channel and 0.047722 for the specular one, with standard errors of 0.27\% and 0.85\% from block averages with the measured autocorrelation time. After the velocity grid, the angular quadrature of the collision operator and the spatial mesh were each taken to their limits, the deterministic values are 0.01912 and 0.04755: $+0.4\%$ and $-0.4\%$ from DSMC, within the combined uncertainty.

The route to that statement is the lesson [Figs.~\ref{fig:creep}(d)--\ref{fig:creep}(f)]. A single run on a moderate discretisation, with $56^3$ velocity nodes, was 0.48\% below DSMC. Taken alone it would have been reported as agreement to half a percent. Refinement of each component separately showed three errors: $-2.1\%$ from the velocity grid, whose midpoint rule integrates the half-range wall fluxes to second order only; $+0.6\%$ from the angular rule; and $+0.6\%$ from the mesh. They are of opposite sign and partly cancel, leaving a net discretisation error of $-0.9\%$, which in turn masked a difference of $+0.4\%$ of the opposite sign between the converged value and DSMC. Refinement thus moves the result from one side of the DSMC value to the other while leaving the difference close to half a percent. The change of side is not significant in itself, because both differences are comparable with the uncertainty of DSMC (see below); the offset of about 0.9\% that the single run hid is, because it was measured by refinement alone, without reference to DSMC. Figure~\ref{fig:creep}(e) shows a related trap. A first-order scheme gives two discrete mass flows, the average of the axial mass flux $\rho u_x$ over the cells and the upwind flux through the cell faces; on the $r=4$ mesh they differ by 9\%, although the face flux is the same through every cross-section to one part in $10^5$. Both tend to the same limit, the cell average far faster, and a code that reported the face flux because it is the conserved one would be wrong by several percent.

We regard this as the central methodological point of the article. Statistical error declares itself; discretisation error does not, and a deterministic solver compared with DSMC at a single resolution has been tested only in the sense that its errors did not happen to add. The DSMC value was itself questioned. Both runs drift slowly, by 2--4\% over their length, which is more than their statistical standard error: against the first and the second half of the record, the converged deterministic value differs by $+0.1\%$ and $+0.8\%$ for the diffuse channel and by $-1.7\%$ and $+1.0\%$ for the specular one. We therefore repeated each case four times, with an independently written input, another particle number and different seeds. The four runs of the diffuse case give 0.01903, 0.01908, 0.01898 and 0.01889, each with a standard error of about 0.7\%; their mean is 0.01899, with a standard error of 0.3\%, and lies 0.2\% below the original value. The four runs of the specular case give 0.04729, 0.04763, 0.04736 and 0.04773, each with a standard error of about 0.6\%; their mean is 0.04750, with a standard error of 0.3\%, and lies 0.5\% below the original value. The two halves of a record differ by up to 2.5\%, depending on how much of the start is discarded, but by less than two standard errors and with no common sign, so there is no evidence of a systematic drift. The converged deterministic value lies 0.7\% above the mean of the new runs for the diffuse channel, about two standard errors, and 0.1\% above it for the specular one. An honest summary is that the two methods agree to within one percent for both channels, and that DSMC at this level of sampling cannot settle the smaller differences quoted above. The costs are as unequal as the errors (Sec.~\ref{sec:cost}): one deterministic run at $56^3$ velocity nodes takes 8 to 28 minutes on a laptop graphics processor, depending on the angular rule and the mesh, and 18 or 40 GB of memory, depending on the mesh, while the two DSMC runs took 56 and 14 hours on 16 processor cores, with 1.1 GB for the particles and 24 to 25 GB for the whole job.

The relaxation models can be placed on the same scale. On the $r=4$ mesh, with the same transport scheme and a converged velocity quadrature, the mass flow through the diffuse channel is 0.018868 with the BGK model, 0.019181 with the Shakhov model and 0.019321 with the ellipsoidal-statistical (ES) model,\cite{holway1966,andries2000} against 0.01923 for the hard-sphere Boltzmann equation on that mesh: errors of $-1.9\%$, $-0.3\%$ and $+0.5\%$. In this nearly collisionless flow the models are almost adequate, as they should be, and yet the BGK error is still several times the difference between the Boltzmann equation and DSMC.

\section{What the solutions cost}\label{sec:cost}

A method that is exact in principle is of little use if no one can afford it, and the literature on deterministic solvers does not always report the cost. We give here the scaling, the recorded costs of the solutions discussed above, and the reasons why these records cannot be turned into a speed-up factor.

\subsection{Scaling}\label{sec:scaling}

Let $N_x$ be the number of spatial cells and $N$ the number of velocity nodes per direction. The distribution function is then one number for every velocity node in every cell, $N_xN^3$ numbers in all. A number in double precision takes 8 bytes, so one copy of $f$ occupies $8N_xN^3$ bytes, and half of that in single precision. For example, the discontinuous Galerkin solution for the cylinder has 3168 nodes in space, with $80^3$ velocity nodes at each of them, and one copy of its $f$ takes $8\times3168\times80^3\simeq1.3\times10^{10}$ bytes or 13 GB (1 GB is $10^9$ bytes throughout this article). A steady solver holds at least three or four copies ($f$ itself, the gain, the collision frequency and often the previous iterate), more if earlier iterates are kept to speed up the convergence, and the work space of the Fourier transforms besides. This, not arithmetic, is the binding constraint: the $128^2\times80^3$ finite-volume solution of the cavity needs 34 GB for each copy even though only half of the range of $v_z$, the velocity component normal to the plane of the flow, is stored ($f$ is even in $v_z$), and the cylinder would need $9.9\times10^{9}$ values of $f$ if its $144^3$ velocity cube were stored in full, for the 3330 cells of its $60\times64$ polar grid that lie inside the computational domain. It fits on one processor because only the nodes inside a sphere in velocity space, and one half of them by the same symmetry, are kept: about 73\,000 per cell, or $2.4\times10^8$ values and 1.9 GB for the same 3330 cells. Since $N$ must grow in proportion to the Mach number, memory grows as $\Ma^3$ at fixed spatial resolution; the neural shock solutions needed collision cubes of $48^3$ nodes at Mach 3, $80^3$ at Mach 10 and $192^3$, with a separate block for the cold beam, at Mach 20.

The fast spectral operator costs $O(M N^3\log N)$ operations per cell per evaluation, with $M$ the number of quadrature directions (13 to 288 in the solutions shown here). The count is that of its Fourier transforms. A fast Fourier transform of $n$ points takes about $5n\log_2n$ operations, where direct summation takes of the order of $n^2$. Here $n=N^3$ and $\log N^3=3\log N$, so that one transform is of the order of $N^3\log N$ operations. One evaluation of the collision integral at one point in space takes $2M+2$ transforms (Sec.~\ref{sec:prior}), two for each direction and two more for $f$ and the collision frequency, and this gives the factor $M$. With $N=80$ and $M=24$, for instance, there are 50 transforms of $5\times10^7$ operations each, $2.4\times10^9$ operations in all, against the $N^6=2.6\times10^{11}$ terms of the direct algorithm. The form used by the discontinuous Galerkin solver of the cylinder has a quadrature over the relative speed besides; with 24 speeds and 24 directions it needs about 1700 transforms at every point, where the first form needs 50 for as many directions. The projection method costs a fixed number of cubature points per velocity node, of order ten, per cell.\cite{tcheremissine2006,mouhot2006} Both are applied to whole batches of cells at once on a graphics processor, which is why they have become practical: the collision step is dense, regular arithmetic of exactly the kind that such processors execute well, whereas DSMC, with its indirect addressing and particle sorting, gains less.\cite{frezzotti2011a,frezzotti2011b,plimpton2019} The number of iterations to a steady state depends on the scheme and grows towards the continuum limit, where plain source iteration stalls. Where the transport is solved exactly or implicitly for a given gain, as in the cavity, it is of the order of ten to twenty in the transition regime, and the $\delta=10$ cavity needed 118 with Anderson mixing;\cite{walker2011} Sec.~\ref{sec:accel} shows that a synthetic acceleration reduces this to 11. Our first sphere solver took many cheap transport steps and renewed the collision term only at every twentieth: 600--900 steps at $\delta=0.1$, 1600--3400 at $\delta=1$ and 7000 to more than 40\,000 at $\delta=10$. That growth by more than an order of magnitude was the cost of the missing acceleration. The solver used here, with its synthetic step, needs 19--25, 28--33 and 31--49 iterations, the first 6 to 26 of them with the cheaper collision term of the Shakhov model, and its computing time no longer grows with $\delta$. Without that step the same scheme, tested with the Shakhov model, takes 657 iterations at Mach 5 and $\delta=10$ and has not converged after 1200 at Mach 1.

The cost of DSMC is set differently. The work is proportional to the number of particles times the number of time steps, with no dependence on the Mach number through a velocity grid. The memory is proportional to the number of particles, each of which is only a position, a velocity and a few labels: about 56 bytes in the code written for the cube of Sec.~\ref{sec:real}, 68 bytes in the code used for the creep channel, and 130 to 180 bytes, with its share of the cells, in our runs with SPARTA. But the number of samples needed for a relative statistical error $\epsilon$ in a moment grows as $\epsilon^{-2}$, with a prefactor that rises with the order of the moment and, for a slow flow, as $\Ma^{-2}$.\cite{hadjiconstantinou2003} A deterministic solution therefore costs roughly the same whatever is asked of it, and DSMC costs little for the density of a hypersonic flow and a great deal for the gradient of a fourth-order moment in a slow one.

\subsection{Recorded costs}

Table~\ref{tab:hardware} lists the processors that were used, with the memory installed on them. Tables~\ref{tab:cost}, \ref{tab:costbody} and \ref{tab:costint} give the time and the memory recorded for the solutions of Secs.~\ref{sec:shock}--\ref{sec:creep}, for the backward-facing step (Sec.~\ref{sec:models}), for the nitrogen shock and the three-dimensional flows (Sec.~\ref{sec:real}) and for the shock tube (Sec.~\ref{sec:tube}), those of DSMC included. They come from the run logs, most of which are documented with the open data\cite{boltzmannsi} or with boltzmannFoam,\cite{boltzmannfoam} and from the accounting of the clusters. A number that was calculated or estimated, or not recorded, is marked as such. Three features stand out.

Apart from one repetition on the cores of a central processing unit (CPU), described below, and from the three-dimensional solutions of Sec.~\ref{sec:real}, every monatomic deterministic solution with the full collision integral for which a time is recorded ran on a single graphics processor, most of the low-speed ones in minutes, the backward-facing step in 45 minutes from a converged solution of the Shakhov model (which itself took 2.2 h on four CPU cores), the sphere in 9--39 minutes on its finest grid, the Mach 10 cylinder in two to six hours with the finite-volume scheme and the Mach 20 shock in under nine with the projection method; the cavity solution by characteristics takes two to six minutes in the transition regime and three quarters of an hour at $\delta=10$, and the thermal-creep channel was solved in 8 to 28 minutes on the graphics processor of a laptop, a Microsoft Surface Laptop Ultra with the processor NVIDIA RTX Spark N1X (Table~\ref{tab:hardware}). The discontinuous Galerkin solver took longer: 9 to 31 hours for a shock from Mach 3 to 20, because it needed 350 to 1200 iterations, and 45 hours for the cylinder at $\Kn=0.1$, which it marches in time with the costlier form of the collision operator. Such times are the practical meaning of the change described in the Introduction: a well-resolved solution of the Boltzmann equation for a two-dimensional flow is now within the means of any group with access to one processor of large memory.

These short times have a price, and the price is memory. The whole distribution has to be held at once. On one processor the finite-volume solutions with the full collision integral used 31 to 107 GB for the cylinder, 23 to 98 GB for the sphere, 87 to 187 GB for the square cavity and 21 GB for the step, which is between a fifth and nearly all of the memory of the processor; the shock tube used 847 GB on sixteen processors. DSMC needs far less for the flow itself. Its particles and cells took 2 to 11 GB for the cylinder, 0.4 to 2.3 GB for the sphere, about 1 GB for the creep channel, 0.4 GB for the step and 0.1 GB for the cube, although the peak recorded for a whole run was higher, up to 63 GB for 64 processes on CPU cores and up to 74 GB on a graphics processor. For both methods the recorded peak is an upper limit. It includes space that the programming libraries hold in reserve and, in the deterministic solvers, batches of cells sized to keep the processor busy, so that a run may be possible with less; what none of these solvers can do without is one copy of $f$, which the tables give where it is known. A deterministic solution is thus fast on condition that a processor with a large memory is at hand.

A part of this memory lies in the implementation. The creep channel at $56^3$ nodes took 18 GB on the $r=4$ mesh and 40 GB on the $r=6$ mesh, about twelve copies of $f$, six of them the earlier iterates and residuals kept for Anderson mixing. We have since rewritten this solver so that it stores only the velocity nodes with $v_z>0$, writes the result of each sweep over its source term and mixes in place. It holds the equivalent of about three copies, 4.7 GB on the $r=4$ mesh, which fits on an ordinary graphics card. The diffuse channel at $r=4$ was repeated with it on six CPU cores of the same laptop, where the whole run took 5.5 GB. It converged in the same 51 iterations; its mass flow agrees with that of the earlier run to 2 parts in $10^8$, and the dimensionless density, velocity, temperature and pressure differ by less than $10^{-9}$ in every cell. The discretisation is the same, and so is its error (Sec.~\ref{sec:creep}). Such a saving is a constant factor. It does not change the growth of memory with $\Ma^3$, and the finite-volume cavity solution at $80^3$ nodes, which already stores half of the velocity nodes, does not fit on most processors in double precision. The finite-volume solutions for the cylinder, which took two to six hours, and for the sphere, which took less than forty minutes on the finest grid but up to 98 GB, also ran on single processors, but neither could be repeated at the same resolution in three space dimensions on the same hardware.

The neural solvers of Sec.~\ref{sec:nn} are the expensive entries: seven to a hundred GPU-hours for a shock, the upper figure at Mach 20, which the projection method solves in under nine hours on an older processor, and hours per training stage for a cavity solved deterministically in minutes. The deterministic solution of a nitrogen shock with rotational levels (Sec.~\ref{sec:real}) is dearer still, and shows that the cost of internal energy is a factor equal to the number of levels in memory and more than that in the collision sum.

\begin{table*}[!tp]
\caption{\label{tab:hardware}Processors on which the solutions of this article were computed. The first column gives the names used in Tables~\ref{tab:cost}--\ref{tab:cubecost}. CPU and GPU stand for central and graphics processing units. The memory is that installed on one GPU, in GB of $10^9$ bytes; the figure in brackets is the maker's, which counts in units of $2^{30}$ bytes. For the CPUs of the clusters the number of cores of one processor is given in brackets.}
\footnotesize
\begin{ruledtabular}
\begin{tabular}{lll}
Name & Processor & Memory\\
\hline
A100 & NVIDIA A100 & 86 GB (80)\\
H100 & NVIDIA H100 & 86 GB (80)\\
H200 & NVIDIA H200 NVL & 151 GB (141)\\
GH200 & NVIDIA GH200 Grace Hopper, its GPU & 103 GB (96)\\
B200 & NVIDIA B200 & 192 GB (180)\\
RTX PRO 6000 & NVIDIA RTX PRO 6000 Blackwell Server Edition & 103 GB (96)\\
RTX 2080 Ti & NVIDIA GeForce RTX 2080 Ti & 12 GB (11)\\
Laptop GPU & \tcell{0.5}{the GPU (Blackwell, 6144 cores) of the NVIDIA RTX Spark N1X in a Microsoft Surface Laptop Ultra} & \tcell{0.27}{67 GB, its share of the 137 GB (128) that GPU and CPU have in common}\\
Laptop core & \tcell{0.5}{one of the 20 Arm cores of the same N1X, ten Cortex-X925 and ten Cortex-A725} & \\
Xeon & \tcell{0.5}{Intel Xeon E5-2620 v3 (6), Silver 4116 (12), Gold 5218 (16), 5220 (18), 6148 (20), 6248R (24) and Platinum 8352Y (32)} & \\
EPYC & \tcell{0.5}{AMD EPYC 7402 (24), 7702 (64) and 7H12 (64)} & \\
\end{tabular}
\end{ruledtabular}
\end{table*}

\begin{table*}[!tp]
\caption{\label{tab:cost}Recorded cost of the solutions for normal shocks. The processors are described in Table~\ref{tab:hardware}. They differ between rows, and the methods were not run to equal accuracy, so the entries are a record and not a comparison of speed. A cube without a unit, such as $80^3$, is the number of velocity nodes. The memory used is the peak recorded for the whole job, on the GPU where there is one and in the main memory otherwise; in brackets is its share of the memory of the GPU. One copy of $f$ is calculated from the size of the grid.}
\footnotesize\setlength{\tabcolsep}{3pt}
\begin{ruledtabular}
\begin{tabular}{lllll}
Flow & Method and discretisation & Processor & Memory used & Time\\
\hline
\tcell{0.168}{Shock, Mach~3~/ 10~/ 20} & \tcell{0.25}{DSMC, 48-member ensemble for fourth-order moments} & \tcell{0.2}{one core per member: Xeon E5-2620 v3, 5218, 5220 or 6148, or EPYC 7402} & \tcell{0.19}{0.3~GB per member, about 14~GB in all} & \tcell{0.115}{47~/ 131~/ 109 core-hours}\\
\tcell{0.168}{Shock, Mach~3~/ 10~/ 20} & \tcell{0.25}{neural solver, cubes $48^3$~/ $80^3$~/ $192^3$} & \tcell{0.2}{one A100} & \tcell{0.19}{7.9~/ 35~/ 84~GB (9~/ 41~/ 98\%)} & \tcell{0.115}{6.9~/ 25~/ 102 GPU-hours}\\
\tcell{0.168}{Shock, hard spheres, Mach~20} & \tcell{0.25}{conservative projection} & \tcell{0.2}{one RTX 2080 Ti} & \tcell{0.19}{7.9~GB (67\%)} & \tcell{0.115}{8.6~h}\\
\tcell{0.168}{Shock, hard spheres, Mach~3~/ 10~/ 20} & \tcell{0.25}{discontinuous Galerkin, fast spectral, steady sweeps, 459 nodes, $64^3$~/ $80^3$~/ $80^3$} & \tcell{0.2}{one RTX 2080 Ti} & \tcell{0.19}{6.6~/ 11~/ 11~GB (56~/ 95~/ 95\%); one copy of $f$ 1.0~/ 1.9~/ 1.9~GB} & \tcell{0.115}{9.6~/ 20.9~/ 31.4~h}\\
\tcell{0.168}{Shock, model equations} & \tcell{0.25}{discrete-velocity method} & \tcell{0.2}{one core: Xeon 5218 or 5220, or EPYC 7402 or 7H12} & \tcell{0.19}{0.1--1.2~GB} & \tcell{0.115}{1--10~min}\\
\tcell{0.168}{Nitrogen shock, Mach~7, 60 rotational levels} & \tcell{0.25}{conservative projection, 400 cells, $3.2\times10^6$ unknowns per cell} & \tcell{0.2}{one, then eight B200} & \tcell{0.19}{92~GB (48\%) on one, then 43~GB (22\%) on each of eight; one copy of $f$ 10~GB} & \tcell{0.115}{about 215 GPU-hours}\\
\end{tabular}
\end{ruledtabular}
\end{table*}

\begin{table*}[!tp]
\caption{\label{tab:costbody}Recorded cost of the solutions for flows past bodies, with the entries as in Table~\ref{tab:cost}. The cylinder times of the finite-volume solver include the BGK solution from which each run was started, except at $\Kn=0.25$, where that took a further 1.2 h and 24 GB on 24 cores of a Xeon 8352Y and the Boltzmann run was ended by its two-hour limit after 85 iterations; the time of the discontinuous Galerkin solver does not include its BGK solution. The DSMC run for the cylinder at $\Kn=0.01$ was interrupted and resumed; its time is the sum of the two parts. The sphere times are ranges over Mach 1--10, per Mach number; those of the deterministic solver are for the iteration loop, started from a uniform gas except for a few solutions on the middle grid, which were started from the coarsest. For DSMC the first memory is that of the particles and cells, as the code itself reports it, and the second the peak of the whole job, in which memory shared by the processes of a CPU run is counted once for each of them.}
\footnotesize\setlength{\tabcolsep}{3pt}
\begin{ruledtabular}
\begin{tabular}{lllll}
Flow & Method and discretisation & Processor & Memory used & Time\\
\hline
\tcell{0.168}{Cylinder, Mach~10, $\Kn=0.25$~/ 0.1~/ 0.05} & \tcell{0.25}{finite volume, fast spectral (full collision integral), $60\times64$ to $65\times64$ cells, $144^3$~/ $192^3$~/ $192^3$} & \tcell{0.2}{one A100~/ H100~/ H200} & \tcell{0.19}{31~/ 84~/ 107~GB (36~/ 98~/ 71\%); one copy of $f$ 1.9~/ 5.1~/ 5.1~GB} & \tcell{0.115}{2.0~/ 1.8~/ 1.7~h}\\
\tcell{0.168}{Cylinder, Mach~10, $\Kn=0.01$} & \tcell{0.25}{finite volume, fast spectral, $105\times48$, then $148\times64$ cells, $160^3$} & \tcell{0.2}{one A100, then one H200} & \tcell{0.19}{53~GB (61\%), then 99~GB (65\%); one copy of $f$ 3.6, then 6.8~GB} & \tcell{0.115}{4.5~h, then 1.4~h}\\
\tcell{0.168}{Cylinder, Mach~10, $\Kn=0.1$} & \tcell{0.25}{discontinuous Galerkin, fast spectral, time marching, 3168 nodes, $80^3$} & \tcell{0.2}{one GH200} & \tcell{0.19}{peak not recorded; one copy of $f$ 13~GB} & \tcell{0.115}{45~h}\\
\tcell{0.168}{Cylinder, Mach~10, $\Kn=0.25$~/ 0.1~/ 0.05~/ 0.01} & \tcell{0.25}{DSMC, $15$~/ 48~/ 35~/ $64\times10^6$ particles} & \tcell{0.2}{64 cores: EPYC 7H12, at $\Kn=0.01$ Xeon 8352Y} & \tcell{0.19}{1.9~/ 6.1~/ 5.2~/ 11~GB; whole job 10~/ 30~/ 28~/ 63~GB} & \tcell{0.115}{1.7~/ 5.4~/ 5.3~/ 9.2~h}\\
\tcell{0.168}{Sphere, hard spheres, $\delta=0.1$~/ 1~/ 10} & \tcell{0.25}{finite volume, fast spectral (full collision integral), synthetic iteration; finest grid} & \tcell{0.2}{one RTX PRO 6000 or B200} & \tcell{0.19}{28--92~/ 25--81~/ 23--98~GB (22--58\%); one copy of $f$ 2--12~GB} & \tcell{0.115}{9--39~/ 9--26~/ 9--29~min}\\
 & \tcell{0.25}{all three grids of a case together} & \tcell{0.2}{one RTX PRO 6000 or B200} & \tcell{0.19}{as on the finest grid} & \tcell{0.115}{16--71~/ 16--68~/ 16--79~min}\\
\tcell{0.168}{Sphere, hard spheres, $\delta=0.1$~/ 1~/ 10} & \tcell{0.25}{DSMC, 2.4--$16\times10^6$ particles, all runs of a case} & \tcell{0.2}{one RTX PRO 6000 or B200, shared by four or eight processes} & \tcell{0.19}{0.4--2.3~GB; whole job 10--74~GB (up to 72\%)} & \tcell{0.115}{1.2--7.6~/ 0.9--3.0~/ 0.7--15~h}\\
\tcell{0.168}{Cylinder, Mach~10} & \tcell{0.25}{neural solver, 3180 training loops} & \tcell{0.2}{one B200 (4.9~h), one RTX PRO 6000 (0.8~h)} & \tcell{0.19}{23~GB (12\%), 16~GB (16\%)} & \tcell{0.115}{5.6 GPU-hours}\\
\tcell{0.168}{Sphere, Shakhov model} & \tcell{0.25}{neural solver} & \tcell{0.2}{one B200} & \tcell{0.19}{14~GB (7\%)} & \tcell{0.115}{6--30~min}\\
\tcell{0.168}{Corner of two plates~/ flat-nosed cylinder, three-dimensional} & \tcell{0.25}{boltzmannFoam (finite volume, fast spectral), 21\,312~/ 25\,326 cells, 8552~/ 6488 velocity nodes} & \tcell{0.2}{one x86-64 core of a virtual machine, type not recorded} & \tcell{0.19}{3~GB, calculated} & \tcell{0.115}{1.0~/ 1.9~h}\\
\end{tabular}
\end{ruledtabular}
\end{table*}

\begin{table*}[!tp]
\caption{\label{tab:costint}Recorded cost of the solutions for internal flows, with the entries as in Table~\ref{tab:cost}. The Boltzmann solution for the step was started from a converged solution of the Shakhov model, which took a further 2.2~h and 4.8 GB on four cores of a Xeon 5218. For the thermal-creep channel $r$ is the refinement factor of the mesh (Sec.~\ref{sec:creep}).}
\footnotesize\setlength{\tabcolsep}{3pt}
\begin{ruledtabular}
\begin{tabular}{lllll}
Flow & Method and discretisation & Processor & Memory used & Time\\
\hline
\tcell{0.168}{Cavity, $\delta=0.1$~/ 1~/ 10} & \tcell{0.25}{characteristics, $65^2$ points, $48^3$} & \tcell{0.2}{one GH200} & \tcell{0.19}{peak not recorded; at least 20~GB (20\%): $f$ 4~GB, two collision tables of 8~GB} & \tcell{0.115}{1.9~/ 5.4~/ 46~min}\\
\tcell{0.168}{Cavity, $\delta=0.1$~/ 1~/ 10} & \tcell{0.25}{finite volume, fast spectral, $128^2$, $80^3$ ($64^3$ at $\delta=10$)} & \tcell{0.2}{one B200} & \tcell{0.19}{187~/ 187~/ 87~GB (97~/ 97~/ 45\%); one copy of $f$ 34~/ 34~/ 17~GB} & \tcell{0.115}{6.8~/ 8.6~/ 44~min}\\
\tcell{0.168}{Cavity, $\delta=10$} & \tcell{0.25}{finite volume, fast spectral, $256^2$, $64^3$, single precision} & \tcell{0.2}{one B200} & \tcell{0.19}{173~GB (90\%); one copy of $f$ 34~GB} & \tcell{0.115}{6.4~h}\\
\tcell{0.168}{Cavity} & \tcell{0.25}{neural solver, last training stage} & \tcell{0.2}{one B200, H200 or GH200} & \tcell{0.19}{8--19~GB (4--10\%), in one run 72~GB; not recorded on the GH200} & \tcell{0.115}{6--40~h}\\
\tcell{0.168}{Cubic cavity, $\delta=1$} & \tcell{0.25}{characteristics, $12^3$~/ $16^3$~/ $24^3$ cells, $32^3$} & \tcell{0.2}{2~/ 2~/ 4 laptop cores} & \tcell{0.19}{0.6~/ 1.3~/ 3--4~GB (the last estimated)} & \tcell{0.115}{5~/ 15~/ 26~min}\\
 & \tcell{0.25}{DSMC, half cube, $1.92\times10^6$ particles} & \tcell{0.2}{one laptop core per run} & \tcell{0.19}{0.1~GB per run} & \tcell{0.115}{5.2 core-hours}\\
\tcell{0.168}{Thermal creep, $\Kn=10$} & \tcell{0.25}{finite volume, fast spectral, $56^3$, $r=4$ and $r=6$} & \tcell{0.2}{laptop GPU} & \tcell{0.19}{18 and 40~GB (27 and 60\%)} & \tcell{0.115}{8--28~min}\\
 & \tcell{0.25}{finite volume, fast spectral, low memory, $r=4$, diffuse walls} & \tcell{0.2}{6 laptop cores} & \tcell{0.19}{5.5~GB} & \tcell{0.115}{38~min}\\
 & \tcell{0.25}{DSMC, diffuse~/ specular walls, $15.6\times10^6$ particles} & \tcell{0.2}{16 cores: Xeon 4116, 5218, 6248R, 8352Y and EPYC 7702, 7H12 in turn~/ Xeon 5218} & \tcell{0.19}{1.1~GB for the particles, calculated; whole job 24~/ 25~GB} & \tcell{0.115}{56~/ 14~h}\\
\tcell{0.168}{Backward-facing step, $\Kn=0.01$} & \tcell{0.25}{finite volume, fast spectral, synthetic iteration, 20\,790 cells, $32^3$} & \tcell{0.2}{one RTX PRO 6000} & \tcell{0.19}{21~GB (20\%); one copy of $f$ 2.7~GB} & \tcell{0.115}{45~min}\\
 & \tcell{0.25}{DSMC, $1000\times200$ cells, $2.1\times10^6$ particles} & \tcell{0.2}{4 laptop cores} & \tcell{0.19}{0.4~GB for particles and cells} & \tcell{0.115}{10~h}\\
\tcell{0.168}{Shock tube, nitrogen, $\mathrm{Re}=50$, unsteady} & \tcell{0.25}{finite volume, fast spectral with rotational relaxation, $350\times175$, $60^3$, 21\,202 time steps} & \tcell{0.2}{16 GH200} & \tcell{0.19}{847~GB in all, 53~GB (52\%) on each} & \tcell{0.115}{68~h, about 1090 GPU-hours}\\
\end{tabular}
\end{ruledtabular}
\end{table*}

\subsection{Why the tables give no speed-up factor}

It is tempting to divide the DSMC time of the thermal-creep channel by that of the graphics processor and announce that the deterministic solver is a hundred or more times faster. We do not, for four reasons that apply to most such claims in the literature.

The two results do not have the same error. The DSMC mass flow has a statistical standard error of 0.3\% for the diffuse channel and 0.9\% for the specular one; the deterministic value had a discretisation error of 2\% in one component, and 0.9\% net, before refinement (Sec.~\ref{sec:creep}). A fair comparison is at equal, verified accuracy in a stated quantity, and the answer depends strongly on the quantity: for the mass flow of a creeping flow it favours the deterministic solver by a wide margin, for the drag of a hypersonic body it may not favour it at all. For the Mach 10 cylinder the recorded times of DSMC and of the finite-volume solver are of the same order: 1.7--9.2 h on 64 CPU cores for DSMC, with a statistical error of 0.02--0.03\% in the drag, and two to six hours on one graphics processor for the finite-volume solutions.

The hardware differs. A graphics processor and a group of CPU cores are not commensurable except through energy or price, and both change from year to year. DSMC on graphics processors narrows the gap.\cite{plimpton2019} For the sphere the obstacle is absent, since both methods ran on the same types of graphics processor. For the channel it can largely be removed: the low-memory solver runs the diffuse case at $r=4$ in 38 minutes on six CPU cores, about 4 core-hours, where the DSMC run took about 900. The other three reservations remain.

The cubic cavity of Sec.~\ref{sec:real} permits a comparison free of these two obstacles, because both methods ran on the CPU cores of the same laptop (Table~\ref{tab:hardware}), the shorter runs in turn and more than once, and both have a stated error (Table~\ref{tab:cubecost}). The DSMC code was written for this geometry and moves $2$--$6\times10^7$ particles per second on one core, so the comparison does not disfavour DSMC. In memory DSMC is the cheaper method here, with 0.1 GB against 0.6 to 4 GB. In time the deterministic solution is cheaper for the fields. In averages over bins of side $L/20$, RaySpec on $12^3$ cells reaches an error of about $0.6\times10^{-3}\,U$ in the velocity and $0.4\times10^{-3}\,U$ in the heat flux in 0.18 core-hours; DSMC, whose statistical error falls as the inverse square root of the cost, needs 0.9 to 1.7 core-hours for the first and 5 to 9 for the second, the range being that of our runs. With about twice as many directions, on $16^3$ cells, RaySpec reaches $0.23\times10^{-3}\,U$ and $0.14\times10^{-3}\,U$ in 0.53 core-hours, for which DSMC would need 7 to 13 and 50 to 90. For a single integrated number the advantage disappears: DSMC gives the force on the lid to 0.07\% in 0.09 core-hours. Nor are the other ratios a property of the methods. They fall when the bins are larger, because averaging removes the noise, and with a lid ten times slower they would rise a hundredfold for standard DSMC; near equilibrium, variance-reduced formulations avoid that increase.\cite{baker2005,homolle2007,radtke2011}

\begin{table}
\caption{\label{tab:cubecost}Cost and error of the two methods for the cubic cavity (hard spheres, $\delta=1$, lid Mach number 0.55) on the CPU cores of the same laptop. The errors of the velocity vector and of the heat-flux vector are root mean squares over bins of side $L/20$, in units of $10^{-3}\,U$; that of the force on the lid is in per cent. For DSMC they are standard errors. For RaySpec they are the differences from the longer DSMC computation, the last row, with its statistical part subtracted for the two vectors; they contain the errors of the spatial grid and of the velocity discretisation. RaySpec has 384 to 624 directions per station and, in the third row, 864 to 1296. On $12^3$ cells the force is closer than its grid error of 0.07\%, because errors cancel. The memory is the peak of the largest process, for $24^3$ cells an estimate; in short tests all processes of a run together took up to 17\% more. The times are means over repeated runs, except for the two longest, which were run once; repeated runs differed by up to about 50\%, since the cores are not equally fast and were shared with other work.}
\begin{ruledtabular}
\begin{tabular}{lccccc}
 & Core-hours & Memory (GB) & $\bm u$ & $\bm q$ & Force\\
\hline
RaySpec, $12^3$ cells & 0.18 & 0.6 & 0.63 & 0.44 & 0.01\\
RaySpec, $16^3$ cells & 0.50 & 1.3 & 0.54 & 0.35 & 0.05\\
\quad with more directions & 0.53 & 2.0 & 0.23 & 0.14 & 0.05\\
RaySpec, $24^3$ cells & 1.7 & 3--4 & 0.45 & 0.30 & 0.06\\
DSMC, $2.4\times10^5$ particles, $4\times10^4$ steps & 0.09 & 0.02 & 2.2 & 3.5 & 0.07\\
DSMC, $1.92\times10^6$ particles, $2\times10^5$ steps & 5.2 & 0.1 & 0.36 & 0.57 & 0.01\\
\end{tabular}
\end{ruledtabular}
\end{table}

The human cost differs. A DSMC run needs a cell size, a time step and a particle number, and rules for choosing them exist.\cite{alexander1998,garcia2000,rader2006} A deterministic run needs a velocity domain, a velocity resolution, an angular rule and a spatial scheme whose errors interact, and the refinement studies that make the result trustworthy multiply the cost of one run by five or ten. The costs in Tables~\ref{tab:cost}--\ref{tab:costint} are those of the final runs only.

And the comparison changes with the regime. Towards the continuum limit both methods become expensive, for different reasons: DSMC because its cells must resolve the mean free path, deterministic solvers because first-order transport and plain source iteration converge slowly, although second-order transport with a synthetic iteration has kept the time for the sphere the same from $\delta=0.1$ to 10. Towards free-molecular flow both become cheap. The honest statement is that for steady one- and two-dimensional flows of a monatomic gas, in the transition regime, a deterministic solution with the full collision integral now fits on one graphics processor and, in the cases recorded here, costs minutes to hours, or up to two days with the discontinuous Galerkin solver; that this is far below the cost of a DSMC solution accurate in the higher moments of a slow flow; and that the statement does not yet extend, at comparable accuracy, to the near-continuum regime or to gases with internal energy. In three dimensions solutions have been obtained on modest hardware (Sec.~\ref{sec:real}), but only that of a cubic cavity has had its accuracy tested in the same way.

\section{How wrong are the relaxation models?}\label{sec:models}

Most deterministic computations of hypersonic rarefied flow solve not Eq.~(\ref{eq:boltz}) but a model: BGK,\cite{bgk1954} the ES model,\cite{holway1966,andries2000} the Shakhov model\cite{shakhov1968} or, for diatomic gases, the Rykov model.\cite{rykov1975} The solvers built on them are mature, three-dimensional and efficient,\cite{mieussens2000jcp,li2009,li2015,titarev2012,titarev2020,xu2010,liu2020,su2020gsis} and for many purposes they are the right tool. What has been scarce is a measurement of their error against the equation they replace, at hypersonic conditions, with the numerical error of both sides controlled. The present data give one, summarised in Table~\ref{tab:models}.

\begin{table*}
\caption{\label{tab:models}Error of relaxation models and moment equations relative to the Boltzmann equation with the full collision integral (hard spheres; variable hard spheres for the cylinder and the step; nitrogen with rotational relaxation for the shock tube), each solved deterministically on the same or a converged discretisation. Sphere values are relative to the Boltzmann solution at $\delta=0.1$; for the fields of the step the entries are root-mean-square differences, and for the shock tube mean differences. BGK and ES stand for the Bhatnagar--Gross--Krook and ellipsoidal-statistical models, R13 and R26 for the regularised 13- and 26-moment equations.}
\begin{ruledtabular}
\begin{tabular}{llll}
Flow & Quantity & Model & Model $-$ Boltzmann\\
\hline
\tcell{0.27}{Cylinder, Mach 10, $\Kn=0.25$} & \tcell{0.25}{stagnation heat flux} & \tcell{0.19}{BGK} & \tcell{0.19}{$-7.0\%$}\\
\tcell{0.27}{Sphere, $\delta=0.1$, Mach 1 / 10} & \tcell{0.25}{drag coefficient} & \tcell{0.19}{Shakhov} & \tcell{0.19}{$-0.8\%$ / $+2.8\%$}\\
 & \tcell{0.25}{heat-transfer coefficient} & \tcell{0.19}{Shakhov} & \tcell{0.19}{$-0.9\%$ / $+2.3\%$}\\
\tcell{0.27}{Thermal creep, $\Kn=10$} & \tcell{0.25}{mass flow} & \tcell{0.19}{BGK / Shakhov / ES} & \tcell{0.19}{$-1.9\%$ / $-0.3\%$ / $+0.5\%$}\\
\tcell{0.27}{Cavity, $\delta=10$} & \tcell{0.25}{heat flux at the centre} & \tcell{0.19}{BGK / Shakhov} & \tcell{0.19}{$-18\%$ / $+14\%$}\\
\tcell{0.27}{Backward-facing step, $\Kn=0.01$} & \tcell{0.25}{mass flow} & \tcell{0.19}{Shakhov / R26 / R13} & \tcell{0.19}{$+0.5\%$ / $+5.6\%$ / $-5.4\%$}\\
 & \tcell{0.25}{velocity $u_x$} & \tcell{0.19}{Shakhov / R26 / R13} & \tcell{0.19}{0.6\% / 5.0\% / 5.1\%}\\
 & \tcell{0.25}{heat flux $q_x$} & \tcell{0.19}{Shakhov / R26 / R13} & \tcell{0.19}{12\% / 13\% / 29\%}\\
\tcell{0.27}{Shock tube, $\mathrm{Re}=50$, $t=1$} & \tcell{0.25}{density / temperature} & \tcell{0.19}{Shakhov-type} & \tcell{0.19}{0.08\% / 0.06\%}\\
\end{tabular}
\end{ruledtabular}
\end{table*}

Three observations follow. The Shakhov model, which has the correct Prandtl number, predicts the drag and heat transfer of the sphere to within 3\% from Mach 1 to 10 at all three rarefaction parameters; this is a strong result for a model with one relaxation time, and it justifies its use for aerodynamic coefficients. The error is not constant: in the drag of the sphere it changes sign between Mach 2 and Mach 5 and then grows with Mach number, to 2.8\% at $\delta=0.1$ but only 1.2\% at $\delta=10$ [Fig.~\ref{fig:sphere}(c)], so a model calibrated at one condition cannot be assumed accurate at another. And the error in a quantity that depends on the non-equilibrium part of the distribution rather than on its integral, such as the non-Fourier heat flux at the centre of the cavity, is an order of magnitude larger and differs in sign between models. A model equation is a closure; like the moment closures of Secs.~\ref{sec:shock} and \ref{sec:cylinder}, it can be right about the loads and wrong about the mechanism.

\begin{figure*}
\includegraphics[width=\textwidth]{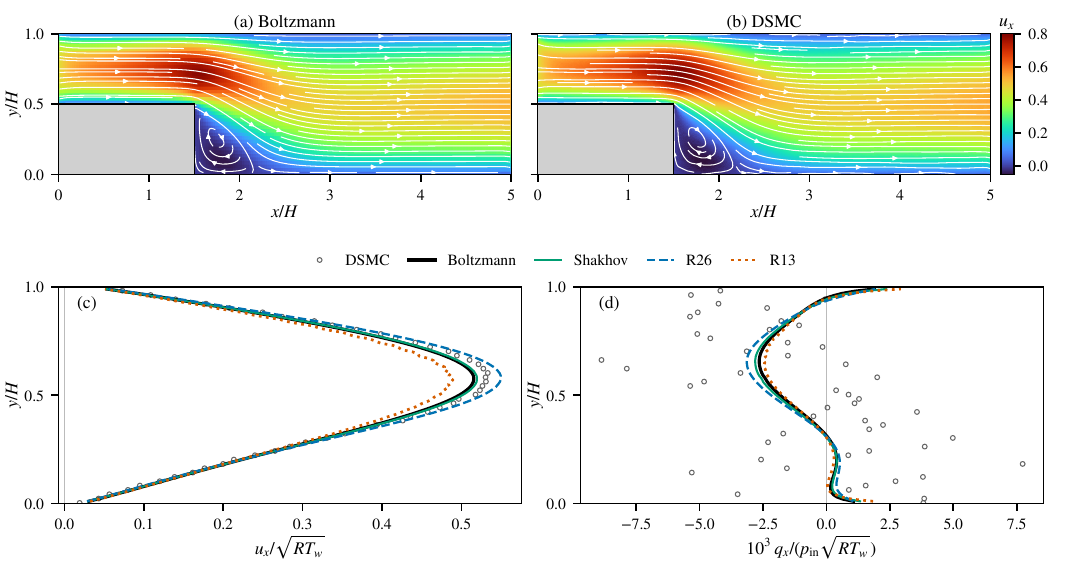}
\caption{\label{fig:step}Pressure-driven flow over a backward-facing step at $\Kn=0.01$, pressure ratio 2. Axial velocity in units of $\sqrt{RT_w}$: (a) deterministic solution of the full Boltzmann equation and (b) DSMC, as sampled, without smoothing, both with streamlines. Profiles at $x=2.5H$ of (c) the axial velocity $u_x$ and (d) the axial heat flux $q_x$, $H$ being the height of the channel and $p_{\rm in}$ the inlet pressure; circles: every fourth DSMC cell, as sampled; their scatter in (d) is statistical noise. R13 and R26 are the regularised 13- and 26-moment equations.}
\end{figure*}

\emph{A pressure-driven step, with moment equations.} The cases above are far from the continuum limit. A case near it, which also admits the moment equations, is the flow over a backward-facing step at $\Kn=0.01$ (Fig.~\ref{fig:step}). The channel has height $H$ and length $5H$, the step is $0.5H$ high and $1.5H$ long, the inlet pressure $p_{\rm in}$ is twice the outlet pressure and the walls are diffuse at the temperature $T_w$. We solved it with the full collision integral for variable hard spheres, $\mu\propto T^{0.74}$, by the fast spectral operator in a discrete-velocity finite-volume scheme with $32^3$ velocity nodes, accelerated by a synthetic equation,\cite{su2020gsis,zhu2021gsis} which converges in 58 iterations; with the Shakhov model in the same scheme; with the regularised 13- and 26-moment equations (R13, R26);\cite{struchtrup2003,gu2009} and with DSMC. Halving the number of cells changes the mass flow of the Boltzmann solution by 0.1\%, and a finer mesh lowers that of the Shakhov solution by 0.2\%; the velocity grids were not refined. The DSMC run has $1000\times200$ cells, each half a mean free path wide at the inlet, and about twelve particles per cell.

The Shakhov model reproduces the Boltzmann solution to about 1\% in velocity, temperature, shear stress and transverse heat flux, but misses the axial heat flux by 12\%; the differences quoted here and below for the fields are root-mean-square values over $0.15<x/H<4.85$, relative to the root-mean-square of the Boltzmann field. The Boltzmann solution explains why. The transverse heat flux in this flow is close to Fourier's law, evaluated with the local temperature gradient and conductivity: the remainder is 12\% of it. The axial heat flux is almost all remainder (99\%): it follows not the temperature gradient but the stresses and the velocity field, a contribution that a correct Prandtl number does not fix. The error of the model thus sits in the part of the solution that Fourier's law does not contain, even at a Knudsen number where the flow would often be computed with the Navier--Stokes equations. In quantities that depend little on that part the model is better still: in the shock tube of Sec.~\ref{sec:tube} a Shakhov-type relaxation in place of the elastic collision integral changes the density and the temperature by less than 0.1\% on average.

The moment equations behave differently. R26 and R13 depart from the Boltzmann solution by 5\% in velocity, with mass flows 5.6\% too high and 5.4\% too low; in the axial heat flux the thirteen additional moments reduce the error from 29\% to 13\%. Part of these differences is not a matter of closure: the moment equations are those of Maxwell molecules, with $\mu\propto T$, although at the temperatures of this flow the two viscosities differ by less than 3\%, and their wall and inlet conditions are conditions on moments and not on the distribution.

The comparison with DSMC tests the axial heat flux and adds a caution. In single cells this heat flux is buried in noise [Fig.~\ref{fig:step}(d)], but a projection over the whole flow is not. If the difference between DSMC and the Boltzmann solution is written as a multiple $a$ of the difference between the Shakhov and the Boltzmann solutions, $a=0$ means that DSMC sides with the Boltzmann equation and $a=1$ that it sides with the model. The run gives $a=-0.22\pm0.09$, or $-0.06\pm0.09$ if the DSMC values are raised by 3\% to allow for their being sampled after the collision step. Either way DSMC supports the full collision integral in this moment, and not the model.

The caution concerns the boundary conditions. In our first DSMC run the gas next to the inlet was up to 2\% warmer than the wall, which no other solution showed. The cause was the way in which the inlet pressure was imposed: the velocity of the entering molecules was taken from the instantaneous mean velocity of the few particles in the boundary cell, and its fluctuations were fed back into the flow as heat. With that velocity averaged over about a thousand time steps, the gas enters at the wall temperature to within 0.2\%, and the mass flow is 1.9\% lower than in the first run. This error of a particle simulation was found because a noise-free solution of the same equation did not show it. In the corrected run, used here, the pressure and the temperature averaged over the height of the channel agree with the Boltzmann solution to within $0.005\,p_{\rm in}$ and $0.003\,T_w$. Relative to its mass flow the Boltzmann and Shakhov solutions carry 1.9\% and 1.4\% less gas, R13 7.3\% less and R26 3.6\% more. The offset of the Boltzmann solution exceeds the statistical error of DSMC, 0.14\%, and the 0.5\% by which the two halves of the run differ. The spatial mesh does not explain it, and a different inlet condition in the deterministic solver changes the mass flow by less than 0.1\%. We have not varied the cell size and the time step of DSMC or the velocity grid of the deterministic solver, and until that is done we do not assign the offset to either method.

\section{From hard spheres to real gases}\label{sec:real}

Almost everything above concerns monatomic gases with hard-sphere or variable-hard-sphere collisions. A reader interested in flight is entitled to ask how much of it survives in air.

\emph{Intermolecular potential.} The hard-sphere viscosity varies as $T^{1/2}$; that of argon as about $T^{0.8}$, and at the temperatures behind a strong shock the repulsive part of the potential controls the structure. The measured density thickness of argon shocks\cite{alsmeyer1976} is reproduced by DSMC with a suitable viscosity index\cite{bird1983,bird1994,macrossan2003} and from first principles by DSMC with \emph{ab initio} potentials\cite{sharipov2017shock,sharipov2012abinitio} and by molecular dynamics.\cite{valentini2009} Deterministic solvers are not confined to hard spheres: the projection method takes an arbitrary scattering law,\cite{tcheremissine2006,dodulad2014} the fast spectral method has been extended to Lennard-Jones and general kernels,\cite{wu2013,gamba2017} as DSMC has been,\cite{venkattraman2012} and our cylinder solutions use the variable-hard-sphere kernel. What has not been done is the programme of Secs.~\ref{sec:shock}--\ref{sec:sphere} with a realistic potential: several solvers, fourth-order moments, the infinite-Mach limit. We expect the qualitative findings on the heat-flux balance to survive, since they depend on the bimodal character of $f$ and not on the kernel, and the quantitative ones (the thickness, the freezing Mach number, the magnitude of the overshoot) to change. This is an expectation, not a result.

\emph{Internal energy.} For a diatomic gas the kinetic equation is that of Wang Chang and Uhlenbeck,\cite{wangchang1951} with a distribution for each internal state and cross-sections for every transition. Deterministic solutions exist for multi-level model gases and, by the projection method, for nitrogen with discrete rotational levels;\cite{munafo2014,tcheremissine2006,tcheremissine2012} practical computations use the Rykov model or its descendants,\cite{rykov1975,wu2015polyatomic} which describe rotational relaxation by a collision number and say nothing about the rotational distribution. DSMC, by contrast, treats rotation and vibration routinely with the Borgnakke--Larsen model\cite{borgnakke1975} and, increasingly, with trajectory calculations on \emph{ab initio} surfaces.\cite{koura1997,valentini2015} Nitrogen shock structures\cite{robben1966,alsmeyer1976,elizarova2007} are the natural first target. We have taken one step: a Mach 7 shock in nitrogen with 60 rotational levels and a collision kernel taken from classical trajectories, solved by the conservative projection method on graphics processors, agrees with DSMC using the same kernel to about 1\% of the jump in density and in the translational and rotational temperatures, with a density thickness of 5.73 against 5.86 reference lengths.\cite{boltzmannsi} It cost about 215 GPU-hours for one Mach number in one dimension, which measures the distance to a two-dimensional diatomic computation. Vibration has not been attempted.

\emph{Chemistry and ionisation.} At orbital entry speeds the gas dissociates and ionises, and the rate processes, not the translational non-equilibrium, control the heating.\cite{candler2019} With the full collision integral, reactions have been treated in model mixtures,\cite{groppi2008} but not, to our knowledge, in the flow past a body, and we see no near prospect of a deterministic solver competing with DSMC there. The realistic role of deterministic solutions in reacting flow is to supply non-reacting baselines with a stated error against which the particle models of translational and rotational non-equilibrium are tested, so that their remaining error can be assigned to the chemistry.

\emph{Gas--surface interaction.} All the solutions here use fully diffuse walls (and, in the channel, specular ones). Scattering kernels with partial accommodation are standard,\cite{cercignani1971,lord1991,wu2017bc} and reference data on slip and jump coefficients are available.\cite{sharipov2011} The uncertainty in the accommodation coefficients of real surfaces changes the heat flux by more than any difference between methods reported in this article. A deterministic solver accepts any scattering kernel as a boundary condition at no cost, and resolves the discontinuous distribution it produces; this is an advantage that has hardly been used.

\emph{Three dimensions.} The sphere is axisymmetric and the cylinder plane. A three-dimensional body adds one coordinate to a five-dimensional problem. Relaxation-model solvers handle complete vehicles.\cite{li2009,titarev2020,zhu2019} With the full integral, three-dimensional flows have been computed past blunt bodies in a diatomic gas,\cite{wilson2009} past a waverider at Mach 5, with $24^3$ velocity nodes in the kinetic cells of a hybrid solver,\cite{zabelok2015} and past a cuboid with $32^3$ nodes.\cite{dimarco2018} At the resolution used here for the cylinder and the sphere, a three-dimensional solution is beyond single processors and calls for distributed solvers with adaptive or compressed velocity representations. At lower resolution it is already feasible on modest hardware. With boltzmannFoam,\cite{boltzmannfoam} a finite-volume solver for unstructured meshes that we are developing in OpenFOAM and that is organised like the DSMC solver dsmcFoam,\cite{scanlon2010} we computed the two three-dimensional test cases of Ref.~\onlinecite{scanlon2010} for hard spheres: hypersonic flow along the corner of two plates and past a flat-nosed cylinder. On 21\,000 cells for the corner and 25\,000 for one quarter of the cylinder flow, with 8600 and 6500 velocity nodes per cell, each run needed about 3~GB of memory and one to two hours on a single CPU core, and drag and heat transfer differ from DSMC by 0.3--4\%. In both cases the free stream is narrower than the spacing of the velocity nodes. It is therefore split from $f$: its collisions with all other molecules are computed with the full integral, those among its own molecules with the Shakhov model, which is also used in cells very close to equilibrium. The run for the flat-nosed cylinder was ended before it met its convergence criterion, with the loads steady to 0.05\% over the last 28 steps but the residual of two cells above the tolerance. No refinement study of these two flows has been made, so the differences are not error estimates. The solver, with the set-up and the logs of both cases, is openly available\cite{boltzmannfoam} and will be described elsewhere; its repository also holds the plane test cases of the same reference, two flat plates and a cylinder, which are not discussed here.

\begin{figure*}
\widefig{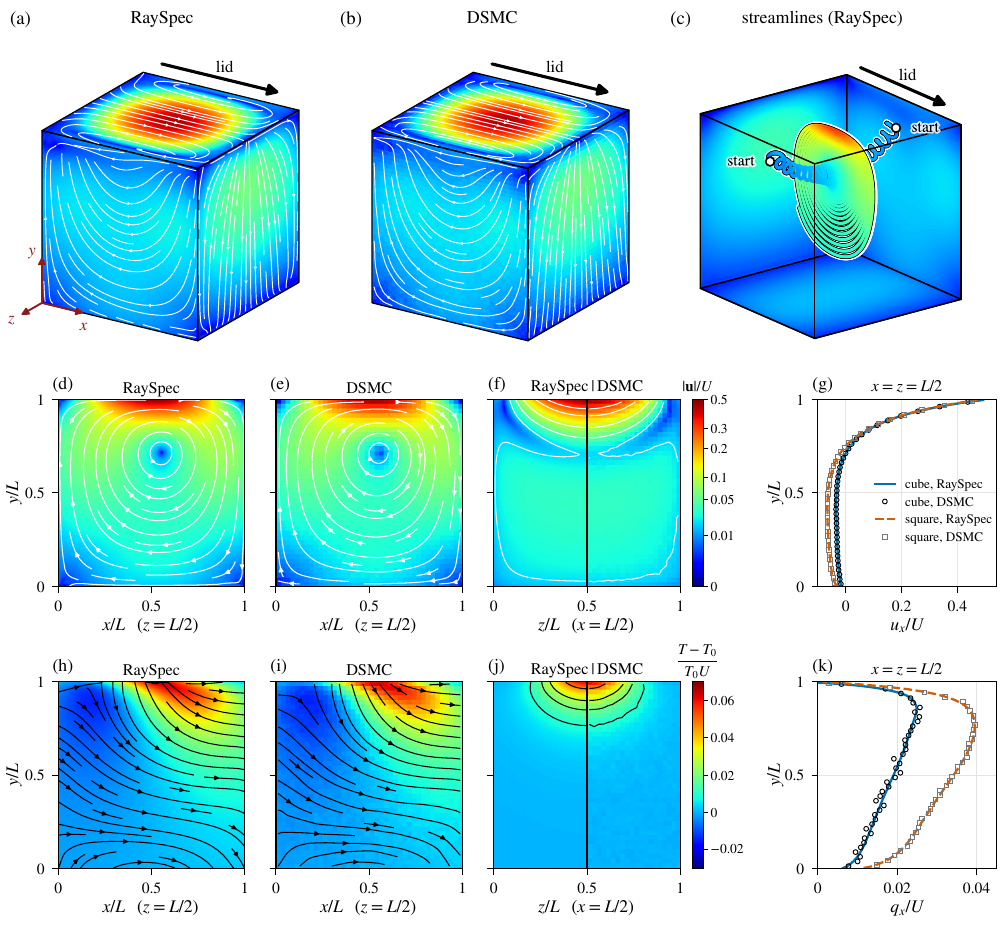}
\caption{\label{fig:cube}Lid-driven flow in a cube, hard spheres, $\delta=1$, lid Mach number 0.55, by RaySpec ($24^3$ cells) and by DSMC (cells of side $L/40$, drawn as sampled). (a), (b) The whole cube from outside: speed and streamlines of the gas next to the lid, to the end wall $z=L$ and to the wall $x=L$, in the outermost cells of DSMC and, for RaySpec, in the middle of these cells. One half was computed, and the other is its mirror image. (c) Two streamlines of the RaySpec solution, mirror images of each other and coloured by the speed: from its start near an end wall each winds round the axis of the vortex to the plane of symmetry $z=L/2$ and moves outwards there. The three walls behind them are coloured by the speed of the gas there. (d)--(f) Speed and (h)--(j) temperature: in the plane of symmetry from RaySpec [(d), (h)] and from DSMC [(e), (i)], with streamlines and heat-flux lines, and in the plane $x=L/2$, with contour lines [(f), (j)], where the left half is RaySpec and the right half DSMC. The colour scale beside (f), proportional to the cube root of the speed, holds for (a)--(f). (g) Velocity and (k) heat flux on the vertical centre line of the cube and of the square cavity at the same $\delta$ and lid Mach number. Units as in Fig.~\ref{fig:rayfields}.}
\end{figure*}

One three-dimensional flow has been solved with its errors examined as in the rest of this article: the lid-driven cavity in a cube (Fig.~\ref{fig:cube}). Cubic and other box-shaped cavities have been computed before with the BGK model\cite{hwang1992} and, for an oscillating lid, with the discrete unified gas-kinetic scheme.\cite{wang2018cavity} We extended RaySpec to three dimensions. Seen from a station, the twelve edges divide the directions into six solid angles, one for each face, and each receives a Gauss rule of its own, so that no rule contains a jump of $f$ (Algorithm~\ref{alg:ray}). Gas, walls and units are those of Sec.~\ref{sec:cavity}, with $\delta=1$, lid Mach number 0.55 and the lid speed $U\sin^2(\pi x/L)\sin^2(\pi z/L)$, $z$ being the direction across the lid. We then computed the same flow by DSMC, which shares with RaySpec the molecular model and the wall condition and nothing else. In averages over cubes of side $L/20$ the solution on $24^3$ cells differs from that of DSMC by at most $6\times10^{-4}\,U$ in root mean square in density, velocity, temperature, stress and heat flux, where the statistical error of DSMC is $2$--$3\times10^{-4}\,U$. Most of the rest is an error of RaySpec, in the quadrature over directions. With 864 to 1296 directions per station instead of 384 to 624, on $16^3$ cells, the largest difference falls to $3.6\times10^{-4}\,U$, and no more than $2\times10^{-4}\,U$ remains in any of these quantities when the statistical part is subtracted. The spatial grid matters less: from $16^3$ to $24^3$ cells the averages change by at most $3.3\times10^{-4}\,U$. The force on the lid, in units of $p_0L^2U$, is $-0.1094$ and $-0.1095$ in these two solutions, $-0.1094$ by DSMC and $-0.1096\pm0.0001$ from a run of the general DSMC code SPARTA\cite{plimpton2019} on cells of side $L/20$. The two-dimensional form of the same code, on $16^2$ cells, reproduces the solution of Sec.~\ref{sec:cavity} for the square cavity to within $9\times10^{-4}\,U$. The motion in the third direction is weak but systematic [Fig.~\ref{fig:cube}(c)]: along the axis of the vortex the gas drifts from the end walls towards the plane of symmetry, and it returns in the outer turns. Averaged over a circle of radius $0.1L$ round the axis in the plane $z=0.2L$, the drift is $0.0029\,U$ in both solutions, with a statistical error of $0.0001\,U$ in that of DSMC. The heat flux is the hardest of these quantities to obtain because it is small: the root mean square of its largest component over the cube is $0.017\,U$, so that an error of $10^{-3}\,U$, invisible in the velocity, is 6\% of it. The end walls are felt throughout. In the plane of symmetry, where the lid moves as in the square cavity, the return flow on the vertical centre line reaches 52\% of its strength in the square, and the largest $q_x$ on that line 63\% [Figs.~\ref{fig:cube}(g) and \ref{fig:cube}(k)]. The solution on $24^3$ cells took 26 minutes on four cores of a laptop, and that on $12^3$ cells, whose averages differ from it by at most $6\times10^{-4}\,U$, four to seven minutes on two; Table~\ref{tab:cubecost} compares the cost with that of DSMC. This is one subsonic flow at one Knudsen number; the same cube, with a lid ten times slower, is now one of the test cases distributed with boltzmannFoam, and a hypersonic flow in three dimensions with the same control of the errors remains to be done.

\section{Neural solvers: a third route}\label{sec:nn}

A different way to obtain a noise-free $f$ is to represent it by a neural network and train the network on the residual of the kinetic equation, with no solution data.\cite{raissi2019,lou2021,deflorio2021,li2024sparse} Related work uses networks to accelerate or replace the collision operator\cite{xiao2021,holloway2021,miller2022,roohi2026pofcoll} or to learn closures and low-rank surrogates.\cite{han2019,roohi2026pofnozzle} We have trained networks of this kind, with the collision integral evaluated by the same fast spectral operator, for the hard-sphere shock to Mach 30, the cylinder at $\Kn=0.25$ and 0.1, the cavity and (with the Shakhov model) the sphere;\cite{roohi_pinnshock,roohi_pinnmoments,roohi2026pofnn,roohi_corner,boltzmannsi} at Mach 30 every moment up to fourth order differs from DSMC by at most 0.34\% of its peak. Training combines a first-order optimiser with quasi-Newton stages, which proved essential.\cite{kingma2015,urban2025,kiyani2025}

The honest assessment is in two parts. As forward solvers, these networks are not competitive (Tables~\ref{tab:cost} and \ref{tab:costint}): the Mach 20 shock took about a hundred GPU-hours, against 8.6 h for the projection method, and a training stage of a cavity network takes 6--40 h against 2--46 min for the characteristics solver. Their accuracy also had to be established case by case against the deterministic and DSMC solutions; a network carries no error estimate of its own, and in deep cavities the error is strongly regional.\cite{roohi_mcdevitt} What they offer is a representation: a continuous, differentiable $f(\bx,\bv)$ of about $10^4$ parameters that can be interrogated anywhere, that builds the known structure of the solution (the two Maxwellians of a shock, the wall-emitted and collided parts along a characteristic) into its form, and that can be continued in a parameter. Whether that becomes a route to parametric solutions, across Mach and Knudsen number, at a cost below that of repeated deterministic solves is an open question treated elsewhere;\cite{roohi2026pas,roohi2027vacuum} it should be answered by measurements of cost at equal verified accuracy, which do not yet exist.

\section{Accelerating the deterministic solver: work in progress}\label{sec:accel}

The cost of a deterministic solution grows towards the continuum limit mainly because the number of iterations grows. For the finite-volume solvers of the sphere and the step we largely removed that growth with an existing method, the general synthetic iterative scheme,\cite{su2020gsis,zhu2021gsis} while keeping the full collision integral. For the integration along characteristics we are working on a correction of a different kind. This section describes it and the first results, for the cavity solver RaySpec of Sec.~\ref{sec:rayspec}; they are recent, and more limited than the results of the preceding sections.

\subsection{Why the iteration slows down, and how it is accelerated}

One iteration of RaySpec takes the gain and the loss rate from the last iterate $f^k$ and integrates along the rays; we write the result as $\mathcal T(f^k)$. Molecules thus carry information over about one mean free path per iteration. When the mean free path is a small fraction of the cavity, the influence of the walls spreads into the gas as if by diffusion, and the change between two iterations becomes much smaller than the error that remains. Synthetic acceleration, developed for neutron transport,\cite{adams2002} estimates this remaining error from a cheaper, low-order problem and removes it at once.

We take the low-order problem to be a kinetic equation. With the change $D=\mathcal T(f^k)-f^k$, the remaining error $e$ of $\mathcal T(f^k)$ is estimated from the linearised Shakhov model,\cite{shakhov1968}
\begin{equation}
\bv\cdot\nabla e+\nu_s\,e=\nu_s\,\mathcal S[e]+\mathcal G[D],
\label{eq:accel}
\end{equation}
with diffuse walls that emit no net mass. Here $\nu_s$ is the constant collision frequency of the model, $\mathcal S$ its linearised gain, and $\mathcal G[D]$ the gain produced by the change $D$, computed from the 13 moments of $D$; a constant is subtracted from the source so that mass is conserved. The next iterate is
\begin{equation}
f^{k+1}=\mathcal T(f^k)+M_0\,h_{13}[e],
\label{eq:accelupdate}
\end{equation}
where $M_0$ is the equilibrium Maxwellian and $h_{13}[e]$ the 13-moment polynomial with the moments of $e$, followed by Anderson mixing.\cite{walker2011} Equation~(\ref{eq:accel}) is solved on $80^2$ cells by a Krylov method. The Shakhov model enters only through this correction. When the iteration has converged, $D=0$, hence $e=0$, and $f=\mathcal T(f)$ is the solution with the full collision integral, on the same discretisation as before. A poor model would slow the convergence; it would not change the result.

\subsection{Relation to existing schemes}

The idea of a synthetic correction is not ours, and the schemes differ in the low-order problem. In the general synthetic iterative scheme of Wu and co-workers, and in the schemes that preceded it, the low-order problem is macroscopic.\cite{valougeorgis2003,wu2017fast,su2020gsis} The conservation laws are solved with the stress and the heat flux written as the Newton and Fourier laws plus higher-order terms taken from the current $f$, so that in the continuum limit the Navier--Stokes--Fourier equations are being solved. The scheme does not depend on the collision operator: it has been used with the linearised Boltzmann operator\cite{wu2017fast,su2020gsis} and, in nonlinear form, demonstrated with the Shakhov model up to supersonic flow past a cylinder.\cite{zhu2021gsis} We used it with the full collision integral for the step of Sec.~\ref{sec:models} and for the sphere up to Mach 10 (Sec.~\ref{sec:sphere}). Zhang \emph{et al.}\cite{zhang2026} keep the full quadratic operator in the residual of a Newton iteration and accelerate the inner iteration by moment equations with Chapman--Enskog closure.

In our scheme the low-order problem is not a set of moment equations but the linear Shakhov equation itself, in the full velocity space, and the equation being solved is the Boltzmann equation with the full, nonlinear hard-sphere operator. In neutron transport the corresponding choice, a cheaper transport equation in place of a diffusion equation, is known as transport synthetic acceleration.\cite{ramone1997} It has two advantages. No constitutive law has to be supplied, and the diffuse-wall condition is imposed on the distribution itself, so the low-order problem contains the Knudsen layers and the molecules that cross the cavity without colliding. It also has a price. The low-order problem has a velocity space of its own, and its cost grows with $\delta$: 23 Krylov steps per iteration at $\delta=10$ and about 100 at $\delta=40$ and 160 at $\delta=100$. The macroscopic schemes have been shown to remain accurate on cells much larger than the mean free path\cite{su2020gsis,su2021} and to work in high-speed flow;\cite{zhu2021gsis} for the kinetic low-order problem we have shown neither.

\subsection{First results}

\begin{figure*}
\includegraphics[width=0.94\textwidth]{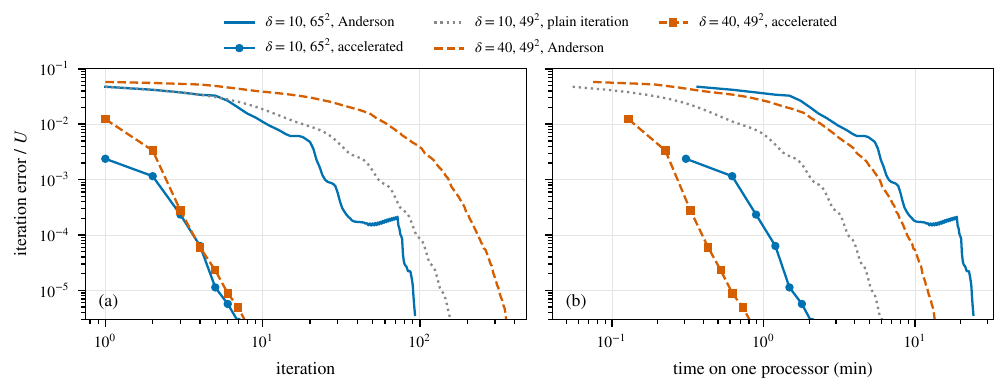}
\caption{\label{fig:accel}Convergence of the cavity solver RaySpec without and with synthetic acceleration, for the runs of Table~\ref{tab:accel} at $\delta=10$ and 40: iteration error against (a) the number of iterations and (b) the time on one processor. Full lines: $\delta=10$ with $65^2$ stations; dotted: $\delta=10$ with $49^2$ stations, plain iteration; dashed: $\delta=40$ with $49^2$ stations. Symbols mark the accelerated runs. Each curve gives the distance from the converged Anderson solution on the same grid, and therefore measures the error of the iteration, not that of the discretisation.}
\end{figure*}

Table~\ref{tab:accel} and Fig.~\ref{fig:accel} compare the accelerated iteration with the plain iteration and with Anderson mixing alone. All runs start from a gas at rest, and the runs compared for one case were made on the same processor. At $\delta=10$ ($\Kn\simeq0.09$), on the grid used in Sec.~\ref{sec:cavity}, the iteration error falls below $10^{-4}\,U$ in 4 iterations instead of 76, and the converged solution is reached in 11 iterations and 3.2 min instead of 118 iterations and 31 min. The two converged solutions differ by $4\times10^{-8}\,U$. The correction adds about a tenth to the time of an iteration on this grid. At $\delta=40$ ($\Kn\simeq0.02$), on a coarser grid, 394 iterations become 14, and the converged solutions differ by $1.3\times10^{-6}\,U$. The saving is thus larger nearer the continuum limit, where it is needed.

At $\delta=100$ ($\Kn\simeq0.009$) the accelerated iteration converges in 24 iterations, whereas Anderson mixing alone is still $4.7\times10^{-3}\,U$ from the solution after 500, although its change per iteration has fallen to $8\times10^{-5}\,U$. The unaccelerated solver, started from the accelerated solution, remains there; started from the last Anderson iterate, it moves towards the accelerated solution. A small change between iterations is therefore not evidence of convergence.

\begin{table*}
\caption{\label{tab:accel}Iterations and time of the cavity solver RaySpec without and with synthetic acceleration: hard spheres, lid Mach number 0.055, full collision integral, start from a gas at rest, each run on one NVIDIA B200 processor. Anderson mixing has depth 5, or 4 in the first row; it is also applied to the accelerated runs. The iteration error is the root-mean-square difference, over the cavity and over $\rho$, $\bm u$, $T$, $\sigma_{xy}$ and $\bq$, from the converged solution with Anderson mixing, or at $\delta=100$ from the accelerated solution; converged means that the largest change of $\rho$, $\bm u$ and $T$ in one iteration is below $10^{-7}\,U$. The times differ from those of Table~\ref{tab:costint}, which were recorded on another processor.}
\begin{ruledtabular}
\begin{tabular}{llcccc}
 & & \multicolumn{2}{c}{Iteration error below $10^{-4}\,U$} & \multicolumn{2}{c}{Converged}\\
Case & Iteration & iterations & time & iterations & time\\
\hline
$\delta=10$, $65^2$ stations, $48^3$ & Anderson & 76 & 19.9 min & 118 & 30.7 min\\
 & accelerated & 4 & 1.2 min & 11 & 3.2 min\\
$\delta=10$, $49^2$ stations, $32^3$ & plain & 96 & 3.6 min & 211 & 8.0 min\\
 & Anderson & 48 & 1.9 min & 82 & 3.2 min\\
 & accelerated & 4 & 0.2 min & 11 & 0.6 min\\
$\delta=40$, $49^2$ stations, $32^3$ & Anderson & 232 & 8.9 min & 394 & 15.0 min\\
 & accelerated & 4 & 0.4 min & 14 & 1.5 min\\
$\delta=100$, $49^2$ stations, $32^3$ & Anderson & \multicolumn{4}{c}{not converged after 500 iterations (19.0 min)}\\
 & accelerated & 8 & 1.2 min & 24 & 3.4 min\\
\end{tabular}
\end{ruledtabular}
\end{table*}

\subsection{What this does not show, and what comes next}

Acceleration removes the error of the iteration and nothing else. The discretisation error is unchanged, including the difference of $6\times10^{-4}\,U$ in the density at $\delta=10$ discussed in Sec.~\ref{sec:rayspec}, and the runs at $\delta=40$ and 100 show how fast the iteration converges on their grid, not how accurate that grid is. All the cases have a slow lid. Because the accelerated and the unaccelerated solver share the same discretisation, their agreement verifies the acceleration and not the solution.

The aim of the present work is an accelerated solver for the full Boltzmann equation that is not restricted to slow flow in a cavity. Nothing in Eqs.~(\ref{eq:accel}) and (\ref{eq:accelupdate}) is specific to the integration along characteristics, so the correction can in principle be attached to the finite-volume solvers of the cylinder and the sphere. For the sphere a macroscopic correction already does this work, up to Mach 10 at $\Kn\simeq0.09$; the cylinder at $\Kn=0.01$, where the number of iterations is a large part of the cost, is the next case, and one in which the two corrections can be compared. Two things must change first. The linearisation about a uniform gas at rest is adequate for a slow lid but not for a fast lid or a hypersonic shock layer, where the model has to be linearised about the local state. And the low-order problem must be made cheaper as the Knudsen number falls, possibly by accelerating it in turn with macroscopic equations. These steps have not been tested.

\section{A first unsteady flow: the laminar shock tube}\label{sec:tube}

Every flow considered so far is steady. As a first step beyond that we solved the viscous shock tube of Daru and Tenaud\cite{daru2009} at the low Reynolds number, $\mathrm{Re}=50$, for which Zhang and Xu\cite{zhangxu2026} recently published gas-kinetic solutions. The flow is laminar. A closed tube of length $L$ and height $L$ holds nitrogen at rest at the temperature $T_0$, with density $120\rho_0$ for $x<L/2$ and $1.2\rho_0$ for $x>L/2$, where $\rho_0$ is a reference density and $x$ the distance from the left end. When the diaphragm is removed, a shock runs to the right, is reflected by the end wall and meets the boundary layer that has formed behind it. The Reynolds number is $\mathrm{Re}=\rho_0cL/\mu_0$, with $c$ the speed of sound and $\mu_0$ the viscosity at $T_0$; times below are in units of $L/c$. The walls are diffuse and adiabatic, and the lower half of the tube is computed. The gas is described by the kinetic model of Wu \emph{et al.}:\cite{wu2015polyatomic} elastic collisions enter through the full collision integral, evaluated by the fast spectral method, and the exchange with rotation through a relaxation term, with $\mu\propto T^{0.74}$. The grid has $350\times175$ cells and $60^3$ velocity nodes. Over the run mass is conserved to $5\times10^{-14}$ and energy to $9\times10^{-12}$.

\begin{figure*}
\widefig{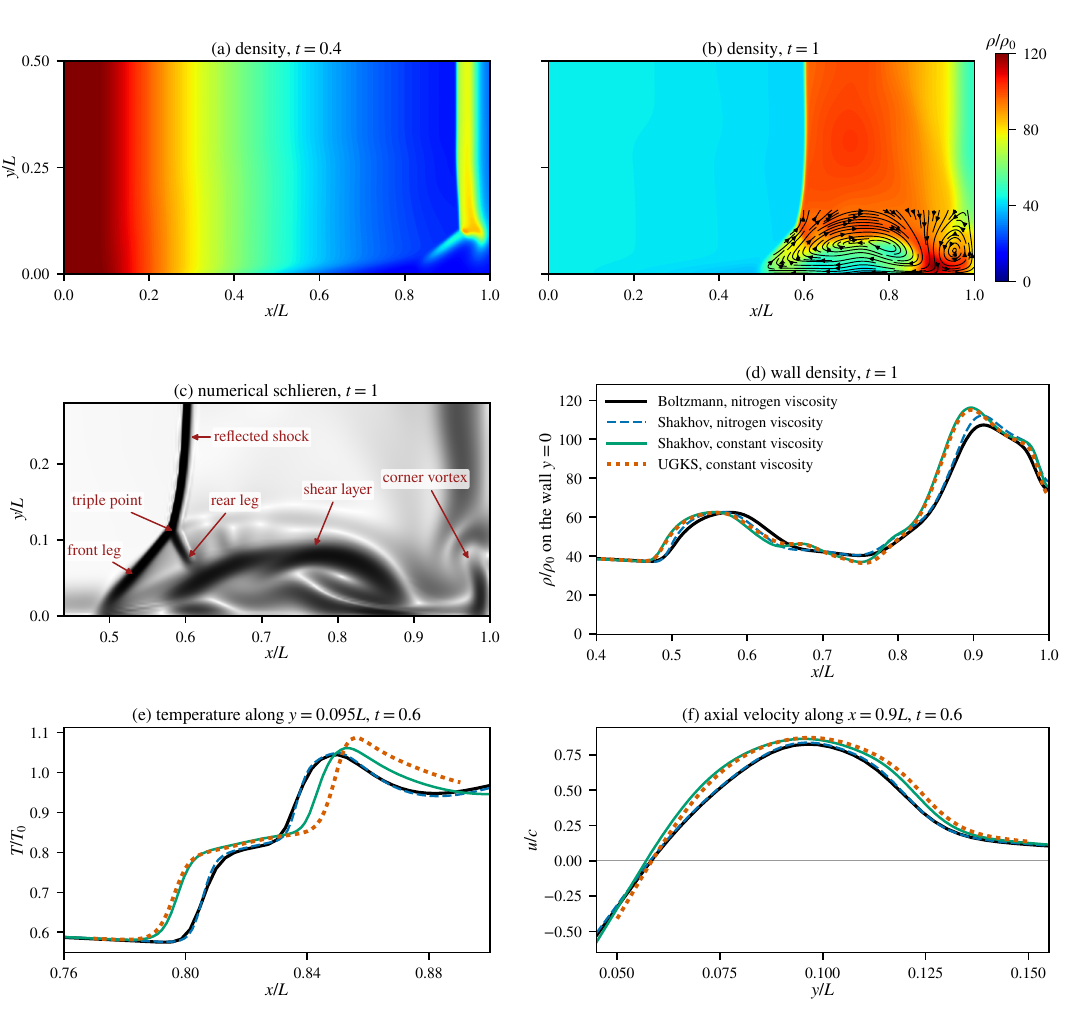}
\caption{\label{fig:tube}Laminar shock tube in nitrogen at $\mathrm{Re}=50$, computed with the full elastic collision integral and rotational relaxation; $y=0.5L$ is the line of symmetry. Density $\rho$ in units of $\rho_0$ (a) at $t=0.4$ (times are in units of $L/c$, with $c$ the speed of sound), after the reflection of the shock, and (b) at $t=1$, with streamlines drawn only in the lower corner. (c) Numerical schlieren picture of the lower right part of the tube at $t=1$: the grey level is $\exp[-L|\nabla\rho|/(9\rho)]$, dark where the density changes steeply. (d) Density on the lower wall at $t=1$, extrapolated from the first two cells: the full solution (Boltzmann); a lighter model of the same gas on $700\times350$ cells, with a Shakhov-type relaxation in place of the elastic collision integral and a corrected treatment of the walls, once with the viscosity of nitrogen and once with a constant viscosity; and the solution of Zhang and Xu\cite{zhangxu2026} by the unified gas-kinetic scheme (UGKS), with constant viscosity, read from their Fig.~12. (e) Temperature $T$ along the line $y=0.095L$ and (f) velocity $u$ in the direction of $x$ along the line $x=0.9L$, both at $t=0.6$, with the lines of (d); those of Zhang and Xu are read from their Fig.~9.}
\end{figure*}

Figure~\ref{fig:tube} shows the result. The gas in the boundary layer is too slow to pass through the reflected shock. It separates, and the shock splits into two legs that meet at a triple point: the $\lambda$-shock known from the continuum solutions [Fig.~\ref{fig:tube}(c)]. Behind it the gas along the wall flows backwards at up to the speed of sound $c$, and a second, smaller vortex forms at the end wall between $t=0.6$ and 0.8. The reflected shock runs back at $0.54c$ on average between $t=0.5$ and 1. Translation and rotation are out of equilibrium only in the shocks, by $0.10T_0$ in the main one; to the right of $x=0.65L$ their temperatures differ by less than $0.005T_0$. The structure is that found by Zhang and Xu. The densities on the wall differ by 5.4\% on average for $x>0.4L$, and our peak is lower, $107\rho_0$ against $115\rho_0$, and lies closer to the end wall. The profiles that they give for the earlier time $t=0.6$, when the shock has already split, show the same [Figs.~\ref{fig:tube}(e) and \ref{fig:tube}(f)]. Along $y=0.095L$, through the two legs of the shock, our temperature differs from theirs by 6.7\% on average. Along $x=0.9L$, behind the shock, the velocity differs by $0.07c$ on average, and its largest value is $0.83c$ against $0.87c$, at the same height.

We regard this solution as preliminary, for three reasons. The solver took the distribution as constant across the cell next to a wall, which in a separate test under similar conditions raised the wall friction by 10--34\%; wall friction and wall heat flux are therefore not quoted. The main shock is spread over about three cells, 2.3 times its thickness in a one-dimensional solution on 2800 cells, so the non-equilibrium inside it is not resolved. And there is only one two-dimensional grid with the full collision integral. The friction error acts in the same direction as a lower Reynolds number, and so does our viscosity, which grows with temperature where that of Zhang and Xu is constant. To see how much each of these matters we repeated the whole run with a lighter model, in which a Shakhov-type relaxation takes the place of the elastic collision integral. On the same cells and with the same walls it differs from the full solution at $t=1$ by 0.08\% in density and 0.06\% in temperature on average. In this model the corrected treatment of the walls changes the density by 0.63\% on average, and halving the size of the cells changes it by a further 0.35\%; the peak on the wall rises from $108\rho_0$ to $112\rho_0$, but the mean difference from Zhang and Xu stays near 5\%. With their constant viscosity it falls to 1.8\%, and the peak, $116\rho_0$, lies where theirs does, at $x=0.90L$ [Fig.~\ref{fig:tube}(d)]. In the profiles at $t=0.6$ the differences fall in the same way, from 6.7 to 2.4\% in temperature and from $0.07c$ to $0.03c$ in velocity. Most of the difference is thus due to the different viscosity laws, as far as the lighter model can tell. The time step adds a smaller error: in a smaller tube ($\mathrm{Re}=12.5$, $80\times40$ cells, up to $t=0.3$), with about the same ratio of time step to collision time, halving it changes the density by 0.03\%, the temperature by 0.05\% and the shear stress by 0.7\% on average.\cite{boltzmannsi} The full solution has not been repeated with the corrected walls, and there is no DSMC solution of this case to compare with yet.

The cost is of another order than that of the steady flows of Tables~\ref{tab:cost}--\ref{tab:costint}. The run took 21\,202 time steps and 68 h on 16 NVIDIA GH200 processors, about 1090 GPU-hours, with 847 GB of memory in all, or 53 GB on each processor. An unsteady flow needs the collision integral at every time step, and the synthetic acceleration of Sec.~\ref{sec:accel}, which shortens the way to a steady state, does not help. What helps is to compute less. A new version of the solver stores only the nodes with $v_z>0$ inside a sphere in velocity space, about one tenth of the cube, and uses half of the quadrature directions. In timing tests it needs 0.83 ms of processor time per cell and step. The version used for the run needed 2.27 ms in such tests and 3.0 ms in the run itself, where the exchange of data among the sixteen processors took longer. For the 61\,250 cells and the 21\,202 steps of the run, 0.83 ms amounts to about 300 GPU-hours. The first 12\,183 of these steps, up to $t=0.47$, were taken with two thirds of the later time step. With the later step throughout, about 17\,100 steps suffice and the estimate is 240 GPU-hours; with a step twice as large it is 120. These are estimates from short runs, not a completed solution, and the doubled time step changes the shear stress by 1--2\% and the transverse velocity by 1--4\% in a smaller test. Even so, a time-accurate Boltzmann solution in two dimensions remains one to two orders of magnitude dearer than a steady one.

\section{Open challenges and outlook}\label{sec:open}

We close with the problems that seem to us most worth the community's effort, in rough order of how soon they could be solved, and with two directions in which the methods can grow: towards arbitrary geometries and beyond rarefied gases.

\emph{Error estimates as standard practice.} Every deterministic result should be accompanied by the separate effect of refining the spatial mesh, the velocity grid and the collision quadrature, as computational fluid dynamics has long required of itself.\cite{roache1997,oberkampf2002} The thermal-creep example shows why a single-resolution comparison with DSMC is not evidence, and the first sphere results at Mach 10 show that the agreement of two methods is not an error estimate either. Journals and referees can bring this about at no cost.

\emph{Open reference solutions with fourth-order moments.} The hard-sphere normal shock is now known to about one percent in its fourth-order moments and to better than that in the lower ones. The cylinder at $\Kn\ge0.05$ is close, and the cubic cavity is a first entry in three dimensions, with moments up to the heat flux. Published fields, with the distribution function at stated points, let a new solver or closure be tested in an afternoon; overlaid curves in a figure do not. Reference data for a realistic potential are the obvious next entry.

\emph{The near-continuum regime.} The cylinder at $\Kn=0.01$ shows a first-order discretisation losing accuracy where DSMC is also most expensive. For the sphere at $\Kn\simeq0.09$ second-order transport and a synthetic iteration have removed the same difficulty (Sec.~\ref{sec:sphere}), and with the same means the subsonic flow over the backward-facing step at $\Kn=0.01$ converged in 58 iterations to a mass flow that halving the number of cells changes by 0.1\% (Sec.~\ref{sec:models}). The next factor of ten, with cells much longer than the mean free path, is open; the tail of the bow shock behind the sphere already shows the error to expect. Asymptotic-preserving and synthetic-acceleration schemes,\cite{xu2010,su2020gsis,su2021,zhu2016} some of which now exist for the full collision integral, at low speed\cite{zhang2026} or with two velocity components,\cite{boscheri2021} should be carried into that regime with the full collision integral at hypersonic conditions; Sec.~\ref{sec:accel} is a first step for the integration along characteristics, at low speed only.

\emph{Cost reported at stated accuracy.} Except for the cubic cavity (Table~\ref{tab:cubecost}), Sec.~\ref{sec:cost} could record times but not compare them, because no other pair of deterministic and DSMC solutions here was compared at equal, verified accuracy; the sphere, where both ran on the same types of processor and the loads agree to a few tenths of a percent, comes closest. A cost comparison at equal error in a fourth-order moment, for one hypersonic and one low-speed case, would be more useful than any number of speed-up claims. Memory deserves the same care: it should be reported as the number of copies of $f$ that a solver holds, which for our channel solver fell from about twelve to about three with no change in the solution. Others have just gone further with model equations. For the linearised Shakhov equation in long channels, Yin and Su\cite{yinsu2026} write the distribution as a short sum of products of functions of fewer variables; this takes on average less than 1\% of the memory of the full solution, and the accuracy falls when fewer products are kept. For the Shakhov model in three dimensions, Zhuang \emph{et al.}\cite{zhuang2026} divide the velocity space among the processors as well as the flow field and treat it in blocks; they advanced $1.3\times10^{11}$ unknowns around a capsule at Mach 8 on 4096 processors, over a finite time and not to a steady state. The full collision integral couples all the velocities at a point of space, so neither way can be taken over as it stands, but both address the constraint that we met.

\emph{Velocity-space economy at high Mach number.} Uniform grids of several hundred nodes per direction are a stopgap. Local refinement,\cite{baranger2014,arslanbekov2013} shock-fitted or moving velocity grids,\cite{chen2012} and tensor or low-rank compression\cite{boelens2020,chikitkin2021,yinsu2026} need to be shown to work with the full integral without loss of conservation.

\emph{Discontinuities.} The jumps of $f$ at convex bodies and corners limit every velocity-grid method to first order near walls. Characteristics-based discretisations remove the limit in the square cavity and in the cube. In external flow the jump has been followed for the slow flow past a sphere, with the linearised collision operator,\cite{takata1993} and for the supersonic flow past a flat plate, with a relaxation model.\cite{aoki1997} For hypersonic flow with the full collision integral, where the wall-emitted and free-stream populations are separated by exactly such a jump on the tangent cone, we know of no such solution. For the sphere we used the integration along characteristics only to check converged loads, and the excess density in its wake at $\delta=0.1$ is the kind of error it would remove.

\emph{Unsteady flow.} All results here are steady, except the shock tube of Sec.~\ref{sec:tube}. Rarefied shock layers fluctuate, and DSMC studies of their low-frequency dynamics must separate physical unsteadiness from sampling noise. A time-accurate deterministic solution would settle whether the mean field itself is unsteady; the thermal fluctuations around it (Sec.~\ref{sec:nparticle}) lie outside the Boltzmann equation and remain the province of particle methods.

\emph{The limits of the Boltzmann equation itself.} A noise-free solution of the Boltzmann equation also makes it possible to ask where that equation ceases to be the right description. Three kinds of flow are candidates: non-equilibrium layers at walls in micro- and nanoscale gas flows, where the conditions of the Boltzmann--Grad limit may not hold; fast unsteady flows; and flows governed by correlations and fluctuations, which are also more likely to matter near boundaries. Solving the same problem with a deterministic solver and with an $N$-particle method, each with its error stated, would show where the two descriptions part.

\emph{Closures informed by the distribution.} The failure of gradient closures in the shock and in the bow-shock band has an identified cause, a population of molecules from elsewhere. Closures that carry information about that population, such as multi-modal or kinetic-precursor closures\cite{roohi_r13,levermore1996,mcdonald2013} and hybrid moment--kinetic schemes, can now be designed and tested against exact balances rather than against profiles.

\emph{Diatomic gases.} State-resolved deterministic solutions of nitrogen shocks over a range of Mach numbers, compared with trajectory-based DSMC and with experiment, would do for rotational non-equilibrium what the hard-sphere shock has done for translational; the single Mach 7 solution of Sec.~\ref{sec:real} shows that it is possible and what it costs.

\emph{Arbitrary geometries.} Neither collision operator knows the shape of a body, because it acts at one point of space at a time. The geometry enters only through the transport step and the wall condition, and for these the methods of computational fluid dynamics on unstructured meshes are at hand; others have used them with the full collision integral.\cite{jaiswal2019dgfs,boscheri2021,jaiswal2022} Our own way is boltzmannFoam\cite{boltzmannfoam} (Sec.~\ref{sec:real}), in which one mesh can serve both a deterministic and a DSMC solution, so that the comparison made in this article for a few simple shapes could be made for others. RaySpec has been carried from the corners of the square cavity to the edges of the cube (Sec.~\ref{sec:real}); a smooth convex body has the directions that graze its surface, and the velocity nodes would be built from those. What stands in the way is cost in three dimensions, and accuracy at sharp edges and in long wakes, not the methods as such.

\emph{Beyond rarefied gases.} The Boltzmann equation is not confined to rarefied flow. It describes a dilute gas at any Knudsen number, and air at atmospheric pressure is dilute in this sense;\cite{bird1994} when the Knudsen number is small, the Navier--Stokes--Fourier equations follow from it.\cite{chapman1970,sone2007} What has kept its deterministic solution within rarefied gas dynamics is cost. Kinetic schemes built on relaxation models already cross into the continuum regime,\cite{xu2010,zhu2019,liu2020} and with the full collision integral Aristov \emph{et al.} obtained the longitudinal vortices of an unstable supersonic jet on cells larger than the mean free path.\cite{aristov2007} As the cost falls, we expect the full equation to be solved beside the Navier--Stokes equations and their direct numerical simulation, as a second description of the same flow and not as a substitute. It would be of most use where a continuum description holds in most of the field and fails in a part that matters: in shock waves and their interaction with boundary layers, at leading edges and in strong expansions. There a single equation covers the whole field, the collision kernel and the scattering at the wall take the place of constitutive laws and slip conditions, and no interface has to be placed between two models.

The shock tube of Sec.~\ref{sec:tube} is a first step in this direction. It is a test case of Navier--Stokes solvers,\cite{daru2009} and at $\mathrm{Re}=50$ the mean free path of the gas at rest is about $0.025L$ in the low-pressure half and a hundred times smaller in the other. It also shows how far there is to go: one laminar flow in two dimensions took about 1090 GPU-hours, and its main shock is not resolved. Flows at the Reynolds numbers of engineering will need transport schemes whose cells are not tied to the mean free path,\cite{liu2016,boscheri2021} and every economy in velocity space named above. For turbulence there is a further limit: the thermal fluctuations that particle simulations have shown to matter at its smallest scales in a gas\cite{mcmullen2022} are contained neither in the Navier--Stokes nor in the Boltzmann equation (Sec.~\ref{sec:nparticle}). We offer this as a prospect, not as a result.

\emph{A division of labour.} Deterministic solvers will not displace DSMC for reacting three-dimensional entry flows in the foreseeable future, and should not be advertised as if they might. Their place is as the instrument of reference and of mechanism: free of noise where DSMC is noisy, checked by DSMC where their own errors are silent.

\section{Conclusions}\label{sec:concl}

Flows past bodies have been computed from the Boltzmann equation with its full collision integral since the 1970s, at a cost that kept such solutions rare. They have now come within reach of a single graphics processor, hypersonic ones included, and can be compared with DSMC moment by moment. For hard spheres the normal-shock structure is established to better than one percent in the heat flux, and to between one and two percent in the third- and fourth-order moments, from Mach 3 to the infinite-Mach limit, by up to three deterministic solvers, built on two independent evaluations of the collision integral, and by DSMC. For argon at Mach 10 the loads on a cylinder agree with DSMC to a few tenths of a percent in the transition regime, and for a sphere the drag agrees to 0.15\% and the heat transfer to 0.4\% in all fifteen cases, from Mach 1 to 10 and from $\Kn\simeq9$ to 0.09. In the internal flows, the two faster lids of the square cavity and the cubic cavity agree with DSMC to within $6\times10^{-4}$ of the lid speed, in root mean square, in all moments up to the heat flux, and the mass flow driven by thermal creep agrees to within one percent; over the backward-facing step at $\Kn=0.01$ the mass flow differs by 1.9\%, an offset that is not yet explained.

The value of these solutions lies less in the agreement than in what the noise-free distribution reveals. Where Fourier's law fails, in a strong shock, in a hypersonic bow-shock layer and in a rarefied cavity, the balance of the heat-flux equation can be closed term by term, and closures and relaxation models that reproduce the loads can fail on it, by tens of percent or in sign. Over the step, close to the continuum limit, the Shakhov model still gives the mass flow to 0.5\% but misses the axial heat flux by 12\%. How far a solution can serve as a reference depends on the quantity, and on separate tests of each method: at $\delta=10$ our first solutions gave the drag of the sphere to 0.7\% but a heat transfer 3--9\% too high, because of errors in our own solver that the drag did not reveal; once these were removed, the solutions exposed errors of up to 1.7\% in our first DSMC runs.

These results rest on decades of work by others: on the collision integral, on the discontinuities of $f$, on the acceleration of iterative solutions and on DSMC itself. What has been added is an extension of the existing algorithms to stronger shocks, to hypersonic flow past bodies with the errors examined separately, and to flows closer to the continuum, over a step and in a shock tube; a gain in speed and in memory; and one new algorithm, RaySpec, in two and three dimensions. None of this is tied in principle to the geometries treated here or to rarefied flow. Arbitrary geometries, the purpose of boltzmannFoam, are a matter of the transport step and of cost. And since a gas that is not rarefied obeys the same equation as long as it is dilute, the Boltzmann equation may in time be solved beside the Navier--Stokes equations and direct numerical simulation; the laminar shock tube is a first, and costly, example.

The limits are equally clear. The steady solutions for monatomic gases for which a time was recorded cost minutes to hours, and those of the discontinuous Galerkin solver up to two days, on a single graphics processor or, in three dimensions, on a few CPU cores. The price is memory, which rather than time is the constraint: the finite-volume solutions took 31 to 107 GB for the cylinder and 23 to 98 GB for the sphere, where the particles and cells of DSMC took at most 11 and 2 GB, and up to 187 GB for the square cavity. The accuracy reported here has so far been shown only for monatomic gases, in one and two space dimensions and, in three, for one subsonic flow in a cube; our three-dimensional hypersonic solutions are of lower resolution so far, and no refinement study of them has been made. The growth of the number of iterations towards the continuum limit can be largely removed by a synthetic correction, without changing the equation that is solved: with macroscopic equations for a sphere up to Mach 10 at $\Kn\simeq0.09$ and for a subsonic flow over a step at $\Kn=0.01$, and with a linear kinetic model in a slow cavity flow; whether the latter carries over to hypersonic flow is not yet known. In hypersonic flow closer to the continuum limit, as past the cylinder at $\Kn=0.01$, first-order transport still loses accuracy, and no solution of higher order has yet been refined. A deterministic result can agree with DSMC through cancelling errors, and only a separate estimate of each error distinguishes that from accuracy. And the gases solved are monatomic, with simple kernels, apart from one shock in nitrogen with rotational levels and one shock tube in nitrogen with a relaxation model for the rotation; the latter, the only unsteady flow, took about 1090 GPU-hours. Realistic potentials are within reach; internal energy is the next real step, and an expensive one; chemistry remains the province of particle methods. The two approaches are complementary in more than cost: a deterministic solver gives the mean field of the Boltzmann equation and nothing else, while DSMC realises an $N$-particle model that contains that equation as a limit together with the fluctuations and correlations around it. The appropriate ambition for deterministic Boltzmann solvers is not to replace DSMC but to make its results, and those of every model built on them, testable.

\begin{acknowledgments}
The primary computational resources for this work were provided by the University of Massachusetts Amherst's partnership with the Unity Research Computing Platform, a multi-institutional cluster led by the University of Massachusetts and the University of Rhode Island.

E.R. acknowledges the Artificial Intelligence (AI) Computing Resource (AICR) of the Massachusetts Green High Performance Computing Center (MGHPCC), with support from the Commonwealth of Massachusetts and the AICR participating institutions, for providing AI and high-performance computing resources used in the results reported in this publication.

E.R. thanks Dr Georgia Stuart (Unity Research Computing, University of Massachusetts Amherst) for help in setting up access to the Unity cluster and to the AICR system; this support was essential to the present work.

E.R. acknowledges the National Artificial Intelligence Research Resource (NAIRR) Pilot and the Texas Advanced Computing Center (TACC) at The University of Texas at Austin for providing computational resources on the Vista system (allocation NAIRR260731) that have contributed to the research results reported in this paper.

E.R. also acknowledges the Accelerate allocation MCH260238, ``Physics-informed neural network solvers for the Boltzmann equation in hypersonic rarefied flows,'' awarded on 18 December 2026 by the Advanced Cyberinfrastructure Coordination Ecosystem: Services \& Support (ACCESS) program, which is supported by U.S. National Science Foundation grants Nos. 2138259, 2138286, 2138307, 2137603 and 2138296.

E.R. thanks OpenAI for sponsoring three ChatGPT Pro seats for the research group at the University of Massachusetts Amherst for 12 months from 22 December 2026, through the ChatGPT for Academic Researchers program.

S.K.S. was partially supported by the Centre of Excellence in Informatics and Information and Communication Technologies established under Grant No. BG16RFPR002-1.014-0018-C01, financed by the Research, Innovation and Digitalization for Smart Transformation Programme 2021--2027 and co-financed by the European Union.

\emph{Use of artificial intelligence.} The AI assistant Claude (Anthropic; models Claude Fable~5.2 and Claude Opus~5.6, \url{https://claude.ai}, December 2026) assisted with developing and running, through AI agents, the large set of simulations on GPU clusters reported in this work. Claude also helped in developing Python post-processing codes, preparing the figures to the standard that the authors defined, and drafting and editing the text. Figure~\ref{fig:methods} was drawn with OpenAI Codex, and OpenAI ChatGPT was used to review a draft of the manuscript. The authors designed the algorithms, checked all the developed codes and their validation as well as all the results, figures and the text in several rounds, and take full responsibility for the content of the paper.
\end{acknowledgments}

\section*{Author Declarations}
\subsection*{Conflict of Interest}
The authors have no conflicts to disclose.

\subsection*{Author Contributions}
\textbf{Ehsan Roohi:} Conceptualization; Methodology; Software; Investigation; Visualization; Writing -- original draft. \textbf{Stefan K. Stefanov:} Methodology (DSMC theory and collision schemes); Writing -- review \& editing.

\section*{Data Availability}
The data that support the findings of this study are openly available at the site of the Boltzmann Super Intelligence (Boltzmann-SI) initiative of the University of Massachusetts Amherst, \url{https://ehsan-roohi.github.io/Boltzmann-SI/} (Ref.~\onlinecite{boltzmannsi}), which holds the fields, profiles and distribution functions behind every figure of this article. Those of the square cavity are at \url{https://ehsan-roohi.github.io/Boltzmann-SI/benchmark/cavity-v1/} and are archived in Zenodo, \url{https://doi.org/10.5281/zenodo.25310432} (Ref.~\onlinecite{cavitybench}), and those of the cubic cavity, with the DSMC data, are at \url{https://ehsan-roohi.github.io/Boltzmann-SI/benchmark/cube/}. The solver boltzmannFoam and its results are available at \url{https://github.com/Ehsan-Roohi/boltzmannFoam} (Ref.~\onlinecite{boltzmannfoam}). Two solutions for the cylinder that are quoted in the text but shown in no figure, that of the projection method at $\Kn=0.01$ and that of the discontinuous Galerkin method at $\Kn=0.1$, and the scripts that produce the figures from those files are available from the corresponding author upon reasonable request.

\appendix
\section{Algorithms of the methods}\label{app:alg}

\begin{figure*}
\widefig{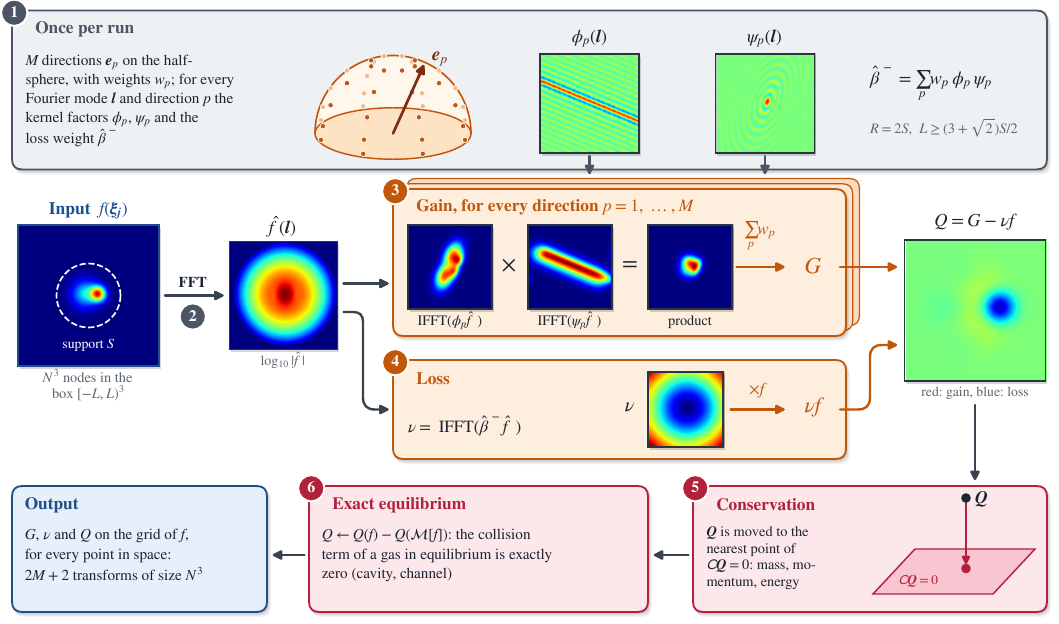}
\caption{\label{fig:algfsm}Algorithm~\ref{alg:fsm}: fast spectral evaluation of the collision integral at one point of space. The maps are slices of an evaluation for hard spheres on $48^3$ nodes with 40 directions, where $f$ is the sum of the two Maxwellians of a Mach 3 shock. Step 1 shows the directions and, for one of them, the kernel factors in a plane of Fourier modes; step 3, for one direction, the two inverse transforms and their product. In the result $Q$, collisions remove molecules from the cold stream (blue) and return them at the velocities between the two streams.}
\end{figure*}

\begin{figure*}
\widefig{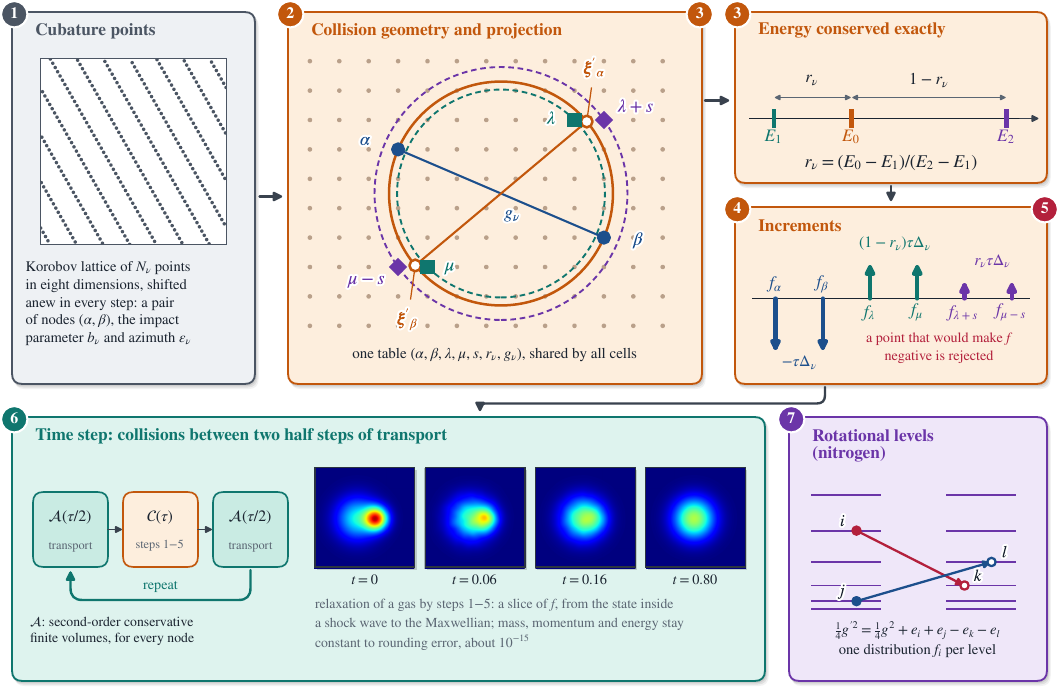}
\caption{\label{fig:algproj}Algorithm~\ref{alg:proj}: conservative projection. A lattice point selects the nodes $\alpha$, $\beta$ and a deflection. The post-collision velocities (open circles) lie on the collision sphere but not on nodes, and each is shared between two nodes with the weight $r_\nu$, so that energy is conserved. The maps show steps 1--5 at work in a uniform gas of hard spheres that starts from the two Maxwellians of a Mach 3 shock, with 7208 velocity nodes and about $10^5$ lattice points per step; time is in units of $1/(n_1\sigma\sqrt{RT_1})$, with $\sigma$ the total cross-section and $n_1$, $T_1$ the density and temperature ahead of the shock.}
\end{figure*}

\begin{figure*}
\widefig{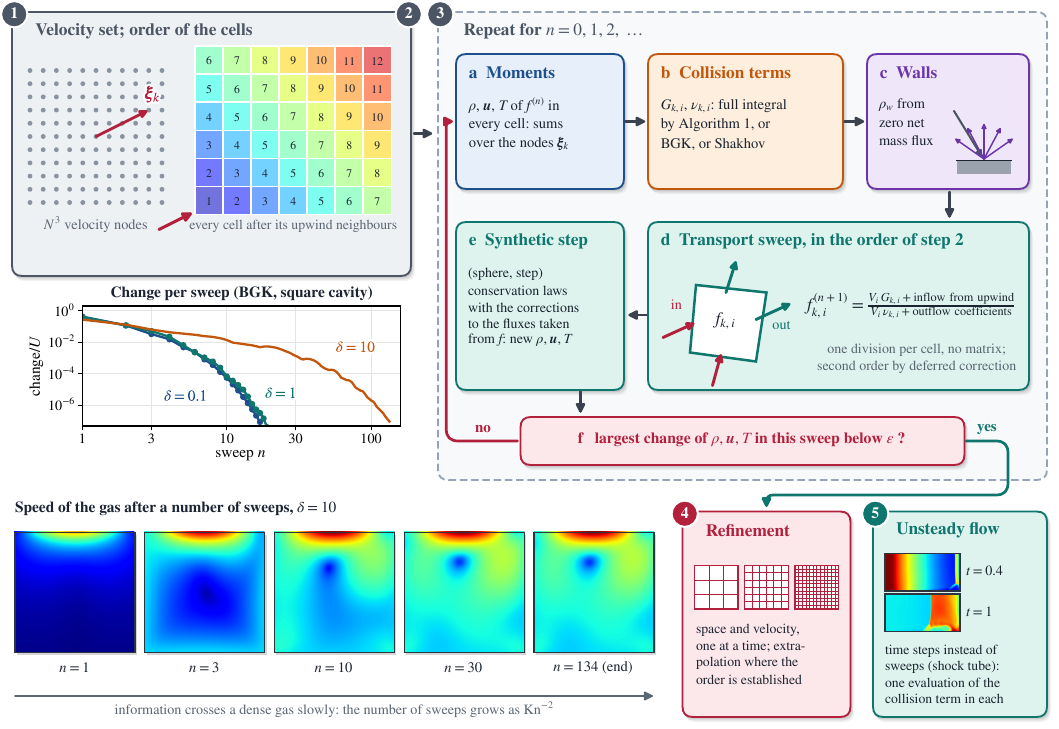}
\caption{\label{fig:algdvm}Algorithm~\ref{alg:dvm}: discrete-velocity finite-volume solver. The numbers in the cells give the order of the sweep for the velocity node shown. The graph and the maps of the speed are from a run of the algorithm without the synthetic step for the square cavity of Sec.~\ref{sec:cavity}, with the BGK model on $32^2$ cells and lid speed $0.1\sqrt{RT_0}$: the iteration converges in 17, 19 and 134 sweeps at $\delta=0.1$, 1 and 10. The two maps in step 5 are the densities of Fig.~\ref{fig:tube}.}
\end{figure*}

\begin{figure*}
\widefig{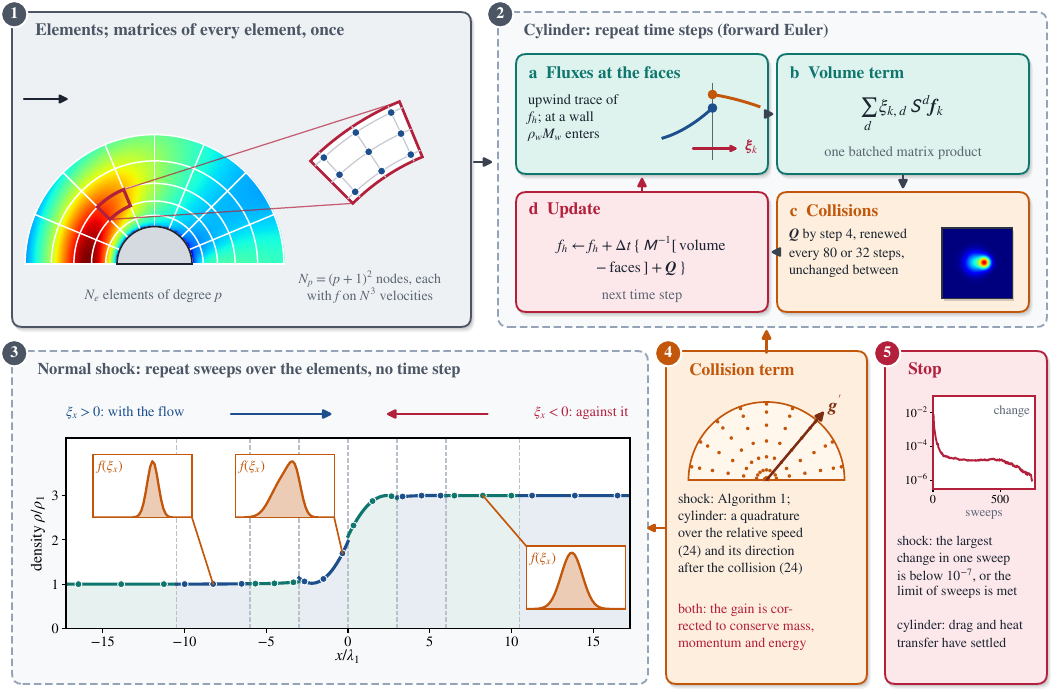}
\caption{\label{fig:algdgfs}Algorithm~\ref{alg:dgfs}: discontinuous Galerkin fast spectral method, as run for the cylinder (step 2) and for the normal shock (step 3). Step 1 shows elements round a cylinder, fewer than were used, on the temperature field of Fig.~\ref{fig:cyl}, and the nodes of one element. The graph in step 3 is a run of that step in one dimension for a Mach 3 shock, with the BGK model in place of step 4 and without a separate beam, on ten elements of degree 2 (the two outermost lie outside the graph) with 56 velocity nodes, far fewer than in Sec.~\ref{sec:shock}: the density is a polynomial in each element, with small jumps at the faces, and the insets show the velocity distribution at three nodes. In step 4, $\bm g'$ is the relative velocity of two molecules after their collision. The graph in step 5 gives the largest change of the density in one iteration of the run of step 3, divided by the rise of the density; this run was stopped at $10^{-6}$.}
\end{figure*}

\begin{figure*}
\widefig{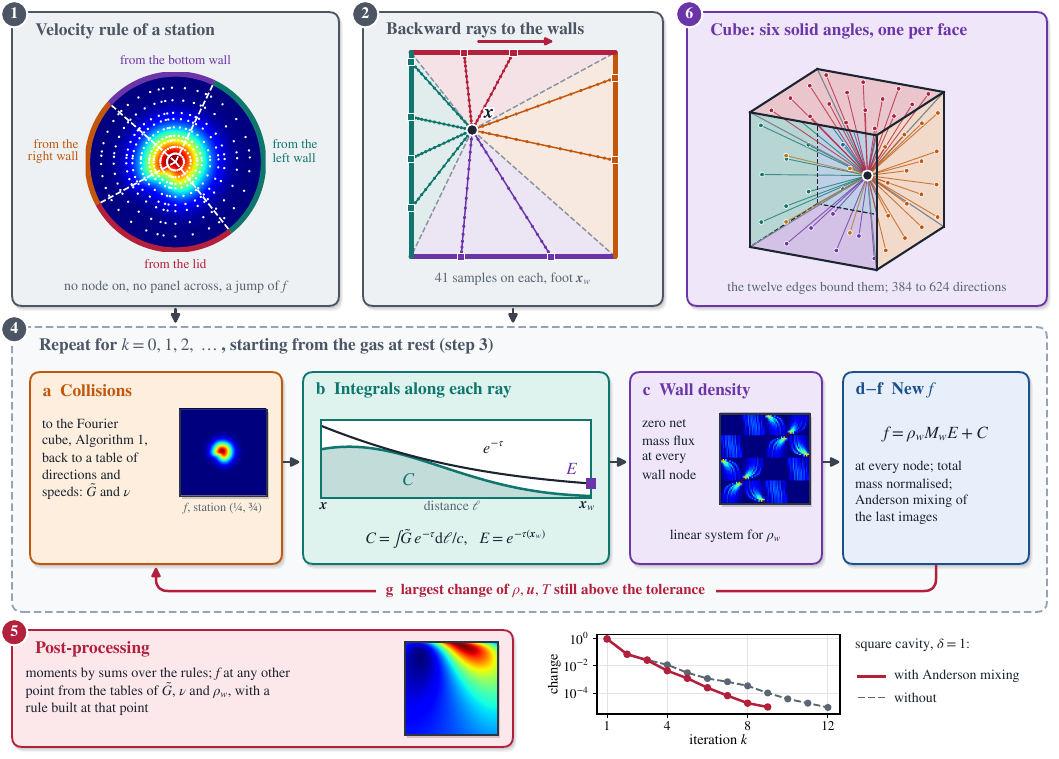}
\caption{\label{fig:algray}Algorithm~\ref{alg:ray}: integration along characteristics, RaySpec. Step 1 shows $f$ at the station $(0.30,0.62)L$ of the square cavity in the plane of the velocities $(\xi_x,\xi_y)$, with some of the nodes; the coloured arcs tell from which wall the molecules come, and $f$ jumps across the dashed lines, the directions of the corners. Step 2 shows backward rays from the same station, step 4(a) $f$ at the station $(\frac14,\frac34)L$ and step 4(c) the matrix of the system for the wall density, in blocks for the four walls. The history of the largest change is from a run on $16^2$ cells at $\delta=1$ and lid Mach number 0.55. Step 6 shows some directions towards each of the six faces of the cube, in the colour of the face.}
\end{figure*}

\begin{figure*}
\widefig{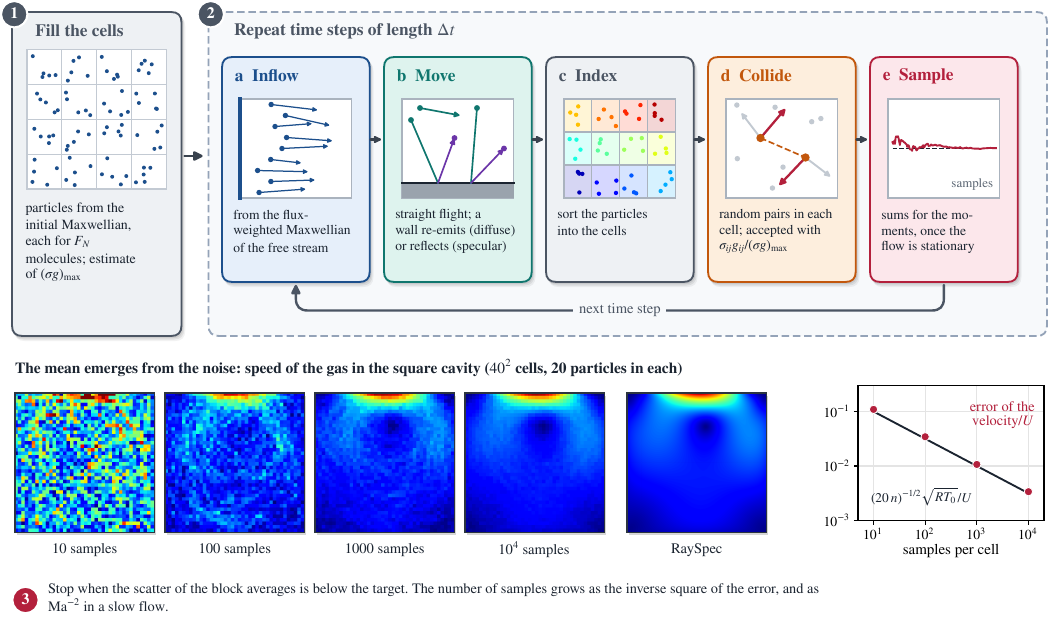}
\caption{\label{fig:algdsmc}Algorithm~\ref{alg:dsmc}: direct simulation Monte Carlo. The maps show the speed of the gas in the square cavity at $\delta=1$ and lid Mach number 0.55, as sampled in one run on $40^2$ cells with 20 particles per cell, after 10 to $10^4$ samples, and the RaySpec solution of Sec.~\ref{sec:cavity}. The graph gives the root-mean-square difference of the velocity from that solution against the number of samples $n$ (symbols) and the error expected for independent samples (line).}
\end{figure*}

\begin{figure*}
\widefig{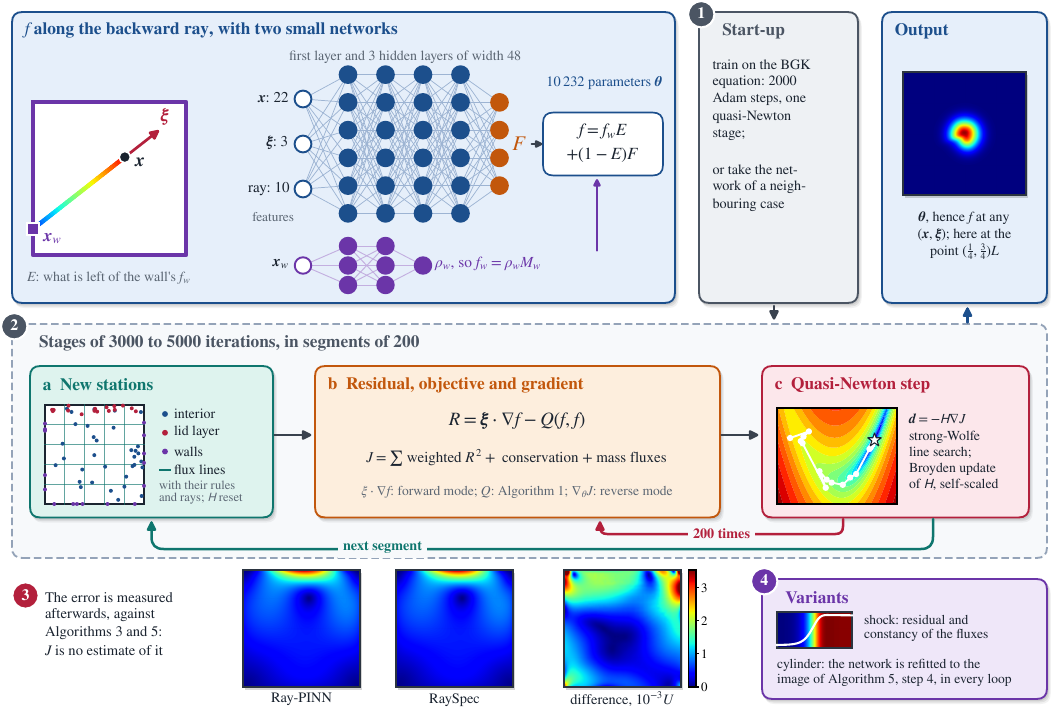}
\caption{\label{fig:algpinn}Algorithm~\ref{alg:pinn}: the neural solver Ray-PINN. Top: the representation of $f$ along the backward ray from $\bm x$ to the point $\bm x_w$ on a wall, with its two networks; 22, 3 and 10 are the numbers of input features that describe the position, the velocity and the ray. The map in step 2(c) shows the quasi-Newton iteration at work on a test function of two variables. Step 3 compares the speed of the gas in the square cavity at $\delta=1$ and lid Mach number 0.55 with that from RaySpec; the third map is the magnitude of the difference of the two velocities.\cite{cavitybench}}
\end{figure*}

This appendix states, step by step, the algorithm of every method used for the results of this article, in the form in which it was run. The notation is common: $\bm\xi_k$, $w_k$ ($k=1,\dots,N_v$) are the velocity nodes (written $\bv_k$ in the main text) and weights, $N$ the number of nodes per direction of a velocity cube, $N_x$ the number of spatial cells or stations, and the collision term is written $Q(f,f)=G-\nu f$, with $G$ the gain and $\nu$ the collision frequency. Algorithms~\ref{alg:fsm} and \ref{alg:proj} evaluate the collision integral; Algorithms~\ref{alg:dvm}--\ref{alg:ray} are the transport schemes that call them (for the cylinder, Algorithm~\ref{alg:dgfs} uses another form of the spectral evaluation); Algorithm~\ref{alg:dsmc} is the stochastic reference and Algorithm~\ref{alg:pinn} the neural solver. Each has a figure (Figs.~\ref{fig:algfsm}--\ref{fig:algpinn}) in which the numbered discs are the steps, a dashed frame encloses the loop, and the colours of the boxes tell the kind of step: blue for input and output, grey for work done once, orange for collisions, green for transport, purple for walls and special cases, and red for corrections, updates and tests. The maps, and the graphs with scales on their axes, are computed, not sketched. They come from the solutions of this article or from small runs of the same algorithm made for the purpose, whose settings are given in the captions.

\sloppy

\begin{algo}{Fast spectral evaluation of the collision integral\cite{pareschi2000,mouhot2006,wu2013,gamba2009,filbet2015} (Fig.~\ref{fig:algfsm})}{alg:fsm}
\algio{Input}{$f(\bm\xi_{\bm j})$ at one point of space on a uniform grid of $N^3$ nodes in the periodic box $[-L,L)^3$; the support radius $S$ of $f$; $M$ quadrature directions.}
\algio{Output}{$G$, $\nu$ and $Q=G-\nu f$ on the same grid.}
\begin{enumerate}
\item \emph{Once per run.} Set the truncation radius $R=2S$ and the half-width $L\ge(3+\sqrt2)S/2$ of the box, so that the truncated operator does not alias. Choose $M$ unit vectors $\bm e_p$ on the half-sphere, at Gauss--Legendre nodes in the polar cosine and at equal intervals in the azimuth, with weights $w_p$. For every Fourier mode $\bm l$ store the kernel factors $\phi_p(\bm l)=\phi_R(\bm l\cdot\bm e_p)$ and $\psi_p(\bm l)=\psi_R(|\bm l\times\bm e_p|)$ of Eq.~(\ref{eq:fsmphi}) (for variable hard spheres with a modified radial weight in $\phi_R$), and the loss weight $\hat\beta^-(\bm l)=\sum_pw_p\,\phi_p(\bm l)\,\psi_p(\bm l)$.
\item Fourier coefficients: $\hat f=\mathrm{FFT}(f)$, where FFT and IFFT denote the fast Fourier transform and its inverse.
\item Gain: $G=\sum_pw_p\,\mathrm{IFFT}(\phi_p\hat f)\;\mathrm{IFFT}(\psi_p\hat f)$; each direction costs two inverse transforms, the convolution over mode pairs having become a pointwise product. Where $f$ is even in $v_z$, two directions that mirror each other give mirrored products, and one of the two suffices.
\item Loss: $\nu=\mathrm{IFFT}(\hat\beta^-\hat f)$, and $Q=G-\nu f$.
\item \emph{Conservation.} Steps 1--4 conserve mass, but momentum and energy only approximately. Correct $\bm Q$ so that $\mathsf C\bm Q=0$ at every point, with $\mathsf C=[w_k(1,\bm\xi_k,|\bm\xi_k|^2)]$, either by the least-squares projection $\bm Q\leftarrow\bm Q-\mathsf W\mathsf C^{T}(\mathsf C\mathsf W\mathsf C^{T})^{-1}\mathsf C\bm Q$, with $\mathsf W$ the identity (channel, shock tube), the local loss $\nu|f|$ (step) or the gain in the gas at rest (cube), or by multiplying $G$ by a polynomial in $\bm\xi_k$ whose coefficients are fitted to the same conditions (normal shock, cylinder, sphere).
\item \emph{Equilibrium as an exact zero}: the well-balanced form $Q\leftarrow Q(f)-Q(\mathcal M[f])$, with $\mathcal M[f]$ the local Maxwellian sampled on the grid, at twice the cost (square cavity, channel); in the cube the Maxwellian at rest with the local density and the temperature of the walls takes its place, at no extra cost. Steps 5 and 6 are independent. Step 6 alone does not conserve momentum and energy when $f$ is not a Maxwellian, and step 5 alone does not make $Q$ vanish at the discrete Maxwellian, although it is then as small as the discretisation error. The solvers of the channel and of the cube apply both; for those of the square cavity, which apply step 6 only, conservation has to be checked on the solution (Sec.~\ref{sec:rayspec}).
\end{enumerate}
\algio{Cost}{$2M+2$ transforms of size $N^3$ per point, each of the order of $N^3\log N$ operations, hence $O(MN^3\log N)$; memory $O(N^3)$ per point plus $O(MN^3)$ for the factors. The box must contain $f$: if $f$ is not negligible outside the ball of radius $S$ the operator aliases.}
\end{algo}

\begin{algo}{Conservative projection evaluation of the collision integral (one collision step of length $\tau$)\cite{tcheremissine1998,tcheremissine2006,dodulad2013,tcheremissine2012} (Fig.~\ref{fig:algproj})}{alg:proj}
\algio{Input}{$f$ in every cell on a uniform velocity grid of $N_v$ nodes (spacing $\Delta\xi$) inside a sphere; the scattering law of the molecular model; an integration lattice of $N_\nu$ points in eight dimensions.}
\algio{Output}{$f$ after the collision step, with mass, momentum and energy unchanged in every cell to rounding error.}
\begin{enumerate}
\item \emph{Cubature points.} Form a Korobov lattice with a new random shift. For each point $\nu$, six coordinates select a pair of nodes $(\bm\xi_\alpha,\bm\xi_\beta)$ and two the impact parameter $b_\nu$ and azimuth $\varepsilon_\nu$.
\item \emph{Collision geometry}, once per step for all cells: the relative speed $g_\nu=|\bm\xi_\alpha-\bm\xi_\beta|$; post-collision velocities $\bm\xi'_\alpha,\bm\xi'_\beta$ from the deflection angle of the potential at $(b_\nu,g_\nu)$; points whose post-collision velocities leave the velocity domain are discarded.
\item \emph{Projection.} Let $\lambda$ be the node nearest to $\bm\xi'_\alpha$ and $\mu=\alpha+\beta-\lambda$ its partner (momentum conserved), and $\lambda+s$, $\mu-s$ a second such pair, displaced by $s$ to a neighbouring vertex. With $E_0=\xi'^2_\alpha+\xi'^2_\beta$, $E_1=\xi_\lambda^2+\xi_\mu^2$ and $E_2=\xi_{\lambda+s}^2+\xi_{\mu-s}^2$, the weight $r_\nu=(E_0-E_1)/(E_2-E_1)$ conserves energy exactly. Store $(\alpha,\beta,\lambda,\mu,s,r_\nu,g_\nu)$ in one table shared by all cells.
\item \emph{For each cell and each point:} form the inverse product by power interpolation, $(f_\lambda f_\mu)^{1-r_\nu}\allowbreak(f_{\lambda+s}f_{\mu-s})^{r_\nu}$, so that a discrete Maxwellian is a fixed point; form the increment $\Delta_\nu$ from the difference between this product and $f_\alpha f_\beta$, weighted by $g_\nu$ and the cubature weight; subtract $\tau\Delta_\nu$ from $f_\alpha$ and $f_\beta$, and add $(1-r_\nu)\tau\Delta_\nu$ to $f_\lambda,f_\mu$ and $r_\nu\tau\Delta_\nu$ to $f_{\lambda+s},f_{\mu-s}$.
\item \emph{Positivity.} A point that would make a value negative is rejected; $\tau$ and $N_\nu$ are chosen so that this is rare.
\item \emph{Time step.} Strang splitting, $f^{n+1}=\mathcal A(\tau/2)\,\mathcal C(\tau)\,\mathcal A(\tau/2)f^n$, with $f^n$ the distribution after $n$ steps, $\mathcal A$ a second-order conservative finite-volume transport step for every velocity node and $\mathcal C$ steps 1--5; march to a steady state.
\item \emph{Internal energy} (nitrogen shock of Sec.~\ref{sec:real}): one distribution $f_i$ per rotational level; each cubature point also carries a transition $(i,j)\to(k,l)$ of the levels of the two molecules; with $e_i$ the energy of level $i$ per unit mass, the relative speed $g'$ after the collision follows from that before it, $g$, by $\tfrac14g'^2=\tfrac14g^2+e_i+e_j-e_k-e_l$ (the transition is closed if $g'^2<0$); the projection conserves the total energy, and the inverse product carries the factor $q_iq_j/(q_kq_l)$, with $q_i$ the degeneracy of level $i$.
\end{enumerate}
\algio{Cost}{$O(N_\nu)$ per cell and step, with $N_\nu$ a small multiple of the number of unknowns per cell (16 per entry of $f$ in the nitrogen solution); memory $N_xN_v$ values of $f$ (times the number of levels) and one table of $N_\nu$ points.}
\end{algo}

\begin{algo}{Discrete-velocity finite-volume solver: steady state by source iteration (cavity, channel, cylinder, sphere, step; also BGK and Shakhov models), time marching (shock tube) and three-dimensional meshes (boltzmannFoam)\cite{mieussens2000jcp,wu2014,su2020gsis,zhu2021gsis} (Fig.~\ref{fig:algdvm})}{alg:dvm}
\algio{Input}{A mesh of $N_x$ cells (volumes $V_i$, faces of area $A_j$ and outward normal $\bm n_j$); wall temperatures and velocities, free-stream state; the rarefaction parameter; a collision model; a tolerance $\varepsilon$.}
\algio{Output}{$f_{k,i}$ in every cell and its moments.}
\begin{enumerate}
\item Choose the velocity set (a cube of $N^3$ nodes wide enough to hold the fastest and hottest gas in the domain) and check it by integrating Maxwellians of the expected velocities and temperatures. Initialise $f$ with a Maxwellian.
\item For each $\bm\xi_k$, order the cells so that every cell follows its upwind neighbours.
\item \textbf{Repeat} for $n=0,1,2,\dots$:
\begin{enumerate}
\item the density $\rho_i$, the mean velocity $\bm u_i$ and the temperature $T_i$ of $f^{(n)}$ in every cell by quadrature;
\item collision terms: for the full integral, $G_{k,i}$ and $\nu_{k,i}$ from Algorithm~\ref{alg:fsm} in every cell; for a relaxation model, $\nu_i=\nu(\rho_i,T_i)$ and $G_{k,i}=\nu_i\mathcal M_{k,i}$ (BGK) or $\nu_i\mathcal M_{k,i}[1+(1-\mathrm{Pr})\,\bm c\cdot\bm q\,(c^2/RT-5)/(5pRT)]$ (Shakhov), with the discrete Maxwellian found by Newton iteration so that its quadrature moments equal those of $f^{(n)}$;
\item walls: the wall density $\rho_w$ from zero net mass flux of the incident $f$; $f_k=\rho_wM_w(\bm\xi_k)$ for velocities leaving a diffuse wall, mirror image for a specular wall;
\item transport sweep, in the order of step 2, first-order upwind and implicit in the loss term, which is Eq.~(\ref{eq:dvm}) in the present notation:
\begin{equation}
\Bigl(\nu_{k,i}^{(n)}V_i+\!\!\sum_{j:\,\bm\xi_k\cdot\bm n_j>0}\!\!A_j\,\bm\xi_k\!\cdot\!\bm n_j\Bigr)f^{(n+1)}_{k,i}=V_iG^{(n)}_{k,i}-\!\!\sum_{j:\,\bm\xi_k\cdot\bm n_j<0}\!\!A_j\,\bm\xi_k\!\cdot\!\bm n_j\,f^{(n+1)}_{k,\mathrm{nb}(j)};
\label{eq:algdvm}
\end{equation}
$\mathrm{nb}(j)$ is the neighbour across the face $j$; each cell costs one division and no matrix is inverted. For the sphere and the step the face values are of second order (van Leer limiter): the difference between the second- and first-order fluxes is taken from the previous sweep and moved to the right-hand side (deferred correction);
\item \emph{synthetic step} (sphere and step): take the moments $\rho,\bm u,T$ of $f^{(n+1)}$ and the differences between its fluxes of mass, momentum and energy and those of the Navier--Stokes--Fourier equations; with these differences held fixed, solve the steady conservation equations for new $\rho,\bm u,T$; add to $f^{(n+1)}$ the Maxwellian of the new fields minus that of the old ones;
\item stop when the largest change of $\rho$, $\bm u$ and $T$ in one sweep is below $\varepsilon$ ($10^{-7}U$ in the cavity). This is a change per sweep, not an error.
\end{enumerate}
\item Repeat on refined spatial meshes and velocity sets, one at a time, and extrapolate where the order is established (Secs.~\ref{sec:sphere} and \ref{sec:creep}).
\item \emph{Unsteady flow} (shock tube of Sec.~\ref{sec:tube}): steps 2 and 3 are replaced by time marching, with one evaluation of the collision integral per step $\Delta t$, which is limited by the fastest velocity node. The collision term is written as a relaxation towards the local Maxwellian, treated implicitly by the trapezoidal rule, plus a remainder, which is extrapolated from the last two steps. The face values follow from integrating the equation along the characteristics over $\Delta t/2$, with slopes limited by the van Leer function. A second distribution carries the rotational energy, and the temperature of an adiabatic wall is set at every step so that no net energy flows through it.
\item \emph{Three-dimensional bodies} (boltzmannFoam,\cite{boltzmannfoam} Sec.~\ref{sec:real}): the cells are arbitrary polyhedra and the velocity nodes fill a ball. The fluxes are upwind and of second order, with gradients by least squares and the limiter of van Albada; the implicit first-order operator is swept over the cells, and a step of the macroscopic conservation equations removes the slow modes. The iteration starts with the Shakhov model and then repeats Algorithm~\ref{alg:fsm} only in cells whose $f$ has changed, with a number of Fourier modes chosen cell by cell. The gain is corrected so that the scattered molecules have exactly the mass, momentum, energy, stress and heat flux that isotropic scattering of all pairs gives. A free stream narrower than the spacing of the nodes is carried apart from $f$, and the gain of its collisions with the other molecules is, for hard spheres, an integral over a plane in velocity space.
\end{enumerate}
\algio{Cost}{per sweep $O(N_xN_v)$ for transport and $O(N_xMN^3\log N)$ for collisions; a few sweeps at large Knudsen number, growing as $\Kn^{-2}$ towards the continuum limit unless accelerated; with the synthetic step 19--25 iterations at $\delta=0.1$ and 31--49 at $\delta=10$ for the sphere. Memory: $N_xN_v$ values of $f$, and as many again for each of $G$ and $\nu$ if stored.}
\end{algo}

\begin{algo}{Discontinuous Galerkin fast spectral method: time marching for the cylinder and steady sweeps for the normal shock\cite{jaiswal2019dgfs,jaiswal2019multi,gamba2017,su2020dg} (Fig.~\ref{fig:algdgfs})}{alg:dgfs}
\algio{Input}{A mesh of $N_e$ elements with polynomials of degree $p$, given by their values at $N_p$ Gauss--Legendre nodes per element (here $p=2$, with $N_p=9$ for the cylinder and 3 for the shock); a velocity grid of $N^3$ nodes; wall and inflow data.}
\algio{Output}{$f_h$, the piecewise polynomial that approximates $f$, at every solution node; moments and wall fluxes.}
\begin{enumerate}
\item \emph{Once:} for every element the mass matrix $\mathsf M$, the stiffness matrices $\mathsf S^{d}$, one for each direction $d$ in space, and the face matrices; the factors of the collision operator. Initialise $f_h$: for the cylinder with the steady BGK solution of the same scheme, for the shock with a smooth passage from the upstream to the downstream Maxwellian or with a solution on a coarser mesh.
\item \emph{Cylinder.} \textbf{Repeat} forward Euler steps in time, with $\Delta t\lesssim h/[(2p+1)|\bm\xi|_{\max}]$, where $h$ is the size of an element and $|\bm\xi|_{\max}$ the largest speed on the velocity grid (the runs used $\Delta t=10^{-4}R/\sqrt{2kT_\infty/m}$, with $R$ the radius of the cylinder). For all elements and velocity nodes:
\begin{enumerate}
\item upwind face fluxes from the traces of $f_h$; at a diffuse wall the exterior state is $\rho_wM_w$ for the velocities that leave the wall, with $\rho_w$ from zero net mass flux;
\item volume term $\sum_d\xi_{k,d}\mathsf S^{d}\bm f_k$, a batched matrix product, with $\xi_{k,d}$ the component of $\bm\xi_k$ in the direction $d$ and $\bm f_k$ the vector of the values of $f_h$ at the nodes of the element;
\item collisions: $\bm Q$, the vector of the values of $Q$ at the same nodes, by step 4. It is renewed in every 80th step at $\Kn=0.25$ and in every 32nd at $\Kn=0.1$ and held fixed in between;
\item update: $f_h\leftarrow f_h+\Delta t\,\{\mathsf M^{-1}[\text{volume}-\text{face terms}]+\bm Q\}$.
\end{enumerate}
\item \emph{Normal shock.} The steady equation is solved, without a time step. \textbf{Repeat}: evaluate $G$ and $\nu$ at every node by step 4; sweep once over the elements in the direction of the flow for the velocity nodes with $\xi_x>0$ and once against it for those with $\xi_x<0$, $\xi_x$ being the component of $\bm\xi_k$ along the flow, with upwind traces and the loss term implicit, so that each element and velocity node takes one system of $p+1$ equations; apply Anderson mixing\cite{walker2011} to the last 15 iterates. The cold beam of upstream molecules, which at high Mach number is narrower than the spacing of the velocity nodes, is carried apart from $f_h$ as the upstream Maxwellian times a polynomial of low degree in the velocity. The four coefficients of this polynomial are a second discontinuous Galerkin field and are found by Newton's method in each element.
\item \emph{Collision term}, at each of the $N_eN_p$ solution nodes. Shock: Algorithm~\ref{alg:fsm} with $M=288$; collisions in which the beam takes part are computed apart, by a quadrature on the scale of the beam. Cylinder: the form of Gamba \emph{et al.},\cite{gamba2017} in which the gain is a sum over the relative speed (24 Gauss nodes) and over the direction of the relative velocity after the collision (24 nodes on the half-sphere). Each pair of nodes takes three transforms, two inverse ones and one of their product. In both flows the gain at every solution node is multiplied by a polynomial in $\bm\xi_k$ whose coefficients are fitted so that mass, momentum and energy are conserved. For the cylinder this correction is our addition to the published solver.
\item \emph{Stop.} Cylinder: when the drag and the heat transfer no longer change (Sec.~\ref{sec:cylinder}). Shock: when the largest change of $\rho/\rho_2$, $u/u_1$ and $T/T_2$ in one iteration is below $10^{-7}$, with the subscripts 1 and 2 for the upstream and the downstream state, or at a limit of up to 1200 iterations, which the solution at Mach 20 reached first. No limiter was applied in either flow.
\end{enumerate}
\algio{Cost}{collisions, per evaluation at all nodes: $O(N_eN_pMN^3\log N)$ for the shock and $O(N_eN_pMN^4\log N)$, about 1700 transforms at each node, for the cylinder. The cylinder at $\Kn=0.1$ took 23\,727 time steps with about 740 evaluations, the shocks from Mach 3 to 20 took 350 to 1200 iterations (Table~\ref{tab:cost}). Memory: $N_eN_pN^3$ values per copy of $f$.}
\end{algo}

\begin{algo}{Integration along characteristics with the fast spectral operator (RaySpec), steady cavity\cite{sone2007,cavitybench,roohi_corner} (Fig.~\ref{fig:algray})}{alg:ray}
\algio{Input}{Rarefaction parameter $\delta$; lid speed and profile; diffuse walls. Standard discretisation: $65^2$ stations clustered towards the walls; 48 nodes per wall; a corner-aligned polar velocity rule of $96\times64\times20$ nodes per station; a $48^3$ Fourier cube with $M=32$; 40 segments per ray.}
\algio{Output}{$f$ on the rule of every station and its moments; the wall density $\rho_w$; $f$ at any other point by rays.}
\begin{enumerate}
\item \emph{Velocity rule.} At every station the directions towards the four corners bound four angular sectors, one per wall of origin. Each sector receives Gauss nodes in angle; the in-plane speed and $\xi_z$ receive Gauss nodes on panels. No node lies on, and no panel crosses, a jump of $f$.
\item \emph{Rays.} For every node trace the straight backward ray to its foot $\bm x_w$ on a wall and place 41 samples along it, clustered towards both ends.
\item Initialise $f$ with the Maxwellian $M_0$ of the gas at rest and $\rho_w=1$.
\item \textbf{Repeat} for $k=0,1,2,\dots$:
\begin{enumerate}
\item \emph{collisions} at every station: transfer $f^k$ from the polar rule to the Fourier cube by a non-uniform Fourier sum; evaluate $G$ and $\nu$ of $f^k$ and of its local Maxwellian $\mathcal M$ by Algorithm~\ref{alg:fsm} (well-balanced form); tabulate $\tilde G=G-Q(\mathcal M,\mathcal M)$ and $\nu$ on a table of directions and speeds;
\item \emph{ray integrals:} interpolate $\tilde G$ and $\nu$ at the ray samples; accumulate the optical depth $\tau_{j+1}=\tau_j+\tfrac12(\nu_j+\nu_{j+1})(\ell_{j+1}-\ell_j)/c$, with $\ell_j$ the distance from the station to sample $j$ and $c$ the molecular speed, both in the plane of the cavity; sum the collided part $C=\sum_j\int \tilde G\,e^{-\tau}\,\mathrm{d}\ell/c$ over the segments, with the source $\tilde G/\nu$ taken piecewise linear in $\tau$; set $E=e^{-\tau_{40}}$;
\item \emph{wall density:} solve the linear system that expresses zero net mass flux at the 192 wall nodes;
\item \emph{image:} $g=\rho_w(\bm x_w)\,M(\bm\xi;\bm U_w,T_w)\,E+C$ at every node, with $M$ the wall Maxwellian of unit density;
\item normalise the total mass, which the problem leaves free;
\item \emph{update:} $f^{k+1}=g$ at $\delta\le1$; at $\delta=10$, Anderson mixing\cite{walker2011} of depth 4 over the last images and residuals;
\item stop when the largest change of $\rho,\bm u,T$ in one step is below $10^{-7}U$.
\end{enumerate}
\item \emph{Post-processing.} Moments by sums on the rules; $f$ at any other point from the converged tables of $\tilde G$, $\nu$ and $\rho_w$ with a corner-aligned rule built at that point.
\item \emph{Cube} (Sec.~\ref{sec:real}). The twelve edges bound six solid angles, one per face. A face farther from the station than $0.13L$ receives a product rule of $8\times8$ Gauss nodes, in the angle about one edge direction and in the sine of the elevation along it. A nearer face is divided into four triangles about the foot of the normal, with $6\times6$ nodes each, and its weights are scaled to the exact solid angle. This gives 384 to 624 directions, with 20 speeds each; the finer rule of Sec.~\ref{sec:real}, with $12\times12$ nodes for a far face and $8\times9$ for a triangle, has 864 to 1296. The rays are sampled where they cross the grid planes, with cubic interpolation in the plane; the source $\tilde G/\nu$ is parabolic along the ray. A $32^3$ Fourier cube with 43 directions $\bm e_p$ and a table of $25\times48$ directions are used, and the gain at every station receives the smallest correction that makes the collision term conserve mass, momentum and energy. The symmetry about $z=L/2$ halves the number of stations; with Anderson mixing of depth 4 the change falls below $10^{-5}$ in 8 iterations.
\end{enumerate}
\algio{Cost}{19--24 s per iteration on one processor; 6, 17 and 118 iterations at $\delta=0.1$, 1 and 10 (Table~\ref{tab:costint}); 11 at $\delta=10$ with the acceleration of Sec.~\ref{sec:accel}. Memory: $f$ at $5.2\times10^8$ nodes and two tables of $10^9$ entries.}
\end{algo}

\begin{algo}{Direct simulation Monte Carlo with no-time-counter collisions\cite{bird1994,plimpton2019} (Fig.~\ref{fig:algdsmc})}{alg:dsmc}
\algio{Input}{Cells smaller than the local mean free path; a time step $\Delta t$ smaller than the mean collision time; $F_N$ real molecules per simulated particle; the molecular model (hard spheres or variable hard spheres); wall and inflow conditions.}
\algio{Output}{Cell averages of the moments and surface fluxes, with their statistical errors.}
\begin{enumerate}
\item Fill each cell with particles sampled from the initial Maxwellian; estimate $(\sigma g)_{\max}$, the largest product of cross-section and relative speed, in each cell.
\item \textbf{Repeat} time steps:
\begin{enumerate}
\item \emph{inflow:} create the particles entering during $\Delta t$ from the flux-weighted free-stream Maxwellian;
\item \emph{move:} $\bm x_i\leftarrow\bm x_i+\bm\xi_i\Delta t$ for every particle $i$, with $\bm x_i$ its position and $\bm\xi_i$ its velocity; a particle striking a diffuse wall is re-emitted from the wall Maxwellian weighted by the normal speed (specular: normal velocity reversed); record the momentum and energy exchanged with each wall element;
\item \emph{index:} sort the particles into cells;
\item \emph{collide}, in each cell of volume $V_c$ with $N_c$ particles: examine $\tfrac12N_c(N_c-1)\allowbreak F_N(\sigma g)_{\max}\Delta t/V_c$ randomly chosen pairs; accept the pair $(i,j)$, of total cross-section $\sigma_{ij}$ and relative speed $g_{ij}$, with probability $\sigma_{ij}g_{ij}/(\sigma g)_{\max}$; for an accepted pair draw the post-collision relative velocity from the scattering law (isotropic for hard and variable hard spheres) and, for a diatomic gas, redistribute internal energy;
\item \emph{sample}, once the flow is stationary: accumulate in each cell the number of particles and the sums of the velocity products needed for the moments (in the cavity runs both before and after the collisions).
\end{enumerate}
\item Stop when the scatter of block averages is below the target; for the fourth-order moments of the shock, average an ensemble of 48 independent runs.
\end{enumerate}
\algio{Cost}{$O(N_{\rm particles})$ per step; the number of samples for a relative error $\epsilon$ grows as $\epsilon^{-2}$, and as $\Ma^{-2}$ in a slow flow. Memory: 56 to 180 bytes per particle in our runs, cells included (Sec.~\ref{sec:scaling}).}
\end{algo}

\begin{algo}{Neural solver along characteristics for the cavity: a physics-informed neural network (PINN) evaluated along rays, called Ray-PINN\cite{roohi_corner,roohi_pinnshock,urban2025} (Fig.~\ref{fig:algpinn})}{alg:pinn}
\algio{Input}{$\delta$, lid speed and profile; the representation $f=f_wE+(1-E)F$ along the backward ray, with $E$ evaluated for the gas at rest, a network of three hidden layers of width 48 for the remainder $F$ and a small wall network for $\rho_w$ ($10\,232$ parameters); a training velocity rule of $35\,840$ nodes per station; a $32^3$ Fourier cube.}
\algio{Output}{The parameters $\bm\theta$, from which $f$ follows at any $(\bm x,\bm\xi)$.}
\begin{enumerate}
\item \emph{Start-up:} a network trained on the BGK equation (2000 Adam steps\cite{kingma2015} and one quasi-Newton stage), or the converged network of a neighbouring case.
\item \textbf{For each stage} of 3000--5000 iterations, in segments of 200 iterations:
\begin{enumerate}
\item draw new random stations (interior, lid layer, walls, flux lines), build their corner-aligned rules and backward rays, and reset the inverse Hessian $\mathsf H$;
\item at each iteration evaluate $f$ and $\bm\xi\cdot\nabla f$ at all nodes (the derivative exactly, by forward-mode differentiation along the characteristic), $Q(f,f)$ by Algorithm~\ref{alg:fsm}, the residual $R=\bm\xi\cdot\nabla f-Q$ and the objective $J$ (weighted residual plus penalties for the conservation moments and for the net mass fluxes through the walls and through lines across the cavity), and $\nabla_{\bm\theta}J$ by reverse mode;
\item take the direction $\bm d=-\mathsf H\nabla J$, a strong-Wolfe line search, and the self-scaled Broyden update of $\mathsf H$.\cite{urban2025}
\end{enumerate}
\item No tolerance is placed on $J$, which is not an error estimate; the error is measured afterwards against Algorithms~\ref{alg:dvm} and \ref{alg:ray}.
\item \emph{Variants.} Shock: a Mott-Smith-like form trained on the residual and on the constancy of the fluxes. Cylinder: each loop evaluates the map of Algorithm~\ref{alg:ray}, step 4, with the current network and refits the network to it.
\end{enumerate}
\algio{Cost}{dominated by the collision integral at every station and iteration; 6--40 h per stage (Table~\ref{tab:costint}). The trained solution is $10^4$ numbers.}
\end{algo}

\end{document}